\documentclass[11pt]{article}
\usepackage[a4paper,textwidth=158mm,textheight=235mm,headheight=15pt]{geometry}
\usepackage{amsmath,amssymb,amsthm,graphicx,xcolor,hyperref}
\definecolor{deep}{HTML}{123C53}
\definecolor{sea}{HTML}{006B68}
\hypersetup{hidelinks,
pdftitle={Quantum diffusion at fixed weak disorder in the three-dimensional Anderson model},pdfauthor={Yuan Gao}}
\newtheorem{theorem}{Theorem}

\newcommand{\E}{\mathbb E}

\newcommand{\HS}{\mathrm{HS}}

\definecolor{rust}{HTML}{A53F18}
\newtheorem{proposition}{Proposition}
\title{\bfseries\Large Quantum diffusion at fixed weak disorder\\[2pt] in the three-dimensional Anderson model}
\author{Yuan Gao}
\date{}
\begin{document}
\maketitle
\begin{abstract}
In 1958 Anderson showed how disorder can localize an electron, confining it indefinitely near its starting point. A central challenge in condensed matter physics has been to derive ordinary diffusion from the same reversible quantum dynamics when disorder is weak and held fixed. Here we propose a proof of quantum diffusion in the three-dimensional Anderson model with independent uniform site energies. The proof uses recent finite-volume estimates awaiting independent verification. We consider finite coherent sums of point sources filtered into an interval near the lower edge of the free band. At prescribed late times, without time averaging, the position distribution rescaled by the square root of time converges in probability over disorder to a mixture of Gaussian heat kernels. Convergence holds in quadratic Wasserstein distance. The weights are the initial energy populations in that realization of the disorder, whereas the diffusivity at each energy is common to all realizations. We derive the rate of linear growth of the mean-square displacement and a finite, positive limiting conductivity. Its ratio to the density of states gives the diffusivity. In this conducting interval of Anderson's model, classical diffusion emerges from the reversible quantum dynamics of an isolated particle.
\end{abstract}

\section{Introduction}\label{sec:intro}
A quantum particle can reach a lattice site along many paths. In a static disordered potential, every return to an impurity brings it back to the same scattering environment. Interference between these paths can arrest transport altogether, as Anderson recognized in 1958~\cite{anderson}. At strong disorder or sufficiently low energy, exponential decay of the Green function gives a mathematical basis for localization~\cite{fs,am}. Scaling theory relates the distinction between metallic and insulating behaviour to the dependence of conductance on system size~\cite{scaling,em}.

Barry Simon opened his 2000 list of problems on Schr\"odinger operators with three questions about the Anderson model~\cite{simon}. For independent uniform site energies, OpenAI reports solutions to the first two, establishing an interval of purely absolutely continuous spectrum at sufficiently weak disorder in three or more dimensions and dense pure point spectrum at every positive disorder strength in two dimensions~\cite{openai,openai2}.

Problem 3 turns from the spectrum to the motion of a particle. In three or more dimensions, at disorder strengths for which absolutely continuous spectrum is present, does the mean-square displacement of a particle released at a single site satisfy \(\sum_{x\in\mathbb Z^d}|x|^2|\langle\delta_x,e^{-iTH}\delta_0\rangle|^2\sim cT\) for some \(c>0\) as \(T\to\infty\)? Spectral delocalization alone cannot settle this question. A perfect lattice has absolutely continuous spectrum and supports ballistic motion.

In three dimensions we obtain a stronger prediction than Simon's Problem 3 requires, though for a narrower range of energies. For wave packets filtered into a conducting interval, we determine both the asymptotic slope of the mean-square displacement and the full limiting distribution of position on the diffusion scale. Both limits hold in probability at prescribed late times. The second moment alone cannot determine the shape of the cloud. Simon's unfiltered source also excites energies outside the interval, and the full problem remains open.

Simon's question keeps the disorder strength fixed as \(T\to\infty\). An error proportional to the disorder strength can then persist indefinitely. At weak coupling, the linear Boltzmann equation describes scattering on the kinetic time scale~\cite{ey,chen}. On longer scales a heat equation emerges as the disorder tends to zero~\cite{esy,acta}. Recent work gives further transport estimates and fixed-time laws in weak-coupling limits~\cite{bdh,fu,goel}, as well as lower bounds on spreading at fixed weak disorder~\cite{goel,bassett}. A lower bound on the fraction of the packet travelling a distance of order \(\sqrt T\) leaves open how far the rest travels.

We derive the limiting conductivity and the Einstein relation from the same argument that fixes the spreading law. At each energy the electrical response and the density of states determine the entire heat kernel.

\subsection{The main result and the order of limits}
Write \(H\) for the Hamiltonian and \(X\) for position. For a filtered packet \(\psi\) of positive mass, let \(\nu_\psi\) denote its normalized spectral measure. In the notation of Theorem~\ref{thm:main}, the limiting characteristic function at wave vector \(\xi\) is
\[
 \frac{\langle e^{-iTH}\psi,e^{i\xi\cdot X/\sqrt T} e^{-iTH}\psi\rangle}{\|\psi\|^2}
 \ \longrightarrow\ \int_I e^{-D(E)|\xi|^2}\,d\nu_\psi(E).
\]
The coefficient \(D(E)\) is deterministic. In contrast, \(\nu_\psi\) can depend on the source site and on interference between source amplitudes. The second moment converges as well,
\[
 \frac{\|\,|X|e^{-iTH}\psi\|^2}{T\|\psi\|^2}
 \ \longrightarrow\ 6\int_I D(E)\,d\nu_\psi(E).
\]
Both limits are in probability. A fraction \(1/T\) of the probability at distance \(T\) would disappear from the first limit while contributing at leading order to the second. Conversely, the second limit alone would leave undetermined the shape of the distribution at nonzero \(\xi\).

\subsection{Strategy of proof}
The problem is to pass from a bulk current response at arbitrarily long wavelengths to the full resolvent profile at wavelengths comparable to the diffusion length. Diffusion profiles for random band matrices have been studied in a setting with random hopping~\cite{ek,ekyy}. Here all randomness is on the diagonal. We compare two voltage configurations on the same network, with conductances \(y^2|G_{ij}|^2\) at resolution \(y\). One is a prescribed plane wave. The other minimizes a penalized energy with the same prescribed Fourier coefficient. A stationary variation of the site energies leaves their joint law invariant. Under this variation the two energies have the same leading quadratic loss. Their difference bounds a weighted fluctuation which must vanish to recover a single-column law.

Sections~\ref{sec:model} and~\ref{sec:bridge} state the results and four estimates at positive resolution. Sections~\ref{sec:setup}--\ref{sec:energy} derive the diffusion pole from the variational comparison. Sections~\ref{sec:packet}--\ref{sec:experiment} recover prescribed times and analyse the preparation of the wave packet. Section~10 discusses scope. Sections~11--17 prove the comparison, including the response of the minimizing voltage to the disorder. Appendices~A--I give the proposed verification of the four estimates using finite-volume results from~\cite{openai}. The proof and its finite-volume inputs await independent verification.

\clearpage
\begingroup
\small
\tableofcontents
\endgroup
\clearpage
\section{The diffusion law}\label{sec:model}
We set the lattice spacing, the hopping amplitude and \(\hbar\) equal to one. The Hamiltonian acts on \(\ell^2(\mathbb Z^3)\) by
\[
 (H\psi)_x=-\sum_{|e|_1=1}\psi_{x+e}+v_x\psi_x ,
 \qquad v_x\ \text{independent and uniform on }[-\lambda,\lambda].
\]
The potential stays fixed throughout the evolution \(U_T=e^{-iTH}\).
The simplest preparation is \(f(H)\delta_0\), obtained by applying a smooth energy filter to a point source. We also allow a finite coherent sum
\[
 \psi=\sum_{j\in F} f_j(H)\delta_j,\qquad f_j\in C_c^\infty(I).
\]
The complex coefficients and phases are included in the filters. Define two measures of the same mass \(\|\psi\|^2\),
\[
 \mu_\psi(B)=\langle\psi,1_B(H)\psi\rangle,\qquad
 \mathcal P_T^\psi=\sum_x |(U_T\psi)_x|^2\delta_{x/\sqrt T}.
\]
The first gives the distribution of energy at preparation. The second describes the cloud at time \(T\), in coordinates scaled by the diffusion length. Write \(\mathcal N_s\) for the centered normal probability measure of covariance \(2s\,{\rm Id}_3\), including \(\mathcal N_0=\delta_0\).

\begin{theorem}[Quantum diffusion at fixed disorder]\label{thm:main}
There are constants \(e_2>0\) and \(\lambda_0>0\) such that for each fixed \(0<\lambda<\lambda_0\), on the interval
\[
 I=(-6+e_2/2,-6+e_2),
\]
there is a deterministic, strictly positive continuous function \(D(E)\) with the following property. For every preparation above and every deterministic \(T\to\infty\),
\[
 \boxed{\displaystyle\mathcal P_T^\psi
        \ \longrightarrow\ \int_I\mathcal N_{D(E)}\,d\mu_\psi(E).}
 \tag{I}
\]
Convergence holds in \(L^1\) of the disorder when tested against each bounded continuous function and each coordinate square. On the event of positive mass, the normalized measures converge in probability in quadratic Wasserstein distance. The Lorentzian-regularized conductivity has a positive continuous limit \(\Sigma(E)\), and \(D(E)=\Sigma(E)/\rho(E)\), where \(\rho\) is the density of states.
\end{theorem}

Here \(e_2\) is the energy constant of \cite{openai}, with the interval convention of \cite[(1.2)]{goel}. The lower edge of the free band is \(-6\). The interval lies inside that band and does not shrink with \(\lambda\). We use compact subintervals of \(I\) throughout. Both \(\Sigma\) and \(\rho\) refer to the chosen value of \(\lambda\).

\paragraph{What an individual sample determines.}
Write \(d\nu_\psi=d\mu_\psi/\|\psi\|^2\) on the positive-mass event. The limiting contrast at \(u=|\xi|^2\), with physical wave vector \(k=\xi/\sqrt T\), is
\[
 C_\psi(u)=\int_I e^{-uD(E)}\,d\nu_\psi(E).
\]
The normalized second moment in one direction determines \(-2C_\psi'(0)\). At a nonzero wave number the same image gives an additional test,
\[
 C_\psi(2u)-C_\psi(u)^2
   ={\rm Var}_{\nu_\psi}\!\left(e^{-uD(E)}\right).
 \tag{II}
\]
The right side vanishes for one \(u>0\) precisely when the occupied energies have a common diffusivity up to \(\nu_\psi\)-null sets. This statement requires only two Fourier modes with magnitudes in the ratio \(\sqrt2\). It does not require a fit to the tails of the cloud.

The convergence in (I) compares the observed cloud with the spectral measure of that realization. The statement concerns one observation time. It leaves open almost-sure convergence along the whole time axis, convergence of individual site intensities and joint laws of successive position measurements.

\subsection{From a transport measurement to a diffusion coefficient}
Write \(X_j\) for multiplication by the \(j\)th coordinate, \(v^{(j)}=i[H,X_j]\) for velocity, and \(\mathcal T(A)=\mathbb E\langle\delta_0,A\delta_0\rangle\) for the trace per site of a covariant operator. At energy \(E\) and resolution \(y>0\), put
\[
 G=G(E+iy)=(H-E-iy)^{-1},\quad
 q_i=\Im G_{ii},\quad p(y,E)=\mathbb E q_0 .
\]
With charge and spin factors omitted our conventions for the current response~\cite{kubo,greenwood,sb} are
\begin{align*}
 K(y,E)&=\tfrac12 y^2\mathbb E\sum_x x_1^2 |G_{x0}|^2,\\
 \Sigma_y(E)&=\pi^{-1}\mathcal T(v^{(1)}\Im G\,v^{(1)}\Im G)
            =2K(y,E)/\pi,\\
 \rho(E)&=p_*(E)/\pi,\qquad p_*(E)=\lim_{y\downarrow0}p(y,E).
\end{align*}
The middle equality follows from \([X_j,G]=-G[X_j,H]G\), cyclicity and \(yG^*G=\Im G\). Cubic symmetry makes the choice of coordinate immaterial. In particular, for the single-site filter the theorem gives
\[
 \lim_{T\to\infty}\frac{\mathbb E\|X_j U_T f(H)\delta_0\|^2}{T}
       =2\int_I |f(E)|^2\Sigma(E)\,dE .
 \tag{III}
\]
Indeed, averaging the energy measure replaces it by \(|f|^2\rho\,dE\). The factor \(\rho\) cancels the one in the denominator of \(D\). The existence of the limit and the equality of the two measurements are part of the result. We do not obtain a closed formula for \(D\) at fixed \(\lambda\).

\paragraph{Averaging and the fixed-disorder conjectures.}
In the notation of Goel \cite[Section 8]{goel}, use \(d=3\) and \(m=\int_I |f|^2\rho\,dE>0\). The averaged probability law there is the expectation of the \emph{unnormalized} intensity divided by \(m\). It differs in general from the expectation of a probability measure normalized separately in each sample. Taking expectations in (I) before normalization therefore gives the mixture with weights \(m^{-1}|f|^2\rho\,dE\). Summing (III) over the three coordinates and dividing by \(m\) gives \(6m^{-1}\int_I |f|^2\rho D\,dE\). These are the two limits in Conjecture 8.1. The conductivity in equation (1.7) of that reference uses the same two Lorentzian factors and the same \(1/\pi\) normalization as here. The pointwise limit \(2K_*/\pi=\rho D\) gives Conjecture 8.2 in this dimension.

\subsection{Selecting one energy}
The preparation can itself depend on the observation time. A window of width \(w\) resolves energies on a time scale of order \(1/w\). The next statement separates the case in which that time is negligible from the case in which it occupies a finite fraction of the experiment. Put \(q_{*,0}(E)=\lim_{y\downarrow0}q_0(y,E)\) in disorder \(L^1\).

\begin{theorem}[Bandwidth and duration]\label{thm:prep}
In the setting of Theorem~\ref{thm:main}, the following statements hold for Lebesgue-almost every fixed \(E_0\in I\).

\smallskip
\noindent\textit{A shrinking window.}
Let \(f\in C_c^\infty(\mathbb R)\), \(\int |f|^2=1\), and put
\[
 \psi_T=w^{-1/2} f((H-E_0)/w)\delta_0 .
\]
If \(w=w(T)\to0\) and \(Tw\to\infty\), then
\[
       \mathcal P_T^{\psi_T}\longrightarrow
       \frac{q_{*,0}(E_0)}{\pi}\mathcal N_{D(E_0)}
\]
with the tests and modes of convergence of Theorem~\ref{thm:main}. The normalized limit is a single Gaussian.

\smallskip
\noindent\textit{A drive of macroscopic duration.}
For \(0\ne a\in L^2(0,\infty)\) let
\(F_a(u)=\int_0^\infty a(s)e^{-ius}\,ds\) in the Fourier sense. At the end of the drive take \(\psi_h=h^{-1/2}F_a((H-E_0)/h)\delta_0\). As \(h\downarrow0\),
\[
 \sum_x|\psi_h(x)|^2\delta_{\sqrt h x}
     \ \longrightarrow\ 2 q_{*,0}(E_0)\int_0^\infty
          |a(s)|^2\mathcal N_{sD(E_0)}\,ds
 \tag{IV}
\]
against bounded continuous tests in disorder \(L^1\). For smooth compact envelopes on the closed half-line, the second-moment and normalized Wasserstein conclusions also hold.
\end{theorem}

In (IV) the source at age \(s\) was excited a time \(s/h\) before readout. The final state is a coherent sum of amplitudes. The limiting image adds their intensities at different ages. A preparation can therefore select a single limiting energy and still produce a non-Gaussian profile. Section~\ref{sec:experiment} gives a way to detect this effect using two pulses with exactly the same energy populations.

\section{From a column of the Green function to a cloud}\label{sec:bridge}
Fix an energy \(E\). At resolution \(y\) define
\[
 P_{ij}=y|G_{ij}|^2,\qquad u_y(k)=\sum_j P_{0j}e^{ik\cdot j}.
\]
By symmetry \(P=P^\top\). The identity \(yG^*G=\Im G\) gives \(P{\bf1}=q\), hence \(u_y(0)=q_0\). The total intensity of a column fluctuates with the sample. Its shape is described by the dependence of \(u_y(k)\) on \(k\).

\subsection{The prediction in the frequency domain}
A heat kernel at time \(t\) has Fourier transform \(e^{-D|k|^2t}\). Averaging it over an exponential observation time of rate \(2y\) gives
\[
 \int_0^\infty 2y\,e^{-2yt-D|k|^2t}\,dt
       =\frac{1}{1+D|k|^2/(2y)} .
\]
The factor two comes from squaring an amplitude with decay rate \(y\). This elementary calculation identifies the function that we must recover from the quantum resolvent. It does not assume a diffusion equation for the quantum system.

\begin{proposition}[Shape of one column]\label{prop:column}
For each fixed \(\xi\in\mathbb R^3\), under the four estimates below,
\[
 \lim_{y\downarrow0}\E\left|
 u_y(\sqrt y\,\xi)-\frac{q_0(y,E)}{1+D(E)|\xi|^2/2}\right|=0
\]
uniformly in the choice of deterministic \(E\) on compact subintervals of \(I\). Here \(K(y,E)\to K_*(E)\) locally uniformly and \(D(E)=2K_*(E)/p_*(E)\) is continuous and strictly positive.
\end{proposition}

The proposition retains the random factor \(q_0\). Replacing it by its mean would erase the local spectral weights in Theorem~\ref{thm:main}. Conversely the proposition alone gives a time transform, so recovering a prescribed observation time requires a separate continuity estimate.

\subsection{Why the wavelength matters}
Write \(l=|k|>0\). The mean cost of a wave is
\[
 Q_y(k)=\frac{y}{l^2}\E\big[q_0-u_y(k)\big]
       =\frac{y^2}{l^2}\E\sum_j |G_{0j}|^2(1-\cos(k\cdot j)).
\]
Reflection removes the sine term. At fixed \(y\), cubic symmetry and dominated convergence give \(Q_y(k)\to K(y,E)\) as \(k\to0\). The inequality \(1-\cos r\le r^2/2\) also gives \(0\le Q_y(k)\le K(y,E)\) in every direction. Conductivity therefore tests an infinitesimal wave number. To resolve the cloud we must take \(l^2/y\) of order one. The estimate at \(k=0\) alone gives no control of this simultaneous limit.

We treat \(P\) as the conductance matrix of an auxiliary network. After scaling the imposed voltage by \(1/l\), its mean energy is \(Q_y(k)\). Write \(v(y,k)\) for the limiting energy after the allowed voltage corrections. The proof will use three facts.
\begin{enumerate}
\item The imposed and optimized costs have the same leading nonlinear change as \(y\) decreases. The imposed wave has an additional loss equal to a weighted squared fluctuation.
\item Since \(0\le v\le Q_y\), the accumulated fluctuation is bounded by the energy saved at an earlier resolution, up to an integrable error.
\item A voltage optimized at that earlier resolution can be held fixed as the resolution improves. This forces the two costs to agree in the long-wavelength limit to the accuracy needed in the second step.
\end{enumerate}
These facts determine the shape of the column. We present the comparison first and prove the estimates for the minimizing voltage in Sections~\ref{sec:random}--\ref{sec:freeze}.

\subsection{Four estimates at positive resolution}\label{sec:inputs}
The estimates use the physical inverse \(G\) and its diagonal \(g_i=G_{ii}\). The auxiliary fields in the first estimate are
\[
 a_i=(\lambda^2-v_i^2)^2,\qquad b_i=\tfrac12 a_i',\qquad
 c=\frac{\E[a_0q_0^2]}{p},\qquad U_i=a_i g_i-b_i-ic,\quad V_i=\Im U_i .
\]
Here \(a_i^\prime\) denotes the derivative with respect to \(v_i\). We will see that \(U\) and \(V\) are centered when weighted by the spectral density \(q\). We use \(c\) for the displayed deterministic speed in flow identities. In generic bounds it can also denote a positive constant.

The comparison system is a periodic cube with independent, identically distributed (iid) site potentials and side \(L\asymp y^{-20}\), available for each sufficiently small \(y>0\). Statements with a failure bound hold for any prescribed energy, with constants uniform on the compact. An overwhelming event has complement of probability \(O_n(y^n)\) for every fixed n. A subpower loss \(y^{-o(1)}\) allows arbitrarily small fixed power losses, chosen after all strict gains, with constants depending on the choice. Spatial norms in the hypotheses are unnormalized. Write \(d\) for periodic distance and \(\nabla\) for forward differences. Rounding scales and fixed enlargements of boxes are allowed.

\paragraph{H1. Diagonals and second moments.}
The infinite-volume complex diagonal converges in every finite \(L^m\) of the disorder with a positive power of \(y\), uniformly on compact energy sets. The moments are bounded and \(p\) stays bounded below. Assume \(0<c_0\le K(y,E)\le C_0\). On the comparison torus the maximum diagonal modulus is subpower with overwhelming probability. On any fixed partition into cubes of side comparable to \(y^{-a}\), \(3/8\le a<1/2\), the empirical means of
\[
 q,\qquad a_i q_i^2,\qquad q_i U_i,\qquad q_i V_i
\]
are within a positive power of \(y\) of their infinite-volume expectations simultaneously, with overwhelming probability. In H1--H4 the exponent \(a\) denotes a length scale.

\paragraph{H2. Spatial tails.}
On the comparison torus assume, for every sufficiently small fixed \(\epsilon>0\), all cubes \(C\) of side \(y^{-1/2-\epsilon}\le R\le y^{-2}\), and each fixed \(c>0\),
\[
 \sum_{i\in C,\ d(i,j)>cR} yP_{ij}\le C' R\, y^{b(\epsilon)} .
 \tag{B1}
\]
In addition at \(H_0=y^{-1/2-\epsilon}\) assume
\[
 \sum_{i\in C,\ d(i,j)>cH_0} P_{ij}\le C' |C| y^\nu
 \quad\text{for cubes of side }H_0. \tag{H2a}
\]
The exponent \(\nu>0\) is independent of sufficiently small \(\epsilon\), whereas \(b(\epsilon)>0\) can depend on it. These bounds and H3--H4 hold with overwhelming probability.

\paragraph{H3. Comparison of quadratic forms.}
With \(\ell(k)=\sum_j(2-2\cos k_j)\), let \(A_y\) have multiplier \(\min(y,\ell)\). For all diagonal voltages \(f\) simultaneously, assume
\[
 A_y(f)\le C y^{-o(1)}
 \left(\tfrac12 y^2\|[f,G]\|_{\HS}^2+y\|\nabla f\|_2^2\right). \tag{B3}
\]

\paragraph{H4. Cancellation for centered tests.}
For each cell exponent \(3/8\le a<1/2\), assume a positive exponent \(b_a\) such that for every \(v\) with \(\sum_{i\in C}q_i v_i=0\) on each cell of a prescribed partition of side comparable to \(y^{-a}\),
\[
 \|Pv\|_2+y^{3/2}\|G^\#\operatorname{diag}(v)G^\flat\|_{\HS}
 \le C y^{b_a}\|v\|_2. \tag{B4}
\]
The two superscripts independently permit \(G\) or its adjoint. The event is simultaneous over all such \(v\), including choices made from the sample. The proof uses a finite number of fixed exponents. Polynomial lists of prescribed partitions are allowed by the probability bound.

\paragraph{Where the estimates enter.}
H1 includes two-sided bounds but no uniqueness of the limiting slope. H2 controls the error made by restricting a resolvent product to a spatial patch. H3 makes a small auxiliary penalty affordable. H4 suppresses microscopic oscillations of the current. None of these inputs prescribes a spatial limit. For the proposed ensemble verification see Appendices~\ref{sec:survivors}--\ref{sec:lift} for the second moment, \ref{sec:global} for the diagonal, \ref{sec:twopoint}--\ref{sec:mixing} for H4, and \ref{sec:box}--\ref{sec:walk} for H2 and H3.

\begin{proposition}[Finite-resolution estimates for uniform disorder]\label{thm:ensemble}
For the interval and disorder strengths of Theorem~\ref{thm:main}, H1--H4 hold with constants uniform on each compact subinterval.
\end{proposition}
Appendices~\ref{sec:survivors}--\ref{sec:walk} give the proposed proof. They use the original geometric heights and tile order of \cite{openai}. The conclusions of H1--H4 concern only the physical resolvent. All arguments up to the appendices can be read as a separate implication from these four estimates.

\section{An auxiliary network and a stationary perturbation}\label{sec:setup}
At fixed energy and resolution, assign the symmetric conductance \(yP_{ij}\) to a pair of sites. This is an auxiliary network, even though the Hamiltonian itself has only nearest-neighbor hopping. A diagonal voltage f produces the current \(yJ(f)\), where \(J(f)=qf-Pf\). Write \(\langle\cdot\rangle\) for the normalized sum on a torus with N sites. The energy per site is
\[
 Q(f)=\frac{y^2}{2N}\sum_{ij}|G_{ij}|^2|f_i-f_j|^2
       = y\langle\bar f J(f)\rangle .
\]
On an infinite stationary field replace normalized sums by the expected rooted value. Only differences of \(f\) are needed. Write \(\ell(k)=\sum_j(2-2\cos k_j)\), and let \(A(f)\) denote the energy with multiplier comparable to \(\min(y,\ell(k))\) defined in Section~\ref{sec:fold}. For a regularizer use the smooth equivalent symbol
\(m_y(k)=y\ell(k)/(y+\ell(k))\). Use \(A^{\rm reg}_y(f)\) for its quadratic form.

\subsection{A derivative with a sign}
The derivative of \(Q\) with respect to the energy resolution has no evident sign in a single sample. We add a stationary variation of the site potentials. This changes how we calculate an expectation without changing the law at any fixed resolution. The choice of the speed \(c\) in Section~\ref{sec:bridge} cancels the mean part of a local correction.

The letters \(p,c\) denote deterministic functions of \(y\) and \(E\) for the infinite system. They are bounded above and away from zero. Indeed, H1 bounds \(p\) below and the second moment of \(q\) above. Exclude a sufficiently small strip near the two endpoints of the uniform distribution. By Cauchy--Schwarz the remaining expectation of \(q\) is bounded below, and \(a_i\) is bounded below there. Applying Cauchy--Schwarz once more bounds the numerator of \(c\) below. Since \(\partial_i q_i=-2 q_i\Re g_i\), zero flux gives \(\mathbb E b_i q_i=\mathbb E a_i q_i\Re g_i\). In particular \(\mathbb E q_iU_i=\mathbb E q_iV_i=0\) by single-site integration by parts. 

Independently at each site evolve by \(dv_i=\sqrt{a_i}\,dB_i+b_i\,dt\), in auxiliary time. Simultaneously decrease the height by \(dy=-c\,dt\). The law at each deterministic time is the original product law because the generator in \(v\) is \(\mathcal L=\frac12\sum_i\partial_i(a_i\partial_i)\), with zero boundary flux. The endpoints are inaccessible from the interior, for example by applying the scalar change of variable \(\operatorname{arctanh}(v/\lambda)\), which gives a Brownian motion with bounded drift. No such time dependence occurs in the physical evolution.

Holding \(f\) fixed, the drift of the energy is exactly
\[
        (\mathcal L-c\partial_y)Q(f)
          =-\langle a|J(f)|^2\rangle+\mathcal E(f),                \tag{1}
\]
where \(B=G\mathrm{diag}(U)G\) and
\[
 \mathcal E(f)=N^{-1}\sum_{ij} e_{ij}|f_i-f_j|^2,\qquad
 e_{ij}=y^2\Re(\bar G_{ij}B_{ij})
             +\tfrac12 y(V_i+V_j)|G_{ij}|^2.                     \tag{2}
\]
For a direct derivation, \(\partial_sG=-G e_s e_s^\top G\) and the resolvent drift is \(B\). The quadratic variation in \(y^2 |G_{ij}|^2/2\) contributes \(\sum_s a_s P_{is}P_{sj}/2\). In its pairing with squared voltage differences expand \(f_i-f_j=(f_i-f_s)-(f_j-f_s)\). The mixed term is \(-\langle a|J|^2\rangle\) and the squares reduce by Ward to the two endpoint weights. Differentiating the prefactor contributes \(-cP_{ij}\). This gives (1) for a frozen complex voltage. The variation of the minimizing voltage itself produces a second term, estimated in Section~\ref{sec:flow}.

We work on arbitrarily large tori at fixed positive \(y\) before removing the volume. Throughout the main proof unqualified spatial norms are normalized by volume, with the exception of local box sums and the Hilbert--Schmidt norm. At positive height the resolvent has exponential decay bounded by \(C y^{-1}e^{-cy\,d}\), obtained by conjugating the hopping by an exponential of a Lipschitz distance with slope \(cy\) and using the inverse identity. The same argument compares resolvents in a common interior of two volumes by cutting the boundary edges. Thus we can test the inner patches used below, of side at most \(O(y^{-14})\), on comparison copies of side comparable to \(y^{-20}\) with the seam at distance comparable to \(y^{-20}\) from the patch. The failure events must refer to the copied disorder and the physical tests. Dependence on a global choice of voltage is addressed by (V1) below.

\subsection{The imposed wave and the optimized voltage}
For an imposed voltage \(f_x^0=e^{ik\cdot x}/(i l)\), with \(l=|k|>0\), the expected infinite-volume energy is exactly \(Q_y(k)\). In this formula \(i=\sqrt{-1}\). The correction to this voltage may depend on every site energy. A small deterministic penalty makes the optimum unique and bounds its response to changes in the sample.

Choose \(3/8<\alpha<1/2\) sufficiently close to \(1/2\), then \(0<\beta<3\alpha-1\). Take a nonzero grid frequency k with \(l^2\le C_0 y\), and use normalized counting measure for Fourier inner products. Set
\[
 V=\min_{\phi}\{ Q(f^0+\phi)+y^\beta A_y^{\rm reg}(\phi)\}.            \tag{3}
\]
Use complex Fourier coefficients in the cube \(|\theta|_\infty\le y^\alpha\), omitting zero and \(k\) for the correction. For small \(y\) the cube contains \(k\). The positive penalty gives a unique smooth minimizer for fixed subspace. Use \(f\) for the full optimized voltage. Uniformly in volume \(\mathbb E V\le C\) for sufficiently large tori at each \(y\) by H1, using torus distances for the bare wave. Indeed the nearest-image phase difference divided by \(l\) is bounded by the distance and exponential decay transfers this bound. Also \(V\le C y^{-2}\) deterministically by the phase commutator. All bounds polynomial in \(1/y\) below are independent of inverse wave number.

The superscript on \(f^0\) denotes the imposed wave, and \(V\) without a site index denotes the minimum in (3). The correction has no component at the imposed frequency. The zero mode is excluded to remove the additive freedom. In particular \(V\le Q(f^0)\). The next step uses the deterministic limit \(v(y,k)\) of \(V\) at fixed positive y and nonzero k. Its existence and concentration are established in Section~\ref{sec:random}.

\section{How voltage relaxation determines the diffusion law}\label{sec:match}
We now isolate the argument that fixes the profile. The estimates we defer to the technical sections concern only voltages at positive resolution. No limiting distribution enters those estimates.

\subsection{The fluctuation left by the imposed wave}
In the infinite-volume notation of Section~\ref{sec:bridge}, set \(u=u_y(k)\) and
\[
 d_y=\E(q_0-u)=l^2 Q_y(k)/y,\qquad
 Z_y=c^{-1}\E\left[a_0\left|q_0-u-\frac{q_0}{p}d_y\right|^2\right].
\]
If every column had the same normalized profile, then \(u/q_0\) would equal \(1-d_y/p\) and \(Z_y\) would vanish. The weight \(a_0\) comes from the stationary variation. The quantity \(d_y\) is real by reflection.

\begin{proposition}[Cost comparison]\label{prop:cost}
Under H1--H4, fix a bound on \(l^2/y\), and let \(v(y,k)\) be the thermodynamic limit of the minimum in (3). Then \(0\le v(y,k)\le Q_y(k)\). With the dot denoting differentiation in the direction of decreasing \(y\), for some \(b>0\),
\begin{align*}
 \dot v(y,k)&\ge -\frac{l^2 v(y,k)^2}{p y^2}-C y^{b-1},\\
 \dot Q_y(k)&= -\frac{l^2 Q_y(k)^2}{p y^2}-\frac{Z_y}{l^2}+O(y^{b-1}).
\end{align*}
The first inequality is understood after integration over any compact positive interval. Moreover, once the limit \(K_*\) has been obtained from the second equation, one has for some \(b'>0\)
\[
         K_*\le \liminf_{k\to0} v(t,k)+Ct^{b'}
\]
at every sufficiently small fixed \(t>0\).
\end{proposition}
The first two estimates are proved in Section~\ref{sec:flow} using Sections~\ref{sec:random}--\ref{sec:current}. Section~\ref{sec:freeze} proves the last one. This order avoids assuming existence of \(K_*\) in deriving the differential equations.

\subsection{The limiting conductivity}
Fix \(0<h<t\). Drop the nonpositive terms in the second equation and let \(k\to0\) at fixed endpoints. This gives
\[
 K(h,E)\le K(t,E)+C(t^b-h^b)/b .
\]
Thus \(K(y,E)+Cy^b/b\) is nondecreasing in \(y\). By H1, \(K_*(E)=\lim_{y\downarrow0}K(y,E)\) exists and is positive and finite. Hence \(\Sigma=2K_*/\pi\). To identify this coefficient with the width of a heat kernel, we must still follow the wave down to \(y\) comparable to \(l^2\).

\subsection{An integrated estimate with a sign}
Set \(k=\sqrt h\,\xi\), with \(0<|\xi|<\infty\), and hold this wave vector fixed throughout \([h,t]\). Write \(\Delta_y=Q_y(k)-v(y,k)\). Subtract the two integrated estimates. The common quadratic terms contribute
\(-l^2(Q_y+v)\Delta_y/(p y^2)\le0\).
Consequently
\[
 0\le\Delta_h+\int_h^t Z_y/l^2\,dy
    \le\Delta_t+Ct^b. \tag{4}
\]
At fixed \(t\), the upper limit of \(\Delta_t\) as \(h\downarrow0\) is at most \(K(t,E)-K_*(E)+Ct^{b'}\). Letting \(t\downarrow0\) gives
\[
  \lim_{t\downarrow0}\limsup_{h\downarrow0}\int_h^t Z_y/l^2\,dy=0 .
\]
The coefficient of the quadratic term must be the same in both estimates. A fixed discrepancy in that coefficient could leave an error of order \(l^2\int_h^t y^{-2}dy\), which does not vanish.

\subsection{The mean profile and the sample profile}
The comparison equation \(\dot q=-l^2 q^2/(p y^2)\) is contractive on nonnegative values. With initial value \(Q_t(k)\), its solution at \(h\) is
\[
 \frac{Q_t(k)}{1+l^2 Q_t(k)\int_h^t (p(y,E)y^2)^{-1}dy}.
\]
The absolute error in replacing \(Q_h(k)\) by this expression is at most the integral of \(Z_y/l^2\) plus \(Ct^b\), by the sign of the difference of the two squares. Since \(h\int_h^t(p(y,E)y^2)^{-1}dy\to1/p_*(E)\), the ordered limits yield
\[
 Q_h(\sqrt h\,\xi)\longrightarrow
 \frac{K_*}{1+|\xi|^2 K_*/p_*}. \tag{5}
\]

\begin{figure}[tb]
\centering\includegraphics[width=.96\linewidth]{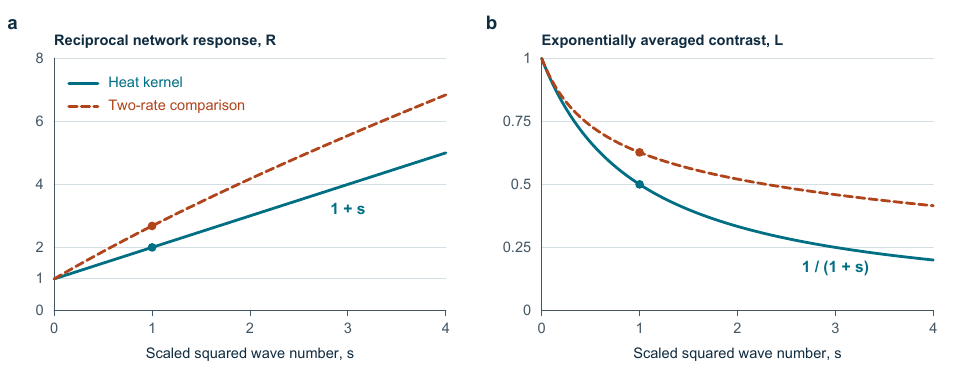}
\caption{At a fixed energy put \(s=D(E)|\xi|^2/2\). The normalized reciprocal energy \(R=\lim_{h\downarrow0}K_*/Q_h(\sqrt h\,\xi)\) is \(1+s\), giving exponentially averaged contrast \(L=1-s/R\). The dashed comparison uses two equally weighted diffusivities \(D/10\) and \(19D/10\) at one energy, distinct from the mixture over energies in (I). The two curves in the right panel have the same slope at zero and different values at \(s=1\).}
\label{fig:profile}\end{figure}

In reciprocal form (5) reads
\[
 \lim_{h\downarrow0}\frac{1}{Q_h(\sqrt h\,\xi)}
 =\frac{2}{\pi\Sigma(E)}+\frac{|\xi|^2}{\pi\rho(E)},\qquad \xi\ne0.
\]
Thus the limiting conductivity fixes the intercept and the density of states fixes the slope as a function of \(|\xi|^2\). Figure~\ref{fig:profile} illustrates why knowledge of the intercept alone does not identify the profile.

It remains to control the single column at the endpoint. For \(h\le y\le(1+\eta)h\), the resolvent identity bounds the change in \(\sqrt y\,G_y\delta_0\) by \(C\eta\sqrt{q_0(h)}\) in norm. Hence \(u\) and \(q_0\) vary by \(O(\eta)\) in disorder \(L^2\), by H1. The same modulus holds for \(p,c\) and then for \(\sqrt{Z_y}\). Thus
\[
 \sqrt{Z_h}\le C\eta+
 \left(\frac{|\xi|^2}{\eta}\int_h^{(1+\eta)h} Z_y/l^2\,dy\right)^{1/2}.
\]
First take \(h\downarrow0\) and then \(\eta\downarrow0\). Remove the weight \(a_0\) by restricting to \(a_0\ge\delta\) and using Cauchy--Schwarz on its complement, whose probability tends to zero. Equation (5) and the definition of \(d_y\) now give
\[
 \E\left|h\sum_j |G_{j0}(E+ih)|^2e^{i\sqrt h\,\xi\cdot j}
 -\frac{q_0(h,E)}{1+|\xi|^2 K_*/p_*}\right|\longrightarrow0. \tag{6}
\]
For \(\xi=0\) the equality already holds at every height by the resolvent identity. This proves the pointwise part of Proposition~\ref{prop:column}. The next section treats varying energies.

\section{Continuity in energy and normalization}\label{sec:energy}
The narrowing-window statement requires uniformity in the choice of energy. Rather than differentiating the final response near the real axis, we perturb the spectral parameter at a fixed earlier resolution. This also proves continuity of the limiting diffusion coefficient.

\subsection{Varying the energy before removing the resolution}

Let \(Q_{t,E}(k)\) be the expected bare wave cost and \(v_{t,E}(k)\) the infinite-volume optimized cost. At a fixed \(t\), changing \(E\) by \(d\) changes both positive costs by factors between \((1+|d|/t)^{-4}\) and \((1+|d|/t)^4\). Indeed the commutator at the new energy is the old commutator multiplied on the left and right by \(I+d G_{t,E+d}\). Reverse the roles for the lower estimate. The penalty has no \(E\) dependence and the comparison survives minimization, expectation and the volume limit. No inverse wave number enters.

Take any deterministic \(E_n\to E\), \(h_n\downarrow0\), \(k_n=\sqrt{h_n}\xi\), \(\xi\ne0\). Run (4) at energy \(E_n\) throughout the interval \([h_n,t]\). At fixed \(t\) the preceding comparison, the bare second moment and (V13) at \(E\) give
\[
 \limsup_n\left(Q_{t,E_n}(k_n)-v_{t,E_n}(k_n)\right)
 \le K(t,E)-K_*(E)+Ct^{b'}.
\]
Hence the integrated fluctuation tends to zero in the ordered limits. In the contraction argument for (5), \(h_n\int_{h_n}^t dy/(p(y,E_n)y^2)\to1/p_*(E)\) by the compact-uniform diagonal comparison. The endpoint argument uses the same fixed energy \(E_n\) on the entire short height interval. We obtain
\[
 Q_{h_n,E_n}(k_n)\to
 \frac{K_*(E)}{1+|\xi|^2K_*(E)/p_*(E)},\qquad
 h_n\sum_j e^{ik_n j}|G_{j0}(E_n+i h_n)|^2-
 \frac{q_0(h_n,E_n)}{1+D(E)|\xi|^2/2}\to0
\]
with the second convergence in disorder \(L^1\). Only the error constants in the local estimates have to hold on a common compact set. The random events need not hold at all energies simultaneously.

For any such sequence of energies, choose the heights small enough, separately at each \(E_n\), to attain (5) at \(E_n\) to within \(1/n\). Strict monotonicity of the displayed rational function in \(K\), its bounded argument and continuity of \(p_*>0\) give continuity of \(K_*\) and \(D\). Corrected monotonicity makes the convergence of \(K(y,E)\) uniform on compact energy sets by Dini's theorem. For this last step use (V12) on each fixed interval, drop the loss, send \(k\) to zero and add \(C y^b/b\) to \(K\). Also (6) now has an error tending to zero uniformly in deterministic energies on each compact, in the sense of the supremum of expectations. This does not put a supremum inside the expectation.

\subsection{Nonzero normalization}

For each fixed \(E\) in the interval use H1 on the infinite sample. It gives an \(L^1\) limit \(q_{*,i}(E)\ge0\) uniform on compact sets in \(E\) and continuity in \(L^1\). Continuity follows by uniform approximation in mean by positive-height diagonal entries. For the conclusions at almost every \(E\) one could instead use ordinary boundary convergence and the uniform second moments. We explain why the limit has strictly positive mass at a given site for almost every \(E\), a stronger statement than positivity of the average alone.

Work at a deterministic \(E\) outside a null set. All matrix element boundary values exist finitely, and for every \(i,j\) the boundary entry is nonzero almost surely, by the boundary uniqueness argument in Section~\ref{sec:packet}. The boundary imaginary matrix is positive semidefinite on finite vectors. If \(q_{*,i}=0\) the entire imaginary row i vanishes. Suppose also \(q_{*,j}>0\). Resample site \(j\) with change \(s\). By the rank-one formula the new imaginary diagonal at i is
\[
 \frac{s^2 G_{ij}(E+i0)^2\,q_{*,j}}
 {|1+sG_{jj}(E+i0)|^2}>0
\]
for almost every replacement, since \(G_{ij}\) is then real and nonzero. The diagonal at \(j\) stays positive. On each fiber in the \(j\) variable where the joint event had positive conditional probability, choose one such value. The same formula then shows the event has conditional probability zero, a contradiction. A countable union rules out any mixed pattern of zero and positive sites. Ergodicity and \(p_*>0\) exclude all zero. Thus \(q_{*,0}>0\) almost surely at almost every \(E\). We use this qualification when dividing by a limiting random mass, never a lower bound uniform over samples.

The density convention is \(p_*=\pi\rho\), \(D=2K_*/p_*\), and \(\Sigma=2K_*/\pi\). In particular none of these continuity arguments give an explicit convergence rate or a positive lower bound outside the stated compact intervals.

\section{From the resolvent to a prescribed time}\label{sec:packet}\label{sec:window}
Two operations separate Proposition~\ref{prop:column} from a photograph of the packet. A coherent source requires interference terms between distinct initial sites. An image records one time, whereas the resolvent gives an exponentially weighted time average. We recover the interference terms by varying one site and remove the average by controlling the motion of a spatial Fourier mode. We treat fixed and narrowing filters together.

\subsection{Recovering interference from one-site replacements}
Work at almost every energy in the stated band. For fixed \(i\),\(j\) the boundary value \(G_{ji}(E+i0)\) exists, is finite and is nonzero almost surely. To see this, first fix the environment. The entry is a linear combination of scalar Herglotz functions by polarization. Each is a quotient of bounded analytic functions by the Cayley transform. Fatou's boundary theorem and uniqueness for bounded analytic functions give the assertion outside a null set, provided the entry is not identically zero. Indeed at large imaginary argument the first nonzero term in its expansion counts shortest lattice paths with a common sign. Use Fubini and countability. The uniqueness statement here also follows from Jensen's formula, since a nonzero bounded analytic function cannot have log modulus tending to minus infinity on a set of positive measure.

Let \(W\) be multiplication by either cosine or sine of \(\sqrt h\,\xi\cdot x\), and \(b\) the corresponding real or imaginary part of \((1+|\xi|^2 K_*/p_*)^{-1}\). Set
\[
            M=hG^*(W-b)G.
\]
By (6) and translation, each fixed \(M_{ii}\to0\) in mean. The change of phase origin tends to zero. Resample the potential at \(j\) twice independently from the uniform law, giving increments \(s_1,s_2\) relative to the original one. For either increment \(s\),
\[
     G'\delta_i=G\delta_i-z_s G\delta_j,\qquad
     z_s=\frac{sG_{ji}}{1+sG_{jj}},\qquad
     M'_{ii}=M_{ii}-2\Re(z_s M_{ij})+|z_s|^2 M_{jj}.                \tag{7}
\]
Use the convention conjugate linear in the first slot. All three diagonal assertions hold jointly in probability by the unchanged marginal laws. Both \(z\)'s have finite limits almost surely by conditioning on the original sample. When \(\Im G_{jj}(E+i0)>0\), their limits are linearly independent over the reals: the ratio has nonzero imaginary part since the two changes are distinct and nonzero almost surely. Thus (7) forces \(M_{ij}\to0\) in probability there by inversion with a random finite condition number. On the complementary event use \(|M_{ij}|\le2\sqrt{q_i q_j}\). Uniform integrability follows by the diagonal moment bounds. This establishes the off-diagonal assertion in mean. One may first truncate the inverse condition number and the \(z\)'s and then let the thresholds grow. No moment assumption on that inverse is needed.

Together the two observables give the resolvent law for every fixed finite source, with the matrix \(\Im G\) in place of the diagonal \(q\) since \(hG^*G=\Im G\). This asserts convergence for each fixed test, without a uniform operator-norm claim.

\subsection{The transformed profile}
Let \(\psi_T\) denote either the fixed finite preparation of Theorem~\ref{thm:main} or the shrinking window in Theorem~\ref{thm:prep}. In the latter case write \(g(a)=w^{-1/2}f((a-E_0)/w)\). For a fixed \(\xi\) put \(W_T=e^{i\xi\cdot X/\sqrt T}\) and
\[
 Z_T(s)=\langle U_{sT}\psi_T,W_T U_{sT}\psi_T\rangle .
\]
The desired limit at \(s=1\) is \(Z(1)\), where
\[
 Z(s)=\int e^{-sD(E)|\xi|^2}\,d\nu(E),\qquad
 \nu=\begin{cases}
    \mu_\psi & \text{fixed preparation},\\
    r_\omega\delta_{E_0},\quad r_\omega=q_{*,0}(E_0)/\pi
          & \text{shrinking window}.
 \end{cases}\tag{8}
\]
For a point source the spectral measure has density \(q_{*,0}(E)/\pi\) on the band. Integrate its Poisson transform against smooth compact tests, use H1, and take a countable determining family. The density has a continuous version as an \(L^1\)-valued function by Section~\ref{sec:energy}. Consequently \(\|\psi_T\|^2\to\nu(I)\) in mean in either case. Positivity at almost every prescribed energy was shown in Section~\ref{sec:energy}.

For \(\gamma>0\), let \(h=\gamma/(2T)\) and \(L_h(x)=h/(x^2+h^2)\). Plancherel on the positive time half-line gives
\[
 \gamma\int_0^\infty e^{-\gamma s}Z_T(s)\,ds
   =\frac h\pi\int_{\mathbb R}
        \langle G(E+ih)\psi_T,W_TG(E+ih)\psi_T\rangle\,dE .
\]
Replace each filter \(g(H)\) inside this pairing by the scalar \(g(E)\). Here and below a fixed filter can be treated as a bump of fixed width. By spectral averaging the integrated mean squared error for the corresponding vector, with weight \(h/\pi\), is at most
\[
 C_\lambda\int L_h(u)\|g(\cdot+u)-g\|_{L^2}^2\,du
 \le C_{\lambda,f}\int L_h(u)\min(1,u^2/w^2)\,du=O(h/w).
\]
Both vector norms are bounded in the same integrated mean-square space, so Cauchy--Schwarz controls the pairing. For a finite sum use the triangle inequality over its sites.

For a fixed preparation apply (6) and (7) at \(\sqrt{2/\gamma}\,\xi\) and use dominated convergence on the common energy support. The Poisson smoothing of each spectral matrix element can be removed against the continuous compact test \(\overline f_i f_j\gamma/(\gamma+D|\xi|^2)\). For a narrowing window use the compact-uniform mean error in (6) under \(|g(E)|^2dE\), then the continuity of \(D\) and of the diagonal in mean. This proves, in disorder \(L^1\),
\[
 \gamma\int_0^\infty e^{-\gamma s}Z_T(s)\,ds
 \longrightarrow \int\frac{\gamma}{\gamma+D(E)|\xi|^2}\,d\nu(E)
 =\gamma\int_0^\infty e^{-\gamma s} Z(s)\,ds . \tag{9}
\]

\subsection{A single estimate for the cost of preparation}
For a coordinate \(X=X_j\), write \(M\) for the positive joint spectral measure of left and right multiplication by \(H\) on the vector \(i[H,X]\) in the tracial Hilbert space. The measure is symmetric since the velocity is self-adjoint. By Fourier inversion and Duhamel's formula for the bounded velocity, with the continuous divided difference on the diagonal,
\begin{align*}
 \|[X,g(H)]\|_{2,\mathcal T}^2
 &=\int\left|\frac{g(a)-g(b)}{a-b}\right|^2 dM(a,b),\\
 \int L_y(a-u)L_y(b-u)\,dM(a,b)&=2K(y,u).
\end{align*}
The second identity follows by applying the same calculation to a resolvent. The filter obeys the pointwise bound
\[
 \left|\frac{g(a)-g(b)}{a-b}\right|^2
 \le \frac{C_f}{w}L_w(a-E_0)L_w(b-E_0). \tag{10}
\]
To see this, rescale to unit width. If both arguments lie within twice the support radius (chosen at least one), use the bounded derivative. If the larger argument in modulus is farther away, the difference is zero unless the other lies in the support. The separation is then at least half the larger modulus. This proves (10) for a bump centered at \(E_0\), including its tails. In particular the initial squared position cost is \(O(1/w)\).

The same inequality controls replacement of the filter under the two resolvents. Define
\[
 I_h=\int dE\int L_h(a-E)L_h(b-E)|g(b)-g(E)|^2\,dM(a,b).
\]
Use \((b-E)^2 L_h(b-E)\le h\) in (10), followed by
\(L_h*L_w=\pi L_{h+w}\le 2\pi L_w\) for \(h\le w\). We obtain directly
\begin{align*}
 I_h&\le\frac{\pi C_f h}{w}
       \int L_{h+w}(a-E_0)L_w(b-E_0)\,dM(a,b)\\
    &\le \frac{4\pi C_f h}{w}K(w,E_0).
\end{align*}
Thus \(Tw\to\infty\) makes both the scaled initial second moment and this error vanish. The estimate uses no current bound outside the selected band. For any fixed filter supported there, take a fixed width containing the support and a center in the band. At a fixed positive width the resolvent bound alone makes \(K(w,E_0)\) finite.

\subsection{The time modulus and the second moment}
Put \(m_T(s)=T^{-1}\|[X,U_{sT}]g(H)\|_{2,\mathcal T}^2\) for one filter. Plancherel gives
\[
 \gamma\int_0^\infty e^{-\gamma s}m_T(s)\,ds
 =\frac1{\pi hT}\int dE\int L_h(a-E)L_h(b-E)|g(b)|^2\,dM(a,b).
\]
The square roots of the integrals with \(g(b)\) and \(g(E)\) differ by at most \(\sqrt{I_h}\). The latter integral is \(2\int |g(E)|^2 K(h,E)\,dE\). It converges to \(2\mathcal K\), where \(\mathcal K\) is \(\int |g(E)|^2K_*(E)\,dE\) for a fixed filter and \(K_*(E_0)\) in the shrinking case. The transformed limit is \(4\mathcal K/(\pi\gamma)\).

For fixed \(T\), \(\sqrt{m_T}\) is even and subadditive by the product rule for commutators, cyclicity and commutation of the filter with \(U\). For \(0\le s\le d\), average \(m_T(s)\le2m_T(u)+2m_T(u-s)\) over \(d\le u\le2d\). This yields
\[
 \sup_{0\le s\le d} m_T(s)
 \le\frac4d\int_0^{2d}m_T(u)\,du
 \le\frac{4e^2}{d}\int_0^\infty e^{-u/d}m_T(u)\,du .
\]
The upper limit as \(T\to\infty\) is \(O(d)\). The reverse triangle inequality for the square roots gives asymptotic equicontinuity on compact intervals. Subdivision into unit intervals gives a uniform quadratic growth bound for large \(T\). Hence every subsequential compact limit is determined by its Laplace transform, and \(m_T(s)\to4\mathcal K |s|/\pi\). Adding back \([X,g(H)]\) changes the rescaled root mean square by \(O((Tw)^{-1/2})\). The initial site contributes at most a fixed spatial shift for each component. At \(s=1\) the expected coordinate moment therefore agrees with that of the proposed limiting measure for each single source.

It remains to remove the time average from (9). By unitarity and Cauchy--Schwarz,
\[
 \mathbb E|Z_T(s+b)-Z_T(s)|
 \le (\mathbb E\|\psi_T\|^2)^{1/2}
       (\mathbb E\|[W_T,U_{bT}]U_{sT}\psi_T\|^2)^{1/2}.
\]
For each filtered site the second squared norm after expectation equals \(\|[W_T,U_{bT}]g(H)\|_{2,\mathcal T}^2\). Indeed, stripping the left phase gives a covariant operator and cyclicity removes the base time. Use
\[
 [W_T,U_{bT}]g(H)=[W_T,U_{bT}g(H)]-U_{bT}[W_T,g(H)]
\]
and bound each phase difference by \(|\xi||x-j|/\sqrt T\). The preceding moment bound, summed over coordinates and then over the finitely many sources, gives a modulus with upper limit \(O(\sqrt d)\) for \(|b|\le d\). This is the tracial continuity argument of \cite{goel} in the present normalization.

The functions \(e^{-ns}\), \(n=1,2,\ldots\), span a dense subspace of \(L^1(0,\infty)\), by substituting \(x=e^{-s}\) and approximating by polynomials after factoring out \(x\). Bounded expected mass permits testing (9) against all integrable time weights. Average on an interval about one, take \(T\to\infty\), then shrink the interval. We obtain \(Z_T(1)\to Z(1)\) in disorder \(L^1\).

\subsection{From contrast to spatial measures}
Fourier inversion gives convergence in mean for smooth compact spatial tests. Approximation and the mean mass bound extend this to continuous compact tests. For each individual source, the expected second moment agrees in the limit with that of the proposed measure. Subtract a continuous compact truncation of each coordinate square and use positivity. This makes the expected second-moment tails vanish in the ordered limits. For a coherent sum the intensity is bounded by the number of terms times the sum of their intensities, so the same tail estimate applies. This proves convergence in mean for bounded continuous tests and coordinate second moments. On the event of positive limiting mass first restrict to masses bounded away from zero, then remove this restriction. A countable determining class and the second-moment criterion for quadratic Wasserstein convergence give the normalized assertion in probability.

For bounded spatial tests the fixed-preparation statement further extends to any fixed random initial state of finite expected squared norm with spectral support in \(I\). Approximate by finite spatial sums with bounded random coefficients, then apply a smooth compact filter tending to one on the input band. Polarization on deterministic sums permits bounded random coefficients. Both the observed and the limiting pairings are continuous on bounded sets in mean-square norm by unitarity and spectral calculus. Such initial states need not have a finite second moment.

\section{Two frequencies and causal excitation}\label{sec:pulses}
For a pulse of duration \(1/h\), frequencies separated by order h contribute on the same scale. We first calculate their interference. The resulting formula determines the image of an arbitrary causal pulse by linearity and approximation.

\subsection{The response to two nearby frequencies}

Take a point source at zero and \(W_h=e^{i\sqrt h\,\xi\cdot X}\). For \(\Im z>0>\Im w\) define
\[
 F_h(z,w)=h\sum_x e^{i\sqrt h\,\xi\cdot x}
     G_{x0}(E+hz)G_{x0}(E+hw).
\]
By Section~\ref{sec:energy} we obtain the following extension of (6), locally uniformly in \(z\),\(w\) in disorder \(L^1\),
\[
 F_h(z,w)\longrightarrow
 \frac{2 q_{*,0}(E)}{D(E)|\xi|^2-i(z-w)}.                     \tag{11}
\]
Here \(h\to0\), \(E\) is fixed, the diagonal limit is as in Section~\ref{sec:energy}, and the Hamiltonian is real symmetric. The conjugate is on the lower-half-plane column. For \(z=x+i b,\ w=\bar z\), apply (6) at \(E+hx\) and height \(b h\) with wave vector \(\xi/\sqrt b\). Compact stability and continuity of the diagonal in mean give (11) on this real two-dimensional set.

The continuation requires an argument for \textbf{strong} \(L^1\) convergence. Subtract the claimed limit, multiply by an arbitrary complex sample-dependent \(Y_h\) with \(|Y_h|\le1\), independent of the variables \(z\),\(w\), and take expectation. On compact subsets these scalar holomorphic functions are locally uniformly bounded by Ward and the bounded mean of \(q\) at both heights. Holomorphy follows at fixed \(h\) from local deterministic resolvent bounds. Every subsequential normal-family limit vanishes on \(w=\bar z\). In the variables \((z+w)/2,(z-w)/(2i)\) this set contains a real open rectangle. Two successive one-variable identity theorems and connectedness give zero identically. Taking the phase of the error at any sequence of evaluation points as the conjugate test \(Y_h\) proves the assertion. Merely continuing an ensemble average would lose the sample result.

For equal amplitude loss \(h\) and a frequency difference \(\Omega h\) take \(z=\Omega/2+i\), \(w=-\Omega/2-i\). Divide by the zero spatial mode at that same detuning. On the positive-mass event the ratio tends in probability to
\[
 R=\frac{2-i\Omega}{2+D|\xi|^2-i\Omega},\qquad
 (2-i\Omega)(R^{-1}-1)=D|\xi|^2.                             \tag{12}
\]
Use the opposite phase convention by conjugating the whole expression. The zero-mode formula follows independently from the resolvent identity, providing a check before any fit. Denominators can be clipped away from zero and the clipping removed after the limit. We do not claim convergence of expectations of inverse intensities.

\subsection{A coherent pulse whose duration scales with the observation time}

For \(a\in L^2(0,\infty)\) set \(F_a(u)=\int_0^\infty a(s)e^{-ius}\,ds\) with the \(L^2\) convention. Write
\[
 \psi_h(a)=h^{-1/2} F_a((H-E)/h)\delta_0 .
\]
For an integrable pulse this is a coherent drive of amplitude \(\sqrt h\, a(ht)\) at elapsed times \(t\ge0\) before observation in the rotating frame. For general profiles use the mean-square limit. For any fixed \(a,b\),
\[
 \langle\psi_h(a), W_h\psi_h(b)\rangle
   \longrightarrow 2q_{*,0}(E)\int_0^\infty
         \overline{a(s)}b(s)e^{-D(E)|\xi|^2s}\,ds                \tag{13}
\]
in disorder \(L^1\). For \(b(s)=e^{izs}\) the wave is \(-i\sqrt h\,G(E+hz)\delta_0\). The bra supplies \(w=\bar z_a\). Equation (11) is exactly (13) on such pairs. Density of decaying exponentials follows by testing orthogonality to \(e^{-ns}\), \(n\ge1\), and \(x=e^{-s}\). Single-site spectral averaging gives
\[
 \mathbb E\|\psi_h(a)\|^2\le \frac{2\pi}{2\lambda}\|a\|_{L^2}^2.
\]
This proves continuity of both sides by Cauchy and extends (13) to all stated pulses. This density argument uses one time half-line only. Arbitrary filters of width \(h\) with both signs of time would require an extra cross estimate.

Consequently the rescaled spatial measure for a single pulse is a mixture of heat kernels of ages \(s\) with weights \(2q_{*,0}|a(s)|^2 ds\). After a wait \(\tau/h\), replace \(s\) by \(s+\tau\) in the heat kernel, by translating the pulse to the right. At almost every fixed \(E\) the mass can be divided out in probability by Section~\ref{sec:energy}. The preparation phase cancels in the limiting spatial law even though the drive was coherent throughout. The waiting-time ratio is a single exponential for every nonzero pulse. This is a one-observation-time statement for each fixed waiting time, not a stochastic process limit.

\subsection{Controlling the second moments of pulses}

For one exponential \(a=e^{izs}\), \(b=\Im z>0\), the expected second moment in each coordinate after rescaling is \(2 K(bh,E+h\Re z)/b^2\). It tends to \(2K_*(E)/b^2\) by Section~\ref{sec:energy}. This agrees with (13) since \(\int_0^\infty s e^{-2bs}ds=1/(4b^2)\). Fourier inversion and bounded mass in expectation give convergence against compact tests, then positive truncation gives convergence of the sample second moments in \(L^1\). For finite sums dominate the tails by the sum of component intensities times the term count.

Here is a sufficient density argument for smooth compact pulses on the closed half-line, allowing \(a(0)\ne0\). Write \(a(s)=e^{-s}g(e^{-s})\) with smooth \(g\) on \([0,1]\) vanishing near zero. Approximate \(g\) in \(C^2\) by polynomials. The error pulse \(r\) and its first two derivatives are bounded by \(C\epsilon e^{-s}\). For \(F=F_r\), integration by parts gives
\[
 |F(u)|\le C\epsilon/(1+|u|),\qquad |F'(u)|\le C\epsilon/(1+|u|)^2.
\]
The second bound uses \(sr(s)=0\) at zero. Thus
\[
 \left|\frac{F(u)-F(v)}{u-v}\right|
 \le \frac{C\epsilon}{\sqrt{1+u^2}\sqrt{1+v^2}} .
\]
Use the derivative for nearby points and the individual bounds if the separation exceeds half the larger of \(1+|u|,1+|v|\). With \(M\) the positive two-energy measure for one velocity component as in Section~\ref{sec:window}, the rescaled second moment error in squared vector norm is bounded by
\[
 h\mathbb E\|X_j\psi_h(r)\|^2
 \le C\epsilon^2 \int L_h(a-E)L_h(b-E)\,dM(a,b)
 =2C\epsilon^2 K(h,E).
\]
This follows by the tracial divided-difference formula with \(L_h(x)=h/(x^2+h^2)\), including the continuous diagonal. The bound is uniform. Pass by Cauchy to the sample moments and to the Gaussian mixtures. In particular quadratic Wasserstein convergence in probability after normalization holds for these smooth pulses. For a fixed positive waiting shift this argument covers smooth zero-extended pulses. Formula (13) itself does not require smooth turn-on or turn-off.

The conclusions here require the diagonal comparison, mean velocity bound and stability of (6). We have not assumed independence of two tones, random input phases or a phenomenological diffusion equation.

\subsection{A finite illuminated spot}

The source need not be one site. At almost every fixed \(E\) and for a deterministic source \(c\) of fixed finite support, replace the scalar diagonal in (11)--(13) by
\(q_{*,c}=\langle c,\Im G(E+i0)c\rangle\), and use the actual conjugate of the bra field for complex \(c\). For the diagonal set of \(z\),\(w\) used to start the analytic argument, apply the two replacements in Section~\ref{sec:packet} at the shifted energy and height. The finite list of boundary entries converges nontangentially at almost every \(E\). Ward and the diagonal moments give uniform integrability, since a squared column norm with input \(c\) is bounded by a fixed multiple of the sum of the site column norms squared. Use the same bound for spectral averaging, normal families and passage to general causal pulses. A source of fixed shape in \(\ell^1\) can be truncated for bounded spatial tests since the square root of the averaged squared error is at most the \(\ell^1\) norm of the source tail times the one-site bound. Normalize on the event of positive limiting mass. A spatially uniform infinite plane wave, a source whose diameter scales with the observation length, and a cloud changing shape during transfer require other estimates.

\section{Two pulses with identical energy populations}\label{sec:experiment}
The diffusion law leaves a distinction between preparing a packet and driving it. For a fixed initial state in Theorem~\ref{thm:main}, the limiting profile is determined by its spectral measure. For a drive of duration comparable to the observation time, two states can have identical spectral measures and different limiting profiles. The preparations now vary with the observation scale.

Expansion measurements in disordered optical potentials probe the spreading of matter waves~\cite{kondov,semeghini}. Radio-frequency loading of ultracold atoms provides a physical motivation for separating these effects \cite{yu,banon}. Use the unit interval in scaled age, with zero the time of readout. Compare two source amplitudes \(a(s)\) and \(\widetilde a(s)=\overline{a(1-s)}\). Since
\[
 F_{\widetilde a}(u)=e^{-iu}\overline{F_a(u)},
\]
the two preparations place the same mass in every spectral projector. This is an exact identity at each duration for any static Hamiltonian and any common source.

Now choose a smooth real even lobe b, supported in \([-0.03,0.03]\) and normalized by \(\int |b|^2=1\). Let \(b_j(s)=b(s-s_j)\), with \(s_j=0.05+0.30j\). Set
\[
 a_\phi=(b_0+\sqrt3 e^{i\phi}b_2)/2,\qquad
 \widetilde a_\phi=(b_3+\sqrt3 e^{-i\phi}b_1)/2 .
\]
The squared envelopes assign weights \(1/4,3/4\) to ages \(0.05,0.65\) in the first drive and to \(0.95,0.35\) in the second. Both age distributions have mean \(1/2\) and the same variance. In particular (IV) predicts the same limiting mean-square radius in the two experiments.

Let \(A_\phi,B_\phi\) be their signed cosine contrasts at one scaled wave vector \(\xi\), and \(C_j\) the corresponding readings for individual lobes. Use one common normalization for all readings. Denote the average over \(\phi\) and \(\phi+\pi\) by a bar. Expanding the squared amplitudes gives
\[
 \overline A-\overline B=\tfrac14(C_0-3C_1+3C_2-C_3).
\]
This exact cancellation provides a test of the preparation and detection protocol before invoking diffusion.

\begin{figure}[tb]
\centering\includegraphics[width=.96\linewidth]{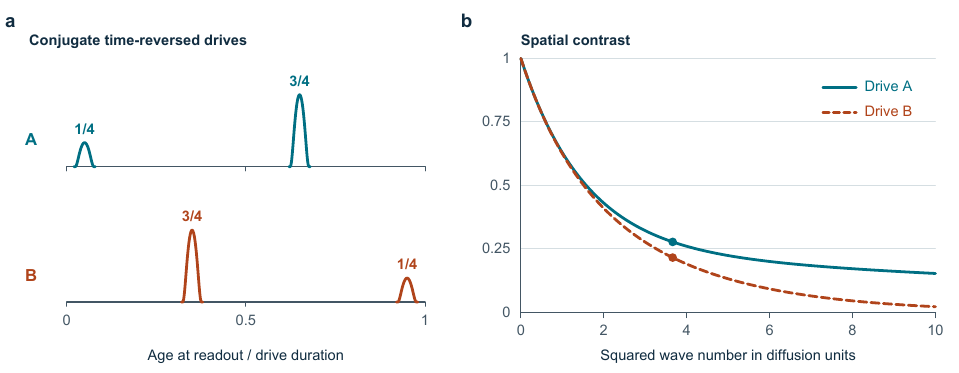}
\caption{Conjugate time reversal preserves the spectral populations. In this example it also preserves the mean age. The first panel shows integrated weights and the second shows the limiting contrasts against \(D(E_0)|\xi|^2\). Dots mark the mode with \(r=1/3\). Each amplitude lobe is proportional to \(\exp[-1/(1-z^2)]\) on \(|z|<1\) and zero elsewhere, where \(z\) is the displacement from its centre divided by \(0.03\).}
\label{fig:pulse}\end{figure}

Equation (IV) makes a further prediction. At each fixed phase the cross terms disappear in the limit because the lobes have disjoint time supports. With \(r=\exp(-0.30D(E_0)|\xi|^2)\), one has \(C_j/C_0\to r^j\), so
\[
 \frac{A_\phi-B_\phi}{A_\phi+B_\phi}
       \ \longrightarrow\ \left(\frac{1-r}{1+r}\right)^3
\]
in probability on the positive-mass event. Measuring the first two isolated lobes fixes the right-hand side (Fig.~\ref{fig:pulse}). A common post-drive wait multiplies all limiting contrasts by the same factor and leaves this ratio unchanged.

For \(r=1/3\) the right side is \(1/8\), so the ratio \(A_\phi/B_\phi\) converges to \(9/7\). This is a limiting statement for each fixed phase. The equality of the spectral populations is exact at every duration.

The contrast ratio also follows from classical diffusion of a distribution of ages. The phase-resolved comparison tests whether interference between different injection times remains visible on the measured scale. Applying this comparison to cold atoms requires control of confinement, the source state and changes of the potential during loading. The independent lattice potentials studied here differ from correlated optical speckle. We give no error estimate at laboratory times.

\section{Consequences and scope}
The width and the profile answer different questions about transport. The slope in (III) gives a current measurement integrated over the preparation. The Fourier transform of (I) determines the distribution of diffusivities weighted by the energy populations of the sample. Indeed, this transform is the Laplace transform of that distribution, and the diffusivities on the support of the preparation are bounded. For example, the variance in (II) is positive for \(u>0\) if \(D\) is not constant almost everywhere under the prepared spectral measure. No variation of \(D\) is assumed. Equation (IV) identifies a second origin of such a spread, the time spent propagating after injection.

The proof uses the time independence of the disorder twice. The paths entering the resolvent retain their coherent amplitudes. The auxiliary variation of the potential then exploits stationarity of its probability law to compare the cost of a spatial wave with a minimum taken in the same realization. It is this comparison that makes the mean current informative about the shape of one column.

The energy restriction is substantial. For a point source without a filter, an arbitrarily small fraction of mass outside the controlled interval can still contribute to the second moment. Extending the spatial law to that source requires control of the complementary energies. A second question concerns the loss of diffusion on approaching a mobility edge. The estimates used here hold on compact subsets of one weak-disorder interval. They give no critical exponent or location of the transition.

\section{A voltage chosen from the disorder}\label{sec:random}
We turn to the proof of Proposition~\ref{prop:cost}. The minimizer in (3) can concentrate where a local estimate fails. To rule this out we first replace a finite part of the disorder and bound the resulting change of the entire voltage gradient. Then we take the volume limit at a fixed frequency and height. This order is essential for the square of the minimum.
\paragraph{Reading the estimates.}
We denote a bound that is smaller than any prescribed polynomial in the height by a negligible remainder. We use normalized sums for global quadratic forms, and ordinary counting measure for sums over one spatial patch. The resolution is fixed when taking the volume limit. The bounds are then used as the resolution tends to zero.

\subsection{Influence of the disorder in one box}

For an event \(B\) determined by sites in a box of diameter \(R\),
\[
       \mathbb E 1_B |\nabla f(j)|^2\le {\rm poly}(1/y,1+R)\Pr(B)       \tag{V1}
\]
at any site \(j\). Only the diagonal changes under resampling. For clarity, write \(T f=[f,G]\), and replace the potentials in the box by fresh iid values, with change \(M\). In unnormalized norms
\[
 T'f=(I-G'M)Tf(I-MG').
\]
Let \(Z\) sum the squared row and column norms in the box of \(Tf,G^*Tf,TfG^*,G^*TfG^*\). Its expectation is polynomial by (3), the operator bound and translation covariance up to a phase. The identity bounds \(\|(T'-T)f\|_{\rm HS}\) by a polynomial times \(\sqrt Z\). For the pairing of \((T'-T)g\) with Tf use the reverse identity \(Tg=(I+GM)T'g(I+MG)\). Move the multipliers to Tf. Each term contains a restriction to the box via \(M\) and costs a polynomial times \(\sqrt Z\|T'g\|_{\rm HS}\). Subtract the Euler equations and test by \(g=f'-f\). The new quadratic form controls \(\|T'g\|_{\rm HS}^2+\sum|\nabla g|^2\) up to polynomial factors after multiplication by volume. Thus \(\sum|\nabla g|^2\le{\rm poly}(1/y)Z\). The new event is independent of the entire old sample. Bound the new gradient by the old one and this difference, then take expectations to obtain (V1).

The same estimate with polynomial costs holds for the gradients of the correction, their smooth Fourier convolutions of polynomial absolute sum by Jensen, and their weak stationary limits by testing first against bounded continuous nonnegative cylinder functions. It holds for local events after further independent stationary site evolutions by conditioning on the old sites in the box, since all extra random inputs are independent across sites. Earlier polynomial dependence on inverse height is harmless as height decreases. On positive subintervals finite-torus local kernels can be replaced by comparison copies at errors smaller than every power by scalar exponential decay. Thus the good-box uses of (V1) require no assumption about conditioning on nonlocal sweep records.

\subsection{Thermodynamic limit}

We give details in view of the nonlinear term in the drift. At fixed \(y\) and nonzero \(k\) take sides tending to infinity and grid frequencies tending to \(k\). Root at a uniform site, divide the correction gradient by the character at that site, and test against bounded continuous cylinder functions of the rooted iid sites. Extract weak limits using the gradient bound from (3), since \(m_y\ge C y\ell\) for small \(y\). This yields mean-zero fields of the infinite product law by Riesz representation. Mean zero follows from the excluded \(k\) coefficient. Neighbor translations act by \(T_j=e^{ik\cdot j}\tau_j\) where \(\tau_j\) shifts the environment. The limiting gradients obey the curl condition for these translations and have spectral support in the closed cutoff cube by testing with smooth multipliers off it. The bare increments are \((e^{ik_j}-1)/(\mathrm i l)\).

The expected cost of this limiting gradient is at most the lower limit of the expected minima. Use weak lower semicontinuity on finitely many displacements and the uniform cylinder approximation of \(G\) at positive height. For the penalty use the nonnegative jump kernel of \(y[I-y(y+\Lambda)^{-1}]\), \(\Lambda\) the positive lattice Laplacian, via the Laplace representation of its inverse. Increase the displacement set afterwards. Both costs are continuous under strong gradient convergence by exponential decay and paths at fixed \(y\). The same lower semicontinuity argument applies when \(k\) tends to zero with fixed limiting direction \(e\). There the translated gradient is ordinary, and the bare increment tends to the corresponding component of \(e\).

For recovery at nonzero \(k\), the translation spectral measures of mean-zero fields are absolutely continuous. Products of single-site orthogonal polynomials with finite nonempty support split into free translation orbits spanning the mean-zero subspace. Twisting only shifts frequencies. With smooth multipliers remove strips about the cutoff boundary and neighborhoods of zero and \(k\). The removed gradient tends to zero in squared norm. Off zero the curl identity reconstructs a square-integrable scalar by division by the sum of squared difference symbols. Approximate it by bounded cylinder fields and project again by a fixed smooth multiplier supported strictly inside the allowed region away from both points and equal to one on the retained support. Periodize, remodulate and use the same Fourier multiplier on the physical grid. These admissible tests recover the upper cost in the iterated limit by local convergence, truncation of the absolutely summable kernels and the fixed-height path bound.

It follows that the expected minimum tends to a deterministic \(v(y,k)\). To justify this assertion and concentration, define the candidate value by taking the infimum over mean-zero twisted curl-free correction gradients in the closed frequency cube, with the expected objective on path increments. Every extracted field gives the lower inequality, and the recovery construction gives the reverse one. Both comparisons work after conditioning on any translation-invariant events of probability bounded below. The rooted environment still has the iid limit because empirical bounded cylinder tests converge in mean square. The bounded recovery trials still converge in conditional mean for the same reason. A downward deviation with nonvanishing probability would give a conditional weak limit beating the infimum. An upward deviation is ruled out by a single recovery trial arbitrarily close to that infimum. Both events are invariant by uniqueness and phase covariance. Thus \(V\to v\) in probability and in second moment by its deterministic bound at fixed height. This argument handles varying grid approximants without any convergence rate.

Anticipating the comparison (L) of Section~\ref{sec:fold} and using (3), \(\mathbb E A(f)\le C y^{-o(1)}\), hence \(\mathbb E\|\nabla f\|^2\le C y^{2\alpha-1-o(1)}\). Both bounds also apply to the extracted fields by lower semicontinuity. At every fixed small \(t\), along a sequence \(k\to0\) of fixed limiting direction \(e\), take a subsequence realizing the liminf of \(v\) and then a weak limit. There is an ordinary stationary mean-zero correction gradient \(g\) in the t-band with (V1) and
\[
 \mathbb E Q_t(e+g)\le \liminf_{k\to0}v(t,k),\qquad
 \mathbb E A_t(e+g)\le C t^{-o(1)},\qquad
 \mathbb E|g|^2\le C t^{2\alpha-1-o(1)}.                             \tag{V2}
\]
Here \(Q\) and A act on increments, and A uses the finite jump average of Section~\ref{sec:fold}. For the low-frequency limit one can extract directly along a diagonal sequence of finite volumes. The extraction does not require a bound on the amplitude of the limiting corrector.

\section{Controlling voltage differences on large tori}\label{sec:fold}
The comparison (B3) holds on a polynomial-size box, whereas the wavelength of a correction can be arbitrarily large. Cutting off a nearly affine voltage at the boundary may cost as much energy as the original field. We first bound the amplitude by taking a phase. This preserves small differences, and a separate low-frequency test estimates the differences lost in taking the phase.

Use the definitions in Section~\ref{sec:setup}. The input is inequality (B3) of H3 on a comparison torus of side comparable to \(y^{-20}\), with failure probability smaller than every fixed power of \(y\). Constants in the estimates below are in dimension three at fixed weak disorder and fixed compact energy band.

For the larger physical torus take normalized spatial sums. Use \(B\) here for the uniform averaging kernel on displacements in the cube of radius \(r=\lceil y^{-1/2}\rceil\). Write
\[
 A(f)=\tfrac y2\langle\sum_z B(z)|f(x+z)-f(x)|^2\rangle .
\]
Its Fourier multiplier is comparable to \(\min(y,\ell(k))\) by Taylor expansion at zero, the continuous cube symbol on a compact annulus and the product of geometric sums outside. The same constants work on both tori. Use \(\nabla\) for the vector of positive lattice differences and put \(D=\langle|\nabla f|^2\rangle\). Thus \(D\le C y^{-1} A(f)\), and for Fourier support in \(|k|_\infty\le 2y^a\), \(0<a<1/2\), \(yD\le C y^{2a} A(f)\).

We prove the following annealed comparison
\[
                 \mathbb E A(f)\le y^{-o(1)}\mathbb E Q(f)+O_n(y^n)       \tag{L}
\]
on arbitrarily large tori for random tests with Fourier support in \(|k|_\infty\le 2y^a\), \(0<a<1/2\) fixed, obeying the local replacement bound of Section~\ref{sec:random}. Here a subpower loss permits any small prescribed exponent, and the additive remainder can be made smaller than any prescribed power by increasing the probability exponents. We prove the bounds below for real \(f\) and sum them for real and imaginary parts. We use no smoothness of the law of \(f\).

\subsection{Local transfers}

Tile by boxes I of side comparable to \(H=\lceil y^{-14}\rceil\), allowing integer roundoff. Use nested fixed enlargements with bounded overlap. For each box copy the disorder to a comparison torus, using a central cube of the given disorder and a periodic seam at distance of order \(y^{-20}\). On the good event, (B3) applies to every test supported on, say, \(3I\). The contribution of A from starts in I is exactly the same for tests agreeing on a neighborhood of I. Replacing the comparison \(Q\) by the physical \(Q\) for such supported tests costs \(O_n(y^n)\) times the squared norm of the supported test, by the exponential resolvent estimate at height \(y\). Distances exceeding \(H/10\) can also be discarded with that type of error. These are local events defined by polynomial boxes, since the conclusions of (B3) concern the matrix of the comparison torus itself. The comparison tori for different I need not be independent.

The aggregate contribution of bad boxes to \(A(f)\) is negligible by the path bound
\[
             y \sum_{x\in I,z} B(z)|f(x+z)-f(x)|^2
                    \le C\sum_{x\in 2I}|\nabla f(x)|^2
\]
and Section~\ref{sec:random}. This bound follows by coordinate paths, Cauchy and \(yr^2\le C\). For products with other random factors below the same exceptional contributions are bounded by Cauchy in probability and the spatial pairing, using only this first moment of the bad part.

\subsection{A bounded phase for small differences}

Let \(d_I\) be the root mean square of the gradient on \(5I\). For \(d_I>0\) put \(M_I=y^{-9}d_I\). If \(d_I=0\) the box contributes no jumps. Define the supported test
\[
        F_I(x)=\chi_I(x) M_I e^{i f(x)/M_I}
\]
where \(\chi_I\) equals one on \(2I\), vanishes outside \(3I\) and has Lipschitz constant \(C/H\). Small jumps \(|f(x+z)-f(x)|\le M_I\) are retained with an absolute fraction of their squared size. For all jumps the phase transformation alone is a contraction. In applying (B3), cutoff errors in \(Q\) cost at most
\[
 C |I| M_I^2 H^{-2} y^{-2}.
\]
Indeed even the deterministic bound \(\sum_j |yG_{ij}|^2 {\rm dist}(i,j)^2\le C y^{-2}\) follows by applying the resolvent commutator to a point vector with a Lipschitz distance function. The gradient term costs \(C y |I|(d_I^2+M_I^2/H^2)\). Summing and dividing by volume gives, for the small-jump part \(A_{\rm sm}\) over good boxes,
\[
 A_{\rm sm}\le y^{-o(1)}[C Q(f)+C(y+y^8)D] .                       \tag{F1}
\]
Here one uses only the part of \(Q\) with one endpoint near I for the uncut differences, then bounded overlap. The cutoff error involves the phase amplitude, never the absolute value of \(f\).

\subsection{Testing the discarded differences at low frequency}

Put \(k_c=y^{-e}/H\) with \(e=2\). Let \(g\) be the orthogonal Fourier projection of \(f\) to \(|k|_\infty\le k_c\), so \(A(f,g)=A(g)\). In this mixed pairing use (F1) on small jumps. For larger jumps use \(|\Delta f|\le|\Delta f|^2/M_I\), with \(\Delta\) the displacement by \(z\). On I the large-jump cost in absolute value before normalizing is at most
\[
        C |I|\,r\, y^9 d_I\sup_{2I}|\nabla g| .
\]
This is the point of testing against a low-frequency function. It costs one power of the large jump. Reproduce the gradient of \(g\) by a smooth multiplier equal to one on its band. The scaled kernel and summation by parts give
\[
 N^{-1}\sum_I |I|\sup_{2I}|\nabla g|^2
             \le C(1+H k_c)^d\langle|\nabla g|^2\rangle
             \le C y^{-ed} A(g) .
\]
Thus the large-jump cost summed and normalized is \(O(y^{17/2-ed/2}\sqrt{D A(g)})\). Combining the three pieces by Cauchy, then squaring, yields
\[
 \mathbb E A(g)\le y^{-o(1)} C\mathbb E[Q(f)+yD]+O_n(y^n).          \tag{F2}
\]
In particular this argument does not require a uniform gradient maximum or a fourth moment of an optimized test.

\subsection{Recovering the remaining frequencies}

Now use the \textbf{unfolded} tests \(\chi_I(f-\langle f\rangle_{4I})\). The Lipschitz cutoff cost in \(Q\) is bounded by \(C y^{-2}H^{-2}\) times the local variance deterministically. This time the crude estimate suffices because \(e=2\). For the high frequencies the normalized sum of the local variances costs at most \(C k_c^{-2} A(f)\), by Parseval and bounded overlap. For \(g\) the local variance sum costs \(CH^2 A(g)\) by Poincar\'e. The cutoff in the gradient term is smaller. However the factor \(y^{-2}\) multiplying \(A(g)\) would still lose a power. To avoid that term, apply the unfolded test \textbf{only} to \(f-g\), and bound the internal \(Q\) of \(g\) separately by the next estimate.

For low \(g\), \(Q(g)\le y^{-o(1)} A(g)\) in expectation up to negligible errors. For distances up to \(R_0=y^{-1/2-\delta}\), the row Ward bound and diagonal control give a cost at most \(C y^{-3\delta} A(g)\), using the local gradient supremum on \(R_0\)-cubes and \(R_0 k_c\ll1\). For each dyadic annulus of larger radius \(R\) through \(y^{-2}\), the corresponding cost is at most \(C A(g)\) by (B1) summed over R-cubes and the same supremum estimate, since \(R k_c\ll1\). Longer distances cost arbitrary powers times \(A(g)\) by exponential decay and the translation estimate on increments. For bad events use the path estimate up to \(y^{-2}\) and (Section~\ref{sec:random}) on gradients of \(g\). To apply that estimate to a sharp projection one should instead use a smooth multiplier as follows.

Use an orthogonal low projection at \(2k_c\) in (F2) (the same proof). In this last step take \(g\) to be a smooth Fourier cutoff of \(f\) equal to one up to \(k_c\) and zero beyond \(2k_c\). Then (F2) holds by domination and (Section~\ref{sec:random}) passes by Jensen with a kernel of bounded absolute sum. The local cutoff errors on \(f-g\) in the unfolded test therefore cost at most \(C y^{-2}(H k_c)^{-2} A(f)=C y^2 A(f)\) in aggregate. Bound its interior \(Q\) by \(2Q(f)+2Q(g)\), and its gradient cost by \(CyD\). On bad boxes apply (Section~\ref{sec:random}) also to the gradients of \(f-g\). Adding back \(g\) proves
\[
 \mathbb E A(f)\le C y^{-o(1)}\mathbb E[Q(f)+yD+y^2 A(f)]+O_n(y^n).
\]
Here \(\delta\) in the near-distance estimate can be as small as needed. Absorb the last two costs on the stated band. This proves (L). In particular both the folding and the separation of low and high frequencies matter. A direct cutoff on \(f\) need not give an absorbable inequality.

\section{Spatial control of the error kernel}\label{sec:local}
The two terms of (2) require different estimates. For \(G\operatorname{diag}(U)G\) we can use cancellation at the middle site before squaring. For the term involving \(V_i+V_j\), cancellation must occur after pairing with the voltage. We start with the former.

Let \(H=y^{-1/2-\epsilon}\) in local length estimates, and let I be a cube of this side. To avoid confusion with the Hamiltonian, \(H\) denotes a length only in these spatial estimates. In this section use unnormalized local sums. We need two consequences of H2. For every fixed small \(\epsilon>0\),
\[
       \sum_{i\in I,\,d(i,j)>cH}P_{ij}\le C|I|y^\nu .
       \tag{V3}
\]
This is (H2a). The independence of \(\nu\) from the dilation exponent is essential. The other estimate, (V6) below, can lose this uniformity.

For a diagonal vector \(v\) on a union of whole cells \(C\) of side \(y^{-3/8}\), put \(v_C=\sum_C q_i v_i/\sum_C q_i\). By H1 these denominators exceed a constant times the cell volume. Subtract these constants, extend by zero, and apply (B4). The remainder obeys
\[
 \|P v_{\rm av}\|_2+y^{3/2}\|G\mathrm{diag}(v_{\rm av})G\|_{\rm HS}
 \le C y^{-o(1)}\|v_{\rm av}\|_2,\qquad
 v_{\rm av}|_C=v_C .\tag{V4}
\]
This follows by the Schur test, Ward and \(\|G\|\le1/y\).
\subsection{Local centered triple product}

With \(U\) and \(B=G U G\) from Section~\ref{sec:setup}, there is a fixed \(b_0>0\) such that
\[
        \sum_{i\in I,j} y^3 |B_{ij}|^2\le C |I| y^{b_0}.            \tag{V5}
\]
For \(U\) outside \(3I\), use (V3) on the left \(G\) and \(\|G\|\le1/y\) on the right. For \(U\) inside, use (B4) with cells of side \(y^{-3/8}\), taking the truncation to be a union of whole cells. The q-weighted means on the retained cells are power-small by H1 and the exact centering in Section~\ref{sec:setup}. The ordinary operator and Ward bounds control the small subtracted means. All gains are independent of \(\epsilon\).

We also use \(R_{ij}=y^3|B_{ij}|^2\) for large distances. Both \(P\) and \(R\) have row sums at most subpowers by Ward. For \(D\ge H\) through \(y^{-2}\), on cubes \(C\) of side \(D\),
\[
    \sum_{i\in C,d(i,j)>cD}(P_{ij}+R_{ij})
          \le C |C|\, y^{b(\epsilon)}/(y D^2).                     \tag{V6}
\]
For \(P\) this is (B1) with a small slack in the dilation exponent. For \(R\) divide \(C\) into fixed smaller cubes. Split \(U\) at distance \(cD/3\) from each smaller cube of side at most \(cD/20\) in the maximum metric. One \(G\) is always distant, with the near middle indices in an \(O(D)\) box when the right \(G\) is distant. Apply (B1) in Hilbert--Schmidt norm to the distant block and \(1/y\) in operator norm to the other one. Use equivalence of distances. In addition, on H-cubes the far sum in (V6) is bounded by \(C|I|y^{b_0}\) by (V3),(V5), decreasing \(b_0\).

\section{Bound on the signed drift}\label{sec:errors}
Use (V3)--(V6) of Section~\ref{sec:local}. Here and in Section~\ref{sec:current} take any band exponent
\(\alpha\in(1/2-\delta_*,1/2),\ \alpha>3/8\), with \(\delta_*>0\) sufficiently small. The estimates hold for the band \(|k|_\infty\le 2y^\alpha\). Expectations include normalized spatial averages. Assume polynomial gradient second moments and the cylinder estimate in Section~\ref{sec:random}, including for earlier random fields used at later auxiliary times. For any prescribed \(n\) we allow an additive \(O_n(y^n)\) denoted by rem. We show, for some \(b>0\),
\[
 |\mathbb E\mathcal E(f)|\le C y^b\,\mathbb E A(f)/y+{\rm rem}.        \tag{V7}
\]
In fact the same bound holds for the expectation of the absolute value of the total signed error. We describe the local argument to avoid supposing that \(f\) is independent of the coefficients. All subpower losses refer to the polynomial comparison box. The good tests concern only the copied disorder and physical kernels. Differences of the kernels on the inner region are superpolynomially small by exponential decay. For \(B\) use two applications of decay with a split on the middle point and the corresponding diagonal comparison in \(U\).

\subsection{Conventions for local estimates}

Decompose smoothly \(f=l+h\) at radius \(\sqrt y\), with low part \(l\), so
\[
   \|\nabla l\|_2^2+y\|h\|_2^2\le C A(f),\quad
   \|\nabla h\|_2^2\le C y^{2\alpha-1} A(f)
\]
in normalized norms. Smooth here means a fixed compact smooth multiplier rescaled, equal to one on the inner half. At fixed \(y\) the high part can be made from gradients with kernels of polynomial absolute sum by division off zero. This also justifies using Section~\ref{sec:random} on its values. The arguments apply to an affine slope plus a stationary scalar, with the slope assigned to \(l\). On cubes of side \(D\) the sum of the squared local suprema of any field of bandwidth \(w\), weighted by cube volume and normalized, is at most \(C(1+Dw)^3\) times its squared norm. This follows from a smooth reproducing kernel with summable decreasing envelope, as in Section~\ref{sec:fold}. Fixed enlargements are allowed.

Set \(H=y^{-1/2-\epsilon}\) and write \(L_0= (1/2-\alpha)+\epsilon\). On an H-cube I let \(F_i=f_i-l_{x_I}\), with \(x_I\) its center. On a fixed enlargement,
\[
  N^{-1}\sum_I |I|\left(\sup|F|^2+ y^{-2\alpha}\sup|\nabla F|^2\right)
      \le C y^{-6 L_0} A(f)/y.                                      \tag{V8}
\]
Indeed the low part costs \(H^2\sup|\nabla l|^2\) and the high part uses its squared norm. In all far estimates one can discard distances beyond \(y^{-2}\) by deterministic exponential decay and the path bound. On bad boxes first use deterministic polynomial bounds and paths for the remaining distances, then Section~\ref{sec:random}. No union over an infinite number of boxes occurs.

\subsection{Distant pairs}

Since \( |e_{ij}|\le \sqrt{P_{ij} R_{ij}}+y^{-o(1)}P_{ij}\), the distant contributions to (V7) for \(l\) beyond \(H\) are bounded by \(C y^{b'} A(f)/y\) up to remainders. Here are details avoiding any volume loss against the possibly tiny gain in (V6). A direct use of the value supremum on all distant D-cubes could lose a power. Split the \textbf{whole} low field into dyadic bands of wavelength \(S\) between \(y^{-1/2}\) and \(y^{-2}\), plus a final lower band at the last scale. For each band use the gradient argument only at \(H\le D\le S\). For all larger distances at once use the value supremum on S-cubes and (V6) at \(S\), counting the two endpoints by symmetry. If \(S<H\) use (V3),(V5) at \(H\) with the loss \((H/S)^3\) and \(y S^2\le y^{-2\epsilon}\). This latter gain is fixed before choosing \(\epsilon\). The final lower band uses only the gradient argument. Cauchy costs at most powers of the logarithm. For \(h\) use the same endpoint bound at \(H\) and (V8) with \(h\) alone. This proves the far assertion for \(P+R\) and hence for \(e\). The argument works above any fixed multiple of \(H\).

\subsection{Close pairs}

Use smooth spatial cutoffs \(\chi_I\), supported on fixed enlarged H-cubes, with \(\sum_I\chi_I=1\), and \(\eta_I=1\) within \(H\) of their supports, also smoothly supported on a further fixed enlargement. Use the product \(\chi_I(i)\eta_I(j)\), with derivatives of the cutoffs bounded by \(C/H\). The error in replacing one by the sum of these products occurs only at distant pairs. No oscillatory operator estimate is multiplied by a rough pair mask.

For the \(B\) term in (2), Cauchy, row Ward and (V5) give \(C |I| y^{b_0/2-o(1)}\sup|F|^2\) on a patch. For the \(V\) term, expand \(|F_i-F_j|^2\) on that patch. Each term is a pairing of \(P\) with a vector \(V\zeta F^m\) on one side and an ordinary vector on the other. Here \(\zeta\) is one cutoff and the power denotes any product of \(m\) factors \(F\) or conjugates, \(0\le m\le2\). The other side has the complementary degree. On cells of side \(y^{-3/8}\), the q-weighted averages of the first vector are at most
\[
 C y^{b_1}\big(\sup|F|+y^{-\alpha}\sup|\nabla F|\big)^m
\]
by qV centering from Section~\ref{sec:local} and moving the factors to the center. Take \(b_1\) smaller than the centering power and \(\alpha-3/8\). Apply (B4) after subtracting the q-weighted cell means and use row Ward on those means. The result costs at most \(C|I|y^{b_2}(\sup|F|+y^{-\alpha}\sup|\nabla F|)^2\) with a fixed \(b_2>0\). The cells and cutoffs are inside a polynomial comparison copy. Supremum regions can include the intersecting cells.

Choose \(\delta_*\) and then \(\epsilon\) so that all fixed gains here, including those in the \(S<H\) case, exceed \(12 L_0\) after subpower losses. The remaining gains in (V6) need only be positive. Summing by (V8) proves (V7). The potentially large individual summands of the \(V\) term were never bounded absolutely in the close-pair estimate.

\subsection{An independent sign check}

In finite matrices \(2\sum_j e_{ij}=y\Im B_{ii}+q_i V_i\). Indeed expand \(B-B^*\) by changing its three factors one at a time, and use \(G-G^*=2iyGG^*\). This checks the transpose and the coefficient of the \(V\) term. We do not require pointwise smallness of either term in this identity.

\section{The low-frequency part of the current}\label{sec:current}
The minimization determines only the Fourier coefficients of the current in the correction space. The drift, by contrast, contains its full weighted square. The estimate below relates the two. Its coefficient is \(1/p\), the same for the imposed wave and the minimizer.

Use the notation and assumptions of Section~\ref{sec:errors}. Let \(\Pi\) be orthogonal projection onto the full cube \(|k|_\infty\le y^\alpha\), including zero. Here \(f\) has support in that cube. We prove
\[
 \left|\mathbb E\langle a|J(f)|^2\rangle/c-
           p^{-1}\mathbb E\|\Pi J(f)\|_2^2\right|
       \le C y^b \mathbb E A(f)/y+{\rm rem}.                        \tag{V9}
\]
In the application \(A\) has bounded expectation up to subpowers. We give the proof in mean square, writing \(U_0=\mathbb E A(f)/y\). A gain means a bound \(C y^b U_0+{\rm rem}\) in squared norm, decreasing \(b\) when needed. All fields before a final orthogonal projection below obey the cylinder estimate with polynomial losses. For \(J\) this follows from the deterministic exponential kernel bound and path differences. It also follows for local block averaging, multiplication by polynomially bounded fields and smooth convolutions of polynomial absolute sum. These operations cost no volume factor. The deterministic convolution arguments apply to translated boxes even without translation invariance of a derived field.

\subsection{Approximation by a slow amplitude}

Write \(J(f)=q h+Z,\ Z=J(l)-P h\), using the split in Section~\ref{sec:errors}. Row Cauchy and (V6), (V3) imply that discarding jumps longer than \(H\) in \(Z\) costs a gain. For \(l\) use exactly the band-by-band distant estimate for \(P\). For \(h\) use the bound on the two endpoint squares at \(H\). On good boxes the row sums of \(P\) cost subpowers. For a deterministic bound on bad boxes use polynomial row sums with path estimates. In particular \(\mathbb E\|Z\|^2\le y^{-o(1)}U_0+{\rm rem}\) by taking the near radius with arbitrarily small exponent and using only the low gradient on the near part and row bounds on \(h\).

Partition into cells of side \(r\asymp y^{-\alpha_0}\), \(\alpha<\alpha_0<1/2\). Group whole cells in boxes I of size comparable to \(H\). On each cell project \(Z\) onto the span of \(q\) restricted there. The resulting coefficient \(u\) is constant per cell. On bad cells one may set it to zero, for example if the mean \(q\) is below half its deterministic lower bound. Use a local definition of that test via the comparison copy, or use the physical mean, with \(q_i\ge c y\) deterministically. Then
\[
         \mathbb E\|Z-qu\|^2\ \text{has a gain},\qquad
         \mathbb E\|u\|^2\le y^{-o(1)}U_0+{\rm rem}.
\]
Indeed on I replace \(Z\) by
\[
      q(l-l_{x_I})-P\big[1_{3I}(l-l_{x_I}+h)\big].
\]
For the dual estimate the cell constraint on the large torus must be transferred to the comparison torus. The copied \(q\) differs by less than every power at interior sites. Correct the resulting small cell means by dividing by the copied average of \(q\), which is bounded below on the good event. The correction contributes less than any power by Ward. The error on the omitted pairs is \(P_{ij}\) times \(l_{x_I}-l_j-h_j\) up to sign. In addition to the preceding distant bounds use (V3) on \(|l_i-l_{x_I}|^2\) by the H-cube gradient estimate. Approximate the first term by a \(q\) multiple on each cell using \(r^2\sup|\nabla l|^2\) with summed cost \(C y^{1-2\alpha_0-3\epsilon-o(1)} U_0\). The second term after orthogonal removal of the \(q\) multiples has a gain by duality in (B4) for cells of size \(r\). Indeed a unit test orthogonal to \(q\) cellwise extends by zero elsewhere, taking the same partition in the comparison copy on these cells. The summed squared input cost is \(C y^{-5\epsilon} U_0\) since \(h\) needs only its ordinary norm. Choose \(\epsilon\) after the fixed (B4) gain at \(\alpha_0\), and smaller than the other margins. Cell means of \(q\) are bounded below with overwhelming probability also on these larger cells by the same concentration argument.

Smooth \(u\) with a Fourier multiplier equal to one near zero supported inside the cutoff at \(y^\alpha\). Its difference from \(u\) costs at most \(C y^{\alpha_0-\alpha}\mathbb E\|u\|^2\) in squared norm. A translation by \(z\) of a cellwise constant field changes the squared norm of the difference by at most \(C\min(1,|z|/r)\) times its squared norm, by counting boundary strips on both ends. Sum against the scaled smooth kernel. Multiplication of the error by \(q\) costs only a subpower after exceptional control. Thus there is a band field \(w\), \(h\) plus this smoothing, with
\[
       J=q w+\text{error with a gain},\qquad
        \mathbb E\|w\|^2\le y^{-o(1)}U_0+{\rm rem}.
\]

\subsection{Empirical inner products}

For this \(w\) the fields \(q\) and \(a q^2\) can be replaced by \(p\) and \(cp\) in pairings of \(w\) against any unit band test, with a gain in expected squared dual norm. On cells of side \(y^{-3/8}\) use Section~\ref{sec:local} and move both factors to their cell means. The errors use cell Poincar\'e on each factor with summed relative norm cost \(C y^{\alpha-3/8}\), and subpower bounds on good cells. On bad cells use Cauchy with the deterministic polynomial bounds and the small expected square of \(w\) on such cells, leaving the arbitrary test in global squared norm. This argument requires no cylinder estimate for that test. Hence \(\Pi J=p w\) up to a gain and \(\mathbb E\langle a|J|^2\rangle=cp\mathbb E\|w\|^2\) up to a power times \(U_0\) and rem. This proves (V9). For a prescribed bare wave we will retain the nonnegative residual of projection onto its one Fourier mode in the infinite-volume limit.

More explicitly put \(D=q-p\) or \(a q^2-cp\), and let \(C\) denote the ordinary cell projection at exponent \(a_c=3/8\). For the band field \(w\) and any unit band test \(z\) expand \(\langle z,Dw\rangle\) on good cells about \(Cz,Cw\). Poincar\'e on both fields and the small empirical cell mean give the pathwise bound there
\[
 C_1(y^{\alpha-a_c-o(1)}+y^{b_1})\|w\|_2 .
\]
On bad cells the original pairing is bounded by \(C_2y^{-2}\|1_{\rm bad}w\|_2\), whose expected square is negligible by the cylinder estimate. Both bounds are uniform before taking the supremum over \(z\). This proves the needed projected estimate and allows \(z\) proportional to \(w\) by Cauchy. For the bare wave take \(z\) its unit character. Multiplication by \(i l\) recovers the extra factor \(l\) in Section~\ref{sec:flow}, including for the negligible remainder. Losing this factor would cause a problem at arbitrarily small \(k\).

\section{The derivative of the optimized energy}\label{sec:flow}
There are two contributions to the derivative. The first is the variation of the network with the voltage held fixed. The second arises because the optimizer can readjust to a fluctuation of the disorder. The latter lowers the optimized cost, so an upper bound on its magnitude is needed for a lower bound on the derivative.
Use (3) and a fixed \(C_0\) with \(l^2\le C_0 y\). On each interval of constant dimension the envelope theorem gives the first derivative by freezing the minimizer. For a decreasing height use the time differential \(-dy\), dividing the generator of Section~\ref{sec:setup} by \(c\). Write the forward derivative as a dot. For expectations of optimized and bare costs this is just minus the height derivative, by stationarity. In (V11), (V12) and (4) constants may depend on \(C_0\). Errors \(O(y^{b-1})\) always have some strictly positive \(b\).

\subsection{Curvature of the minimum}

The forward drift of \(V\) away from dimension changes has an adverse correction from the inverse Hessian. Write \(T_f=[f,G]\) and \(T_g=[g,G]\) for a correction direction \(g\). The mixed derivative is the derivative in a site variable of \(y^2\Re{\rm Tr}(T_g^* T_f)/N\). Since
\[
     \partial_i T_f=-T_f e_i e_i^\top G-G e_i e_i^\top T_f,
\]
and likewise for \(g\), the sum of its squares over i is at most
\[
       \frac{C y^4\|g\|_\infty^2}{N^2 y^3}
          \sum_i q_i(\|T_f e_i\|^2+\|e_i^\top T_f\|^2)
\]
for terms where the derivative hits \(f\)'s commutator. Here \(\|T_g\|\le2\|g\|_\infty/y\). For the terms where it hits \(g\)'s commutator use
\(\|T_g e_i\|\le 2\|g\|_\infty\sqrt{q_i/y}\) and the row analogue, with the remaining row or column of \(T_f G^*,G^* T_f\) bounded in summed square by \(y^{-2}\|T_f\|_{\rm HS}^2\). On exceptional rows where \(q\) exceeds a subpower use (V1) and paths with deterministic exponential bounds for every resolvent factor. Consequently the expected sum of squares is at most
\[
                 C y^{-o(1)} \|g\|_\infty^2/(Ny)
\]
since \(\mathbb E Q(f)\le C\). These bounds concern derivatives holding \(f\) fixed, evaluated at the optimizer.

Differentiating the Euler equation gives the frozen second derivative minus the mixed derivative squared in the inverse real Hessian. The Hessian dominates twice the penalty. For the real and imaginary Fourier directions the required sum of inverse weights divided by \(N\) is bounded by
\[
 \frac C N\sum_{0<|\theta|_\infty\le y^\alpha}
       y^{-\beta}(y^{-1}+\ell(\theta)^{-1})
       \le C y^{3\alpha-1-\beta}.\tag{V10}
\]
Indeed the inverse-square sum costs \(C y^\alpha\) with the zero mode omitted. Thus the correction including \(a_i/(2c)\) has expectation \(O(y^{b-1})\). This is where three dimensions give a strict margin. The adverse derivative of the penalty itself costs \(C y^{\beta-1}\mathbb E A(\phi)=O(y^{b-1})\) by Section~\ref{sec:fold} and orthogonality. As \(y\) decreases, a correction mode leaving the space gives an \textbf{upward} jump in \(V\). The prescribed \(k\) stays in the band.

\subsection{Projected loss}

By the Euler equations the correction modes of \(\Pi J\) are \(-y^{\beta-1}m_y(\theta)\widehat\phi(\theta)\). Their squared norm in expectation is at most \(C y^{2\beta-1-o(1)}\). The zero coefficient vanishes. The prescribed coefficient is \(l V/(\mathrm i y)\) by pairing with the entire \(f\) and using the penalty. Thus (1),(V7),(V9) and the curvature estimate yield
\[
       \frac{d}{d(-y)}\mathbb E V\ \ge\
          -\frac{l^2\mathbb E V^2}{p y^2}-C y^{b-1}.                  \tag{V11}
\]
Take the volume limit in the integrated inequality using Section~\ref{sec:random}, including convergence of the square. Bounds on positive compact height intervals are uniform at fixed \(k\), and the side may be chosen large enough for all polynomial comparisons on the interval. Equivalently use deterministic positive-height bounds to pass and the local error estimates pointwise with dominated convergence. No vanishing jump assertion is required.

For the imposed wave use \(d_y\) and \(Z_y\) defined in Section~\ref{sec:match}. Expanding the square in (1) yields
\[
         \dot Q_y(k)= -\frac{l^2 Q_y(k)^2}{p y^2}
                         - Z_y/l^2+O(y^{b-1}).                       \tag{V12}
\]
There is a cross term to check. In the proof of (V9) take the bare wave, for which the approximation \(J=q w+\) small error has \(U_0\le C/y\). Pair \(w\) with the unit \(k\) character. The empirical inner products there give
\[
 \left|\mathbb E[a_0 q_0(q_0-u)]-c d_y\right|
        \le C y^{b} l/\sqrt y.
\]
This follows first with normalized spatial sums on a torus and then by passage to the limit. Since \(|d_y|\le C l/\sqrt y\) by row Cauchy and the bare bound, the cross term divided by \(l^2\) is of the asserted order. Simply declaring an exact weighted orthogonality here would be incorrect.

This proves the two evolution inequalities in Proposition~\ref{prop:cost}. It remains to show that the energy saved by optimization tends to zero as the imposed wavelength diverges and then the resolution improves.

\section{Matching the optimized energy to the conductivity}\label{sec:freeze}
At a fixed resolution \(t\), choose a limiting correction gradient along a sequence realizing the lower limit in (V2). The difficulty is that this gradient need not possess a stationary potential with bounded second moment. We approximate it by gradients that do, and keep each of these fixed as the resolution changes. A bound on the gradient, uniform in the approximation, suffices because (1) only involves differences.
Apply (V2) at a small fixed \(t\). Remove a smooth neighborhood of zero in the spectrum of \(g\) by one minus a scaled smooth cutoff. The resulting \(g^{(r)}\) is the gradient of a stationary \(L^2\) scalar \(\phi^{(r)}\) by curl and division off zero. The gradient converges strongly as \(r\downarrow0\) by absence of a mean component. The convolution kernels have bounded absolute sums uniformly in \(r\), so (V1) persists uniformly. The last two size estimates in (V2) persist up to fixed constants by the bounded Fourier multiplier on gradients. We do not assume that the first bound in (V2) survives this operation. The original bound on the random energy is used only after removing the cutoff at fixed \(t\), by strong convergence of gradients and exponential decay at that fixed height. Start the independent stationary site processes at \(t\) and \textbf{keep this scalar fixed} as \(y\) decreases. The test is the affine slope \(e\) plus the scalar, specified by its differences. The disorder at each \(y\) still has the physical iid law. For fixed \(r\) its expected energy tends to \(K_*\) as \(y\to0\). In fact the scalar part costs at most \(2\mathbb E y q_0(y)|\phi^{(r)}_0|^2=o(1)\) by truncating the fixed integrable square, since \(yq_0\le1\) and \(\mathbb E y q_0=O(y)\).

The frozen identity (1) applies in expectation on compact positive height intervals, now with the drift interpreted along the coupled process. For justification first use bounded cylinder scalars at initial time. On the infinite lattice differentiate local entries by finite-volume approximation, with exponential bounds on every fixed positive interval. The affine differences obey the same product rules, with absolutely convergent sums by exponential decay. Equivalently use finite boxes with ordinary coordinates and take spatial averages omitting a vanishing boundary fraction. At fixed heights the generator terms are continuous quadratic forms of the stationary scalar in \(L^2\) by the same bounds, even for a scalar correlated with the current sample. Pass from bounded cylinder approximations to the desired scalar in the integrated identity before making small-height estimates.

Choose \(\max(3/8,1/2-\delta_*)<\alpha'<\alpha\). At each \(y\) split the frozen field by a smooth cutoff at \(y^{\alpha'}\) into low \(L\) and high \(H\), with \(e\) in \(L\). This is an estimate of the drift at that height, so no derivative of a moving cutoff is taken. By (V2) and monotonicity of the equivalent multiplier \(m_y\),
\[
     \mathbb E A_y(L)\le C t^{-o(1)},\qquad
     \mathbb E\|H\|^2\le C y^{-2\alpha'} t^{2\alpha-1-o(1)} .
\]
Use (V7) on \(L\). For the mixed and high errors the absolute kernel \(P+R\) times a subpower bounds \(|e_{ij}|\). Its expected quadratic cost on \(H\) is bounded by \(C y^{-o(1)}\mathbb E\|H\|^2+{\rm rem}\) by row control. On \(L\) it is at most \(C y^{-1-o(1)}\mathbb E A_y(L)+{\rm rem}\): use the distant estimate in Section~\ref{sec:errors} and, within H-cubes of that section, only the low gradient at frequencies below \(\sqrt y\) and the ordinary squared norm for higher frequencies by row sums. The dilation exponent for this absolute bound can be arbitrarily small. Smooth convolutions defining the high scalar can be taken on gradients by division away from zero with polynomial costs. Thus all bad tests still use (V1).

Drop the negative square in (1). The integrated low error is \(O(t^{b-o(1)})\), the high one \(O(t^{2(\alpha-\alpha')-o(1)})\), and the mixed one by Cauchy at each \(y\) followed by integration is \(O(t^{\alpha-\alpha'-o(1)})\). The mixed integral uses \(\alpha'+1/2<1\). Take \(y\) to zero first, then remove \(r\) at fixed \(t\) by strong gradient continuity. We obtain
\[
           K_*\le \mathbb E Q_t(e+g)+C t^{b'}
               \le \liminf_{k\to0}v(t,k)+C t^{b'}                  \tag{V13}
\]
for some \(b'>0\). All constants in this comparison are uniform in the limiting direction. This step uses the absence of a differentiated random hopping term in (1).

This proves Proposition~\ref{prop:cost}. Together with Proposition~\ref{prop:column} and the time and pulse arguments, it completes the implication from H1--H4 to Theorems~\ref{thm:main} and \ref{thm:prep}.

\appendix
\section{Failure probabilities at uniform disorder}\label{sec:survivors}
We now turn to Proposition~\ref{thm:ensemble} using the finite-volume results specified below. We first obtain local estimates on the sites removed during the construction (Appendices A and B). The second spatial moment uses a reversible comparison walk and a reconstruction of the full inverse (C and D). We then propagate diagonal entries and two-point operators while retaining the original tile permutations (E and F). Appendix G treats all centered voltages on one event. Appendices H and I supply the two spatial comparisons, including the estimate just above the diffusion length.

We follow the uniform-site multiscale strategy of OpenAI and Goel \cite{openai,goel}, and the small-box argument of Yang and Yin (YY) \cite{yy}, who state their theorem for \textbf{Gaussian} site potentials. We supply the distribution transfer below. Work at sufficiently small fixed positive \(\lambda\), with actual site potentials uniform on \([-\lambda,\lambda]\), and real energies in a compact subinterval of \(I_d\) as defined in \cite[(1.2)]{goel}, \(d\ge3\). All probability inputs are at prescribed deterministic energies. We enlarge compact intervals slightly within the admissible band as needed.

\subsection{Which parts of the construction are used}

Use Sections 2--7 of \cite{openai}. We specify the exact input below. On a torus of side \(4^{20m}\) and volume \(N\) write \(h\asymp 4^{-m}\) for the final retained height and t for the current height, comparable to \(4^{-j}\) at stage j. Unlike a scalar imaginary part the retained height multiplies a frozen profile on the surviving sites. No interpolation of the random construction in the retained height will be needed.

At a reset let \(g=(M-t\mathrm{diag} r)^{-1}\) be the active inverse, with \(M\) the real Schur matrix, \(p_i=\Im r_i\), \(p\) bounded above and away from zero, \(r_i=g_{ii}\) and \(r\) bounded. Write
\[
 D_t(f)=\tfrac t2\sum_{i,j}p_i p_j|g_{ij}|^2|f_i-f_j|^2,\qquad X_t=D_t^\dagger.
\]
The active kernel consists of constants, and \(X_t\ge c_\lambda t\Lambda^\dagger\) on neutral charges, extended by zero in the full lattice. Here \(\Lambda\) is the unit graph Laplacian. The same form comparison holds at the final endpoint using its frozen \(p\), even without a final reset. From one stage to the next on surviving charges the inverse is within relative \(1\pm C t^{.10\delta}\) of
\((t'/t)X_t+(1-t'/t)\mathrm{diag}(p^{-2})\), where \(\delta=.01\), and reset changes of \(r\) are \(O(t^{.35\delta})\). A clearing stage \(j\) deletes fraction at most \(C4^{-(8d-1-.46\delta)j}\). The terminal metric, with edges meeting a terminal free, dominates half the lattice distance minus \(C4^{1.03j}\).

We also use the rough upper comparison \(X_t\le C_\lambda(I+t\Lambda^\dagger)\) on neutral active charges and the sharp comparison \(X_t\le(1+t^\kappa)\operatorname{diag}(p^{-2})+C_\lambda t\Lambda^\dagger\) at resets. These follow from the uniform stage bounds and the last ordinary sweep with its frozen weights. For the affine comparison through a clearing, apply the ordinary-sweep affine formula first, restrict the inverse to charges supported on the survivors by the assembly proposition, and then apply the relative reset bound. The losses are relative at each step, including on charges at the lowest nonzero frequency.

\subsection{From the ordinary construction to a polynomial-volume event}\label{sec:history}
We specify the finite-input results of \cite{openai} being invoked. We use its initialization, ordinary-sweep proposition and transfer of local budgets, preparation of a small component, deterministic assembly of committed changes and diagonal reset, and the associated uniform stage bounds. We do not infer these results from a spectral-type conclusion. We use their geometric schedule:
\[
 n_0=\lfloor\log_4(3/\lambda^2)\rfloor,\quad
 s_n=(\lambda^2/3)4^{n_0-n},\quad h=s_m,\quad t_n=s_n+h.\]
\[
 m\ge4n_0,\qquad L=4^{20m},\quad N=L^d .
\]
There is a final step from \(2h\) to h with reserve fraction \(1/2\). The rough comparison scale is \(t_{n_0}t\), comparable to t at fixed disorder. All powers \(\delta=.01,\ \kappa=.005\delta,\ \nu=10^{-5}\delta/d\) in the finite construction are unchanged. The symbol \(\nu\) in this subsection denotes the geometric parameter only.

For precision we give a product-space version of the pending-site argument of \cite[Section 8]{openai}. The only conditional probabilities needed from the trial estimates are the first-trial failure bound for ordinary tiles, its retry version with fresh auxiliary inputs, and the failure bound for each eligible clearing trial. The terminal metric, count, broad profile and inverse comparisons at the trial starts follow from the deterministic induction in \cite[Section 7]{openai}. Its post-sweep fourth-row coefficient is below \(0.7\), and before and after each committed clearing prefix it is below \(0.8\), at the new normalization. The lag there is \(o(t^{.36\delta})\). These are precisely the input margins of the preparation proposition. No form comparison is applied at provisional heat steps.

To check the conditional laws, retain all queried inputs including those read on rolled-back trials. An ordinary first trial uses an unseen sign at a coupled site. At a pending site even a first digit trial uses an auxiliary sign. Failure of a first digit trial marks every active site in that tile, including unreached slots. Fresh auxiliary signs supply digit retries. Once the cutoff requires all sites to be free of pending marks, first-trial failure aborts the construction. The final suffix sweep uses the true suffix and has no retry. Conditional on the retained information all as yet unqueried signs are independent, by induction on individual queries. A query of a whole suffix follows by the product law and approximation by finite cylinders. The next position of a fresh tile order is uniform over the remaining slots by counting completions. These statements hold at finite stopping times by summing on the events that specify the stopping index. A geometric conditional tail makes the retry count almost surely finite.

At post-sweep index j the snapshot connects pending sites within \(R_j=4^{8j}\) in the convention of the assembly argument, up to fixed factors. Each component of size at most \(t_j^{-\nu}\) is eligible. Clearing pivots are within \(\ell_j/2\) of their core, \(\ell_j\asymp4^{4j}\). Other snapshot components and the inspected neighborhoods of previous failed components are outside the pivot region. Earlier pivots of this trial and already committed sites are unavailable. Thus a selected exterior pivot is coupled with an unexposed uniform residual of variance \(s_j=t_j-h\), of size at most \(\sqrt{3s_j}\). The bound \(h/t_j\le C t_j\) follows from \(j\le m/2\). Together with pivot localization, including the first breaking heat, this checks the geometric and conditional inputs of \cite[Section 6]{openai}. The true values in the core require no such conditional law. Real terminal principal minors at a deterministic energy are invertible almost surely by continuity of the site law, simultaneously for all subsets at finite volume.

Insert deterministic chronological slots for all potential first trials and clearing anchors, with zero indicator for a skipped slot. Write \(B_\ell\) for the indicator of failure at slot \(\ell\). Conditional on the pre-slot history, including any earlier retries, its probability is at most \(p_j=\exp(-4^{cj})\) for some fixed \(c>0\), using j for the post-sweep index and decreasing c as needed. This implies a coupling of the \emph{indicator process} with independent Bernoulli variables \(Y_\ell\) of means \(p_j\) such that \(B_\ell\le Y_\ell\). Indeed condition just on earlier indicators, sample the conditional probability by a fresh uniform coordinate at each slot, and threshold the same coordinate at \(p_j\). This additional coupling is used only for counting failures. It asserts nothing about a future disorder conditional on these Bernoulli variables.

Here is a finite-range domination which avoids conditioning on random connected components. Let \(W_j=4^{10j}\). Put \(P_j=\varnothing\) and \(z_j=0\) for \(j\le n_0\). At j take the union of \(P_{j-1}\) and balls of radius \(W_j/10\) around all successful Bernoulli marks \(Y_\ell=1\) of this index. Retain all its components of size greater than \(t_j^{-\nu}\) in the \(R_j\)-graph, together with the marked balls themselves, to form \(P_j\). The actual pending set is contained in \(P_j\) pathwise for the coupled indicator sequence. In fact each new mark from a tile or failed clearing lies in its ball by the tile side and the core diameter bound \(C4^{(8+\nu)j}\). An unmarked surviving site must have belonged to an oversized snapshot component. The rule of retaining sites in oversized components is increasing in the input set. This proves the inclusion, or equivalently bounds the pending probability by that of the deterministic envelope as a function of the indicators. In the latter formulation one first dominates the actual set by the envelope built from B and then couples B to Y.

Membership of a point in \(P_j\) depends only on independent label coordinates with anchors within \(W_j\). Testing an oversized component needs at most \(\lfloor t_j^{-\nu}\rfloor+1\) connected points within distance \(C4^{(8+\nu)j}<W_j/10\). Include the current ball radii and the earlier radius \(W_{j-1}\) to obtain the assertion inductively. In particular well separated tests of membership at one index are independent.

Put \(r=\lfloor \nu j/(100d)\rfloor\). If a given point belongs to \(P_j\), either some mark of index greater than r lies within \(W_j\), or there are more than \(t_j^{-\nu}\) distinct points of \(P_r\) in that ball. For the latter alternative trace the connected set at j back to r: without any new ball nearby each retained point was already present at the preceding index, since the rule never fills gaps between sites. This alternative is absent if \(r\le n_0\). Greedily choose \(k=\lfloor4^{\nu j/5}\rfloor\) points separated by more than \(3W_r\), possible because a ball of that radius costs at most \(C4^{\nu j/10}\) points. With \(z_j=\sup_x\Pr(x\in P_j)\), we get
\[
 z_j\le C j W_j^d\exp(-4^{c\max(r,n_0)})+
                 (C W_j^d z_r)^k .
\]
Only deterministic choices of separated centers were assigned product probabilities. For \(c_1<\min(c\nu/(400d),\nu/20)\), induction gives \(z_j\le\exp(-4^{c_1j})\) after increasing \(n_0\) once. Indeed \(j<100d(r+1)/\nu\), so \(4^{c\max(r,n_0)}\) dominates the linear logarithmic count and \(4^{c_1j}\), including the entire range \(r<n_0\). When \(r\ge n_0\), \(4^{c_1r}\) likewise dominates twice the linear logarithmic count. The exponent \(k4^{c_1 r}/2\) then exceeds \(2\cdot4^{c_1 j}\). All balls fit the torus through \(j=\lfloor m/2\rfloor\).

A union over N sites at the cutoff and at most \((m+1)N\) subsequent first trials gives failure smaller than any inverse power of N. The same counting argument at any earlier deterministic power scale supplies the no-later-deletion event used below. For a single site, actual deletion at j requires a pending point of the preceding stage or a new ordinary failure mark within distance \(C4^{4j}\), so its probability on successful histories is at most \(C\exp(-4^{c_2 j})\) for a decreased \(c_2>0\). For the new ordinary failure use the polynomial number of possible tile anchors that can mark such a point. This is an unconditional marginal bound. Replacing a conditional history by a good outcome of the entire future construction would not give the freshness used in the argument.

\subsection{Propagating an individual off-diagonal entry}

The following supplement to the uniform proof is needed for YY (8.12). On a comparison torus with \(K\) sites start at a stage with \(t_*\asymp K^{-\theta}\) for a fixed sufficiently small positive \(\theta\). Take \(t_*\) above the clearing cutoff. With probability \(1-O_D(K^{-D})\) for every \(D\), there are no pending sites at that stage and no later first-trial failures, by a union over the polynomial number of sites and trials. In particular there are no subsequent deletions. We need
\[
                     \max_{i,j}|g_{ij}^{\rm end}-g_{ij}^{*}|=o(1) .       \tag{S}
\]
Both inverses here are on the same active sites. This is not a consequence of the diagonal lag estimate alone.

At a valid ordinary sweep prefix in physical coordinates the damping lies between \(ct\) and \(Ct\), and
\[
 |g_{ii}-r_i|\le C t^\beta,\quad
 \sum_j |g_{ij}|^2\le C/t,\quad
 \sum_j |g_{ij}|^4\le C t^{-1+\delta},\qquad \beta=.42\delta .
\]
These follow by using a surviving reserve port for each physical site in the prefix estimates of OpenAI Sections 4--5. The weights are bounded below. When a uniformly selected unexposed site \(x\) in a tile is visited, the diagonal increment is \(b=\zeta+w t r_x\) where \(\zeta\) is real, conditionally centered, of variance \(wt\), bounded by \(C\sqrt t\). This also covers the last suffix. The exact inverse jump is
\[
                  -g_{ix}g_{xj}\frac{b}{1+b g_{xx}} .
\]
The scalar factor has magnitude \(O(\sqrt t)\) and conditional mean \(O(t^{1+\beta})\) by expansion through the second term using the lag. Before division by the number of remaining permutation slots the sum of absolute conditional means is therefore \(O(t^\beta)\). The summed conditional second moment is \(O(t^\delta)\) by row fourth powers and Cauchy. A single jump is \(O(t^{\delta/2})\) by the same bounds.

Run these tests up to first invalidity, with zero increments at inactive slots. The random permutation costs at most a harmonic sum \(O(\log K)\) per tile for the summed mean and bracket. The bounded martingale Bernstein inequality at threshold \(t^{\delta/4}\) has failure smaller than any inverse power of \(K\) since \(t\le C  K^{-\theta}\). A polynomial union covers pairs, tiles and stages. All conditioning is \emph{before} the next slot and its input, never on eventual success. On the intersection with successful first trials the prefix estimates hold throughout.

Only \(O_d(1)\) tiles in a sweep come within one tile side of i. In all further tiles the collapsed-metric exponential bound of OpenAI Section 5 gives \(C t^{-1}\exp(-c t^3\,{\rm dist}(i,x))\) for \(g_{ix}\) at the prefix. The tile side is comparable to \(t^{-6}\). Thus even summing absolute jumps over all further sites costs a negligible amount. The reset changes \(g\) entrywise by \(O(t^{.35\delta})\) by OpenAI Proposition 7.4. Summing the positive powers of \(t\) proves (S).

The same argument applies on the main torus when the initial scale is a negative power of its volume. We use (S) on auxiliary tori. The spatial tail proof in Section~\ref{sec:tail} does not use (S) or require any global absence of late failures starting from a fixed scale.

\section{A bound on approximate eigenvectors in small regions}\label{sec:residual}
The proof template here is Yang and Yin, Proposition 8.3 and its proof, pp. 42--46 (YY). The new distribution-specific point is replacing their Gaussian comparison-torus continuation in (8.12) by the original uniform-site construction. The other steps are the YY argument. The scale and independence checks are recorded to make the dependency precise.

\subsection{Claim in a local form}

For any fixed \(B\) and \(D\) positive, large \(r\), and a prescribed center, except with probability at most \(C_{B,D}e^{-D r}\), there is no nonzero vector \(f\) supported in a box of radius \(r^B\) satisfying
\[
                     \|(H-u)f\|_2<e^{-20r}\|f\|_2                  \tag{R}
\]
for any \(u\) in the compact band of Section~\ref{sec:survivors}. The residual includes the equations just outside the support. The ambient lattice may also be a large torus in which that box and its one-step enlargement embed. This last observation follows by copying the finite block of iid variables to a comparison torus with fresh exterior.

\subsection{A rank bound on the comparison torus}

Work at a prospective maximum of the vector. Choose \(B_0>B+1,\ P>1000d^2(B_0+2)\), and a comparison torus of volume \(K=4^{20dm'}\asymp r^P\). A box S of radius \(r^{B_0+1}\) around that maximum contains the original support and a margin, and satisfies \(|S|\le K^{1/(1000d)}\). Consider paths from this point of \(\lfloor\sqrt r\rfloor\) steps of lattice length at most two, strictly increasing in the first coordinate. Start with deterministic u. Set \(T=(H_K-u)^{-1},\ \alpha=K^{-100},\ C=\alpha(H_K-u+i\alpha)^{-1}\).

For any fixed \(m\) and arbitrarily large fixed \(D'\), except with probability \(O(K^{-D'})\), on every such path the matrix from the path to the exterior of \(S\) in \(C\) has more than \(m\) singular values greater than \(K^{-1000}\). Here is the replacement calculation.

Choose \(\theta>0\) small enough that \(K^{1.03\theta}\ll r^{1/4}\), \(K^\theta\ll r^{1/4}\), and the starting stage of (S) precedes the clearing cutoff. Apply Section~\ref{sec:survivors} at \(t_*\asymp K^{-\theta}\), ending at the original uniform schedule height \(h_Q\asymp K^{-1/(20d)}\). The metric defect at the start is \(O(K^{1.03\theta})\). Since no further deletions occur on the event used there, the path contains at least \(c\sqrt r\) active vertices. Indeed two consecutive terminal vertices cost zero even for a two-edge step, while each active path vertex can account for at most four units of cost. The path length in the first coordinate gives the lower metric bound. Choose any fixed number of these vertices separated by at least \(r^{1/4}\) using their strictly increasing first coordinates.

The collapsed-metric bound \(C t_*^{-1}\exp(-c t_* d_{\rm term})\) and (S) give off-diagonal entries \(o(1)\) between the chosen active vertices at completion. The final active imaginary diagonal is bounded below. Thus on their span the imaginary part of the active inverse is bounded below by a positive constant. By Ward the active rows of that inverse on every vector \(v\) in this span have norm at least \(c h_Q^{-1/2}\|v\|\). The same lower bound up to constants holds for \(\|Tv\|\), since the active inverse applied to \(v\) equals the active restriction of Tv plus the active inverse times the bounded diagonal \(h_Q R\) applied to that restriction. The active inverse has norm at most \(C/h_Q\).

We establish the determinant bounds in YY (8.15) using independence and the bounded density. For a principal set \(U\), iteration of the one-site Schur formula and expansion in minors give
\[
  \mathbb E|\det T_{UU}|^{1/2}\le C_\lambda^{|U|},\qquad
  \mathbb E|\det(I+ibT_{UU})|^{1/2}\le(1+C_\lambda\sqrt b)^{|U|}.
\]
Consequently after discarding at most a fixed number \(j\) of exceptional right singular vectors of each of \(T\) and \(T_{SS}\), the respective norms are bounded by \(K^6\) and \(K^{1/(50d)}\), with failure \(O(K^{-D'})\). Use \(b=K^{-4},K^{-1/(100d)}\), respectively, and choose \(j\) large. Start with \(m+1+2j\) separated vertices. After intersecting with the two good singular subspaces, the dimension is at least \(m+1\). The exterior output under \(T\) has norm at least
\[
                 (c K^{1/(40d)}-K^{1/(50d)})\|v\|.
\]
The \textbf{strict gap} between these exponents allows the much higher final height of the uniform certificate in place of YY's near-spacing height. Replacing \(\alpha T\) by \(C\) on these vectors costs at most \(\alpha^2 K^{12}\|v\|\) by the spectral theorem. This proves the needed rank comparison, simultaneously for the paths.

\subsection{Completion of the rectangular estimate}\label{sec:rankproof}
We give the rest of the argument explicitly. This is a version of the method of Yang and Yin \cite[Section 8.3]{yy}, with a uniform-site comparison above. In particular no Gaussian-site probability estimate from that work is an input.

All singular values are ordered from largest down. We first record why the determinant estimates above apply to every real spectral parameter in the deterministic mesh. At any one parameter all principal inverses of the Hamiltonian exist almost surely by absolute continuity. In a principal minor of the inverse including i, eliminate i. The determinant factors as \(T_{ii}\) times the corresponding minor of the inverse with i removed, by the block inverse formula. Conditional integration of \(|T_{ii}|^{1/2}\) costs at most \(C_\lambda\), since \(T_{ii}=1/(v_i-c)\) with c independent of \(v_i\). Iteration gives the first estimate. Expand the second determinant in principal minors and use subadditivity of the square root. In particular the probability of at least j singular values above L is at most
\((1+C_\lambda\sqrt b)^{|U|}(bL)^{-j/2}\)
when \(bL>1\), by real symmetry.

\paragraph{A fixed source.}
Fix any deterministic real vector z, put \(Y=Tz\), and take
\[
 f_i=\log\big(\max(e^{-3r},\min(|Y_i|,e^{-2r}))\big),
 \qquad D=\operatorname{diag}(e^{f_i}).
\]
Here D is a matrix, unrelated to the requested probability exponent. For an arbitrary fixed \(A>1\) put \(H_1=100(A+1)r\). Outside a set of probability \(O(e^{-2Ar})\), every \(k\)-rowed minor of \(T\) is at most \(e^{H_1}K^{6k}\) in modulus. Indeed all are bounded by \(K^{6k}|\det(I+iK^{-6}T)|\) by the singular values. This bound is simultaneous in k.

For row and column sets \(I,J\) of equal size k the real Jacobian of \(Y_I\) in \(v_J\) has entries \(-T_{ij}Y_j\). On the set where it is nonsingular the map is one-to-one when all other sites are fixed. Two inputs with the same outputs obey
\(T_{IJ}\operatorname{diag}(v'_J-v_J)Y'_J=0\).
Invertibility forces the diagonal product to vanish, hence \(Y'=Y\) by the full inverse identity, and all \(Y_j\ne0\) on J force equality of inputs. On the singular set the Jacobian contributes zero. Integrate its absolute value multiplied by \(\prod_{i\in I}e^{-f_i}\) on the event \(\max_{i\in I}|Y_i|\le e^{-2r}\). Change of variables gives at most
\[
 \left((2\lambda)^{-1}\int_{-e^{-2r}}^{e^{-2r}}
                 \frac{dx}{\max(e^{-3r},|x|)}\right)^k
 =((1+r)/\lambda)^k .
\]
Thus simultaneously all these weighted minors on their respective events cost at most \(e^{H_1}K^{20k}\) except with probability \(O(e^{-2Ar})\), by summing over at most \(K^{2k}\) choices at each size.

Expand any minor of \(D^{-1}TD\) first along columns with \(|Y_j|\le e^{-3r}\), then along remaining rows with \(|Y_i|>e^{-2r}\). In the first removed determinant all column weights are minimal, and in the second all row denominators maximal, so each costs at most its ordinary minor bound. In the remaining minor the weighted Jacobian applies since \(e^{f_j}\le |Y_j|\) on its columns. With at most \(4^k\) terms the bound is \(e^{3H_1}K^{30k}\).

Let \(B=\alpha D^{-1}TD\), \(J_0=I+iB\), \(B'=D^{-1}CD=B J_0^{-1}\). The Hilbert--Schmidt bound for exterior powers gives \(\prod_{i\le k}s_i(B)\le e^{3H_1} K^{-60k}\) for \(k\ge1\). Consequently \(\prod_i(1+s_i(B))\le 2 e^{3H_1}\) by the elementary symmetric sums. As \(|\det J_0|\ge1\) by similarity and \(s_i(J_0)\le1+s_i(B)\), each product of the first k singular values of \(J_0^{-1}\) is at most \(2e^{3H_1}\). Apply submultiplicativity of exterior powers and the same binomial sum to get
\[
                \prod_i(1+s_i(B'))\le4e^{6H_1}.
\]

\paragraph{Many disjoint certificates.}
Put \(F=CD^2 C^*\) and
\[
 L_F(t)=\tfrac12\log\frac{\det(D^2+e^{2t}I+F)}
                                 {\det(D^2+e^{2t}I)} .
\]
It is decreasing with total drop at most \(6H_1+\log4\) by the last product bound. On any interval the drop is increasing in positive matrix order in F. Indeed the derivative along a positive direction pairs it with the difference of the two inverses, which is positive semidefinite.

Let \(w_0=10^5\log K\) and choose centers s spaced \(4w_0\) apart with \([s-w_0,s+w_0]\) strictly inside \((-3r,-2r)\). There are at least \(r/(5w_0)\) such centers for large r. Write
\(X=\{i:f_i<s-w_0\}\), \(Z=\{j:f_j>s+w_0\}\).
If k singular values of \(C_{XZ}\) exceed \(K^{-3000}\), take V with the corresponding orthonormal right singular columns supported on Z. Then \(F\ge F'=e^{2(s+w_0)}CVV^*C^*\). The determinant lemma gives
\[
 L_{F'}(s+w_0)\le(k/2)\log2,\quad
 L_{F'}(s-w_0)\ge(k/2)\log(1+e^{4w_0}K^{-6000}/2).
\]
Here the upper bound uses \(\|C\|\le1\), and the lower uses only rows in X. Thus the drop exceeds \(kw_0\). For \(m_0=\lceil10^4(A+1)\rceil\) at least \(\lfloor r/(20w_0)\rfloor\) of the intervals have \(s_{m_0+1}(C_{XZ})\le K^{-3000}\), by the total drop.

Suppose \(|Y_i|\ge e^{-r}\) along a monotone path and \(|Y_i|\le e^{-4r}\) off S. For each good interval retain only the variables outside \(X\cup Z\). This set forces the physical event that some path-to-exterior block has \((m_0+1)\)-st singular value at most \(K^{-1000}\), or some potential exceeds \(\lambda\) in modulus. Indeed for a completion in the support, change X first and Z second. The X change multiplies the block on the left by \(I-\alpha^{-1}C'_{XX}\Delta_X\), and the Z change multiplies it on the right by \(I-\alpha^{-1}\Delta_Z C''_{ZZ}\), using the new matrices at each change. Each norm is at most \(1+2\lambda/\alpha\), so their product times the error \(K^{-3000}\) is below \(K^{-1000}\). Restrict rows to the exterior and columns to the path. The coordinate sets are used as fixed sets in these identities even when the amplitudes change.

The retained sets are pairwise disjoint. The forced event is Borel by finiteness of the path family and continuity at positive regularization, and depends on no auxiliary history. By the preceding rank estimate its probability is at most \(C_{D'} K^{-D'}\) for any prescribed fixed \(D'\). Apply the multiple-event disjoint occurrence inequality \cite[Theorem 6]{bkr} in the product law. With \(D'>10^8(A+1)\), the probability of the required number of disjoint certificates is at most
\((C_{D'}K^{-D'})^{\lfloor r/(20w_0)\rfloor}\le e^{-Ar}\)
for all sufficiently large r. Including the earlier exceptions proves the fixed-source estimate.

\paragraph{Removing the source restriction.}
Use an energy mesh of step \(e^{-20r}\) on a slightly larger compact interval. If (R) occurs, take a real or imaginary part of no greater relative residual and normalize its largest entry to one in modulus. Rounding the energy costs at most \(2\sqrt K e^{-20r}\) in absolute residual including the original error, hence at most \(e^{-18r}\). The equation one step ahead of a large entry in the first coordinate expresses that entry in terms of entries with strictly larger first coordinate at distance at most two and a residual. Iteration gives a monotone path of \(\lfloor\sqrt r\rfloor\) steps with all amplitudes at least \(e^{-r/2}\), since each step loses at most a fixed factor apart from the exponentially small error. Choose the copied box with ample space for these steps.

For any prescribed \(A_1\), at one mesh energy, outside probability \(O(e^{-A_1r})\) one has \(\|T\|\le e^{C_2r}\) and the rank k of \(P=1_{\{|H_K-u|\le e^{-6r}\}}\) is at most a fixed \(m_1\), by the determinant estimate at \(b=K^{-6}\) with \(C_2,m_1\) sufficiently large. For the normalized vector v one has \(\|(I-P)v\|\le e^{-12r}\), so \(k>0\). A real orthonormal frame of P has k rows with least singular value at least \(K^{-k/2}\), by Cauchy--Binet and the unit norm bound. Solve on just those coordinates for a source z with
\(Pz=(H_K-u)Pv,\ \|z\|\le K^{k/2} e^{-18r}\).
Then \(PTz=Pv\) and \(\|(I-P)Tz\|\le e^{6r}\|z\|\). Rounding to spacing \(e^{-(C_2+12)r}\) leaves a deterministic list, including all sparse supports, of size at most \(e^{C_3r}\) containing a source whose inverse image agrees with v within \(e^{-9r}\). This gives the two amplitude bounds used above. Choose \(A_1\) above the desired probability exponent plus 22, then \(C_2,m_1,C_3\), then \(A>A_1+C_3+2\), then \(m_0,D'\). A union over the source list, mesh and polynomially many possible maxima proves (R). The copied residual event depends only on the original local variables, so extending to the auxiliary torus has not changed its probability.

\section{Controlling the contribution of distant sites}\label{sec:tail}
We need more than the active second moment, since the reconstruction of the missing sites has random costs. The following estimate uses only the \textbf{relative} form recursion, metric decay and packing in Section~\ref{sec:survivors}. It does not require independent deletions or a rate for ergodic averages.

Write \(h\) for the final scale on the torus, \(L\) for its side, \(N\) for its volume, and \(D_h,g_h,p_h\) for the final active objects. On the certificate event put
\[
        \mu_{ij}=N^{-1}h\,p_{h,i}p_{h,j}|g_h(i,j)|^2
\]
on surviving pairs. Its total mass is bounded by Ward. Let \(d\) in a distance expression mean the shortest periodic lattice distance, and write \(d_l(i,j)\) for the absolute shortest distance along coordinate \(l\). We propose that, for some \(\epsilon>0\) uniform over sufficiently large tori and compact band energies,
\[
             \sum_{ij}\mu_{ij}(\sqrt h\,{\rm dist}(i,j))^{2+\epsilon}
                          \le C_\lambda.                            \tag{M7}
\]

\subsection{Comparing to an earlier scale}

At a reset at scale \(t\), \(h\ll t\ll1\), define \(P=\mathrm{diag}p_t\), \(W=t|g_t|^{\circ2}\) on its active set A. Then \(Wp_t=p_t\), \(W\) is entrywise nonnegative and symmetric, and \(D_t=P(I-W)P\). Let \(\tau=h/t\) and define
\[
     Q=\sum_{n\ge1}\tau(1-\tau)^{n-1} W^n,\qquad
                 D_* = P(I-Q)P .
\]
Its inverse form on neutral charges is exactly \(\tau X_t+(1-\tau)P^{-2}\). Indeed for neutral \(y\), \(P^{-1}y\perp p_t\). Diagonalize \(W\) there and invert \(1-\tau w/(1-(1-\tau)w)\). Congruence gives the assertion on the quotient by constants. On the final active set \(B\), the successive relative comparisons yield
\[
 (1-Ct^\alpha)\min_{F|_B=f}D_*(F)\le D_h(f)
          \le(1+Ct^\alpha)\min_{F|_B=f}D_*(F),                    \tag{M8}
\]
for some \(\alpha>0\). To see this, extend final neutral charges by zero. Iterating the affine recurrence costs a product \(1+O(\sum_{u\le t}u^{.10\delta})\) on the geometrically spaced scales \(u\). Replacing all intermediate inverse squared weights on those charges by the initial ones costs \(1+O(t^{.35\delta})\) by the reset estimates and the positive lower bound. The diagonal coefficients telescope to \(1-\tau\). Invert the two-sided comparison on final neutral charges, equivalently using quadratic duality. Only the early starting point must be a reset. This is the earlier-scale version of the telescoping comparison in Goel Section 3.

Write \(f_k(i)=e^{ikx_{i,l}}\) for a nonzero torus frequency. In what follows each energy on this wave is divided by \(N\). By the lower comparison of \(X_t\) with \(c_\lambda t\Lambda^\dagger\), the energy \(D_*(f_k)/N\) is at most \(C_\lambda k^2/h\). Indeed the inverse lower estimate after multiplication by \(\tau\) tests against torus charges, and the dual supremum can be enlarged to all neutral torus charges. This bound holds also for \(D_h\). Put \(b=|A\setminus B|/N\le C t^{8d-1-.46\delta}\) by packing. The minimizing extension of \(f_k|_B\) has modulus at most one by the discrete maximum principle, since \(D_*\) is a connected graph form. Its difference from the original wave has squared norm at most \(4Nb\). By orthogonality to variations supported on the deleted set, the energy loss divided by \(N\) is at most \(C b\) using \(\|D_*\|\le C\). Use this additive estimate \textbf{only at the larger frequency}.

\subsection{Fourth moment of the reference walk}

The matrix \(P^{-1} W P\) is stochastic and reversible with invariant weights proportional to \(p_t^2\). Thus the normalized reference energy is the integral of \(1-\cos(k d_l)\) against a bounded-mass pair measure \(\mu_*\) corresponding to that stationary walk run for an independent geometric number of steps of mean \(1/\tau\). For its single step,
\[
                    \mathbb E {\rm dist}^4\le C t^{-4.4}.
\]
Up to radius \(t^{-1.1}\) this is immediate. Beyond it the collapsed-distance estimate in Section~\ref{sec:survivors} gives \(C t^{-1}\exp(-ct\,{\rm dist})\) for the inverse, as the metric defect costs \(O(t^{-1.03})\). Summing over polynomially many sites in each distance shell gives the claim, even without any assumption on \(L\) relative to \(t\).

For completeness, on a stationary reversible chain with operator \(U\) and a real or complex test \(F\),
\[
 \mathbb E|F(X_n)-F(X_0)|^4\le C n^2\mathbb E|F(X_1)-F(X_0)|^4 .
\]
Subtract the backward martingale sum with increments \(F(X_{j-1})-U F(X_j)\) from the forward sum with increments \(F(X_j)-U F(X_{j-1})\). The result is the endpoint difference of \(F+UF\). Add the difference of \(F-UF\) to recover twice the desired difference. Each martingale increment and each endpoint correction has fourth moment bounded by a constant times the one-step fourth moment by conditional Jensen. The fourth-moment martingale inequality followed by Cauchy gives \(C n^2\) as asserted. Apply this to the coordinate phases at \(k_0=2\pi/L\), whose chord lengths are comparable to \(d_l/L\) over the entire torus. Averaging the geometric time yields
\[
            \sum\mu_*\, d_l^4\le C h^{-2}t^{-2.4}.                 \tag{M9}
\]

\subsection{Measuring the tail by a difference of two energies}

Set
\[
     A(k)=h D_h(f_k)/(Nk^2),\qquad
     A_*(k)=h D_*(f_k)/(Nk^2).
\]
These are bounded. For \(R_0\le R\le h^{-1}\) take \(t\) a reset comparable to \(R^{-1/3}\) and \(k\) the nearest torus frequency to \(10\sqrt h/R\). Enlarge the fixed \(R_0\) to ensure that such a reset occurs below the initial scale. Since \(L\asymp h^{-20}\), rounding is harmless. The two-wave difference controls the \textbf{squared} tail:
\[
   h\sum_{d_l>R/\sqrt h}\mu_{ij}d_l^2
                      \le C(A(k_0)-A(k)).
\]
Indeed the difference of the two chord quotients is nonnegative at every displacement, by \(|\sin(nu)|\le n|\sin u|\) at the integer harmonic. The first quotient is at least \(2d_l^2/\pi^2\), and the second at most \(2/k^2\), negligible by the factor 10 on the indicated tail.

Apply (M8) to the upper at \(k_0\) with the unmodified wave and the lower at \(k\) with the deletion cost. Equation (M9) and the scalar Taylor remainder then give
\[
 \begin{split}
 A(k_0)-A(k)&\le A_*(k_0)-A_*(k)+C_\lambda t^\alpha+C R^2 b\\
 &\le C_\lambda\left(R^{-2}t^{-2.4}+t^\alpha+
                                    R^2 t^{8d-1-.46\delta}\right).
 \end{split}
\]
All three terms decay by a positive power of \(R\). For the tail beyond \(h^{-1}\) in rescaled distance, the physical distance exceeds \(h^{-3/2}\). Direct final collapsed exponential decay with defect \(O(h^{-1.03})\) makes every fixed polynomial weight there negligible. The bound for small \(R\) follows from the lowest phase. Dyadic summation and the coordinate union prove (M7), for any sufficiently small positive \(\epsilon\). The available power is small. Replacing the relative inverse comparison by an additive norm estimate would break the first-frequency step.

\section{Full-lattice reconstruction and conductivity}\label{sec:lift}
Continue Section~\ref{sec:tail}. The estimates below use the uniform construction and the rectangular estimate (R) in Appendix~\ref{sec:residual}. Denote the final active set by A and its complement by \(B\). Use the letter \(R\) for the diagonal complex profile on A, extended by zero on \(B\). Let
\[
 M=H_L-E-hR,\qquad G=M^{-1},\qquad g=G_{AA},\qquad
                  Z=(H_L-E-ih)^{-1}.
\]
\(N\) is volume. The diagonal entries of \(R\) are bounded, with imaginary parts bounded below on A. All data in \(G\), including potentials on \(B\), are already final. The goal is to show
\[
       \frac1N\mathbb E \sum_{ij} h^2 {\rm dist}(i,j)^2 |Z_{ij}|^2
                         \le C_\lambda .                            \tag{M10}
\]
We will also obtain a power gain on spatial tails. The expectation is over the site law and any auxiliary history. No conditioning independence of the inverse and the exceptional sets is assumed.

\subsection{Local costs have all fixed moments}

On success decompose \(B\) into components obtained by joining terminal sites at graph distance at most two. For a component with last deletion stage \(j\), all its edges were already free in the collapsed metric at \(j\). Hence its diameter is at most \(r_j=C4^{1.03j}\) by the stage metric bound. If the component touches the radius-two neighborhood of a fixed site \(x\), some site within distance \(r_j+2\) of \(x\) was newly deleted at \(j\). The probability of this event is at most \(C\exp(-4^{c j})\) by Section~\ref{sec:survivors} with a decreased \(c\). The number of distinct components meeting that neighborhood is bounded by \((2d+1)^2\).

Write \(U=M_{\cdot B}\), which is real, and \(L_B=(U^*U)^{-1}U^*\). Distinct component column groups have disjoint row supports. Equation (R) on the ambient local ball bounds each block of \(L_B\) by the reciprocal residual. More precisely, for any fixed moment order \(p\) choose \(0<\theta<c\) and \(B\) in (R) sufficiently large that for \(r\ge 4^{\theta j}\) the box of radius \(r^B\) covers the whole component and the neighborhood of \(x\). If that larger box would not embed, simply apply (R) to a copy in the infinite lattice of the \textbf{actual} box of radius \(r_j+3\) with one boundary layer. It embeds since the last clearing stage is at most \(m/2\). On the copied event any violating vector inside the actual box is also supported in the larger one. The ambient potential is iid before the history is examined, so no conditional sampling on the bad component is needed.

For a block incident on \(x\) at stage \(j\) the probability that its norm exceeds \(e^{20r}\) is thus at most \(C_D e^{-D r}\) for \(r\ge 4^{\theta j}\), with \(D\) arbitrary. Below that threshold bound by the probability of the late deletion. Integrating the two parts shows that every fixed polynomial in \(r_j\) times any fixed p-th power of the block norm has summable expectations over \(j\). Indeed the low part costs \(C 4^{C'j}\exp(20p4^{\theta j}-4^{cj})\). In the upper part take \(D>20p+1\). Fixed early exceptions are harmless by the same large-r estimate. This is a local use of the residual theorem, stronger for this purpose than a global subpower maximum.

\subsection{Weighted matrix multiplication}

Define \(J_A=I_A,\ J_B=-L_B M_{\cdot A},\ W_A=0,\ W_B=L_B\), with row subscripts. Then
\[
                  G=JgJ^\top+JW_{\cdot A}^\top+W .                  \tag{M11}
\]
Indeed multiply \(MG=I\) by the left inverse, and use ordinary transpose symmetry. Each row or column of \(J\) and \(W\) has absolute sum, support size and maximal displacement bounded by fixed powers of the local diameter and norm costs just estimated. The same holds for products of a fixed number of costs attached to a component and its neighbors: use H\"older for fixed sites, and for a random neighborhood sum the polynomially many sites in each dyadic diameter range with the corresponding tail. The potentials are bounded. In particular there are nonnegative row weights \(c_i\) on A with \(\sup_i\mathbb E[1_{\rm success} c_i^p]\le C_p\) for every fixed \(p\), controlling both sums and spreads in what follows.

For explicit bookkeeping use the nonnegative kernel \(T_{xi}=|J_{xi}|\) and \(r_x=\sum_i T_{xi}\). For normalized rescaled displacement \(d_{ij}=\sqrt h\,{\rm dist}(i,j)\) and any fixed \(\alpha\ge0\), set \(c_i=1+\sum_x r_x T_{xi}(1+{\rm dist}(x,i))^\alpha\). A column of \(J\) sees terminal components within graph distance two and its identity row, and \(r_x\) on any such component uses that same local block. Weighted Cauchy and the triangle inequality give
\[
 \frac hN\sum_{xy}(1+d_{xy})^\alpha |(JgJ^\top)_{xy}|^2
          \le C_\alpha \sum_{i,j\in A}\mu_{ij} c_i c_j(1+d_{ij})^\alpha .
\]
For \(W\) and the local product the same sum is bounded in expectation by \(C h\), directly using the weighted row and column sums. For example replace the inner \(g\) in the Cauchy estimate by the identity and the second \(J\) by the corresponding columns of \(W\). All estimates involving \(G\) are restricted to success.

Now \( \sum_j\mu_{ij}\le C/N\) and likewise for columns by Ward and the lag bound. For \(2<\alpha<2+\epsilon\) use H\"older first on pairs, with exponent \((2+\epsilon)/\alpha\) for the spatial factor, then Cauchy for the weights. Equation (M7) and the marginal bound give
\[
   \mathbb E 1_{\rm success}\frac hN
           \sum_{ij}(1+d_{ij})^\alpha |G_{ij}|^2\le C_\lambda.        \tag{M12}
\]
The large but finite moment orders required here are why a uniform-integrability statement alone would be insufficient.

\subsection{Scalar damping}

For any diagonal test \(f\), with \(V=h(iI-R)\), the inverse identity gives
\[
 [f,Z]=(I+ZV)[f,G] (I+VZ).
\]
The two exterior norms are bounded by a fixed constant because \(h\|Z\|\le1\). Apply this to the lowest lattice phase in each direction. Its chord divided by frequency is comparable to periodic coordinate distance. This proves (M10) on success by (M12). On failure use the deterministic velocity estimate \(h^2 N^{-1}\|[f,Z]\|_{\rm HS}^2/k_0^2\le C h^{-2}\), where \(k_0=2\pi/L\). The certificate failure probability absorbs every power of \(h\). Pass to infinite volume at the prescribed energy and \(h\) using the deterministic exponential resolvent estimate at scalar damping, with \(L\asymp h^{-20}\). Thus the physical two-Lorentzian conductivity is bounded above \textbf{uniformly in h} on each compact energy subinterval of the interval \(I\) at sufficiently weak fixed uniform disorder.

For any physical height \(h/4<y\le h\) use \(V=iyI-hR\) in the same identity. Since \(\|Z\|\le1/y\) for the new scalar inverse \(Z\) and \(h/y\le4\), the estimate holds across the original geometric schedule.

\subsection{A direct positivity argument}
The physical lower bound is due to Goel \cite[Theorem 1.2(3)]{goel}. For completeness we derive the fixed-\(\lambda\) positivity needed here without invoking an additional scheduling result or any moment of the reconstruction. Write A also for coordinate restriction and set \(g=AGA^\top\), \(Z=(H_L-E-iy)^{-1}\), \(h/4<y\le h\), \(D=hR-iyI\). Thus \(Z^{-1}=G^{-1}+D\).

Choose \(f=e^{ikx_1}\) at the torus frequency nearest \(\sqrt y\). With \(f_A=AfA^\top\), the active commutator \(B=[f_A,yg]\) satisfies \(\|B\|\le C\) and \(\|B\|_{\rm HS}^2\ge c yN\). For the latter use \(X_h\le C_\lambda(I+h\Lambda^\dagger)\) on neutral charges and the constant kernel. By quadratic duality the Hilbert--Schmidt square dominates a constant times
\[
 \min_b\Big(\sum|\nabla b|^2+y\sum_{i\in A}|f_i-b_i|^2\Big).
\]
Indeed the dual form of this minimum is \(y^{-1}I+\Lambda^\dagger\) restricted to neutral active charges, and \(y/h\) is bounded below. Partition into boxes with sides between \(100/|k|\) and \(201/|k|\). Those with at least a quarter of their sites active cover at least a third of the volume. On each coordinate line in such a box fewer than one eighth of its sites can be within \(1/20\) of any fixed complex number in phase value. This follows by counting arcs of length at most \(2\arcsin(1/20)\), including the two incomplete periods. Use the box mean of b as that number and then the cube Poincar\'e bound. Each such box costs at least a constant times y times its volume. This proves the assertion.

Let \(\Pi=1_{\{|H_L-E|\le\varepsilon h\}}\) and let P project orthogonally off the range of \(AG\Pi D\). Then \(B=L[f,yZ]L^\top\) for \(L=A(I+GD)\). Since
\(AG(H_L-E)=(I+h g ARA^\top)A\),
one has \(\|PL\|\le1+C/\varepsilon\). By orthogonality of the discarded blocks,
\[
 (1+C/\varepsilon)^4\|[f,yZ]\|_{\rm HS}^2
 \ \ge\ \|PB\overline P\|_{\rm HS}^2
 \ \ge\ c yN-2\|B\|^2\operatorname{Tr}\Pi .
\]
Rank-one spectral averaging gives \(\mathbb E\operatorname{Tr}\Pi\le\varepsilon hN/\lambda\) unconditionally. To see this, integrate the imaginary part of the diagonal inverse \(1/(v_i-z_i)\) in the independent variable \(v_i\), using \(\Im z_i>0\), then integrate over energy and take a boundary limit on enlarged intervals. The integral over the full real line of the imaginary part is \(\pi\). Average the displayed estimate on success, discard the success indicator on the positive physical cost and bound the rank loss unconditionally. Choose \(\varepsilon\) small at fixed disorder, then y small. Finally use \(|f_i-f_j|\le |k|d_1(i,j)\), \(k^2\asymp y\), translation invariance and scalar exponential comparison with the lattice. This yields the lower bound of H1.

\section{Control of the physical Green function on the diagonal}\label{sec:global}
We use the real-energy comparison strategy of \cite[Section 8]{yy}. We will need it on a grid around one initial energy. The late construction keeps the original tiled ordinary sweeps and all the original powers of \cite{openai}.

\subsection{Scales and stopping}

On the tori \(N=4^{20dm}\) run the uniform construction with final retained height \(u\asymp 4^{-m}\). Put \(b=1/(20d)\). Fix \(0<\theta<b/(1000d)\) and stop after a reset with \(T\asymp N^{-\theta}\). As in Section~\ref{sec:survivors}, with overwhelming probability the surviving set A is coupled, all remaining digits and suffixes there are fresh and terminal values on \(B\) are final. To justify the geometry one can first stop at \(j_1=\lceil C\log_4\log N\rceil\), \(C\) large depending on the desired failure power. With overwhelming probability no site is pending at \(j_1\) and no later birth occurs up to \(T\). The metric bound at \(j_1\) ensures polylogarithmic diameter of the zero-cost components. Use (R) and union bounds to obtain the rectangular left inverses of Section~\ref{sec:lift} with both absolute row and column sums \(N^{o(1)}\), simultaneously over energies in the compact band. Equivalently use its all-order moment conclusion on this prefix. None of these events is imposed by conditioning future digits.

Only the early history and committed terminal columns enter the starting tests. Continue with the true active digits, stopping on any failed first trial. Independence of previously unqueried bits refers to the pre-query history, never to eventual success.

\subsection{Height and real energy variation}

At fixed starting energy \(E\) use the same starting history for real energies within \(3\Delta,\ \Delta=N^{-5\theta}\). Keep the same final retained height \(u\) for this continuation. We reset the starting profile after shifting the real energy. Here are details of the admissibility check underlying this step.

On the starting history \(G=(H_{\rm cur}-E-T\mathrm{diag}_A r)^{-1}\) has the representation (M11). In particular \(\|G\|\le N^{o(1)}/T\), its maximum row norm is at most \(N^{o(1)}/\sqrt T\), and its maximum fourth-power row sum is at most \(N^{o(1)} T^{-1+\delta}\). All these follow by multiplying the active estimates by the local lift, whose row and column sums and ranges are subpolynomial, and adding the local terms. The energy shift changes \(G\) in operator norm by at most \(N^{o(1)}\Delta/T^2\).

For the relative form change use the extension argument of YY (8.32)--(8.36). A full extension \(\Phi\) of an active diagonal \(f\) can be taken with \(\|\nabla\Phi\|_2^2\le C_\lambda D_T(f)\) by duality from the \emph{upper} comparison \(X_T\le C(I+T\Lambda^\dagger)\), since \(I\le C_d\Lambda^\dagger\) on neutral torus vectors. For the local lifts the sum of squared differences on their supports is at most \(N^{o(1)}D_T(f)\) by paths of polylogarithmic length and their polylogarithmic overlap. The active commutator with the inverse has Hilbert--Schmidt norm comparable to \(T^{-1/2}\sqrt{D_T(f)}\). Expanding (M11) gives \(\|[\Phi,G]\|_{\rm HS}\le N^{o(1)}T^{-1}\sqrt{D_T(f)}\). Hence the compressed commutator changes by at most \(N^{o(1)}\Delta T^{-2}\sqrt{D_T(f)}\), including at the smallest nonzero frequency. Matrix and row perturbations also preserve the signed-square norm bound with slack (use row Cauchy on the entrywise squares).

\subsection{Stability of a sweep under an energy shift}\label{sec:slack}

Here is the margin argument that permits use of the ordinary-sweep proposition \emph{as stated} in \cite[Section 5]{openai}. We keep \(\delta=.01,\ \kappa=.005\delta\) unchanged. The important point is to stop at an interior reset, not at initialization, and use the slack left by the preceding sweep. In the notation of that work \(b_t=t_{n_0}t\) in the rough comparison. The factor \(t_{n_0}\) stays fixed in this continuation.

Use the event that no birth or pending site occurs past \(j_1\) through the start of the chosen stage, as above. In particular the preceding sweep has no deletions. Its reserve ratio \(\vartheta\) lies in \([1/4,5/8]\). The ordinary-sweep bound is \(0.7 T^{1+\delta}\) in fourth-power row sum before the reset, and the relative fourth-root cost of the reset is \(O(T^{.10\delta})\). Thus every row sum after the reset is at most \(0.9 T^{1+\delta}\) for T small. Likewise, the sharp diagonal coefficient is bounded by
\[
 1+\vartheta^{1-\kappa}T^\kappa+O(T^{.10\delta})
       \le 1+0.8T^\kappa .
\]
This is the affine comparison on neutral charges, with an additional relative \(O(T^{.35\delta})\) for the change of p. For the rough high coefficient, first fix \(C_0\) large enough that \(\vartheta C_0+C\) has a fixed margin below \(C_0\). For the low coefficients, profile bounds and signed norm one can keep strict interior margins throughout: the initialization has signed norm \(o(1)\), all subsequent increases are bounded by a fixed summable geometric series beginning at \(n_0\), and the low coefficients change by summable relative errors. In particular choose the disorder threshold so the signed norm stays below \(1/4\) before the shift. These are the estimates in the proof of uniform stage bounds in \cite[Section 7]{openai}; only the strictness of the inequalities has been retained.

For the shifted spectral parameter use the same partial matrix and the old profile first. The changes just estimated are \(O(T^{3-o(1)})\) in operator norm and \(O(T^{7/2-o(1)})\) relative in the commutator norm. For the latter, divide the commutator perturbation \(O(T^{-2-o(1)}\Delta)\sqrt{D_T}\) by \(T^{-1/2}\sqrt{D_T}\). For fourth-root row control multiply the operator perturbation by \(\sqrt T\) and compare with \(T^{(1+\delta)/4}\). For the entrywise square use Cauchy on the absolute row and column sums of its difference. The relative form estimate implies a constant kernel and passes to inverse forms by duality. The real terminal principal minor at a prescribed mesh energy is invertible almost surely for every possible terminal set, by absolute continuity and a finite union. No quantitative control of its inverse is used.

The shifted lag is \(O(T^{3-o(1)})\). Apply the absolute row lemma of \cite[Section 5]{openai} followed by the diagonal reset of \cite[Section 7]{openai}. The former applies with the same terminal metric and \(\|K\|<1/2\), bounded weights and the small lag. The latter costs \(O(T^{.35\delta})\) in profile, signed norm and relative form, and \(O(T^{.10\delta})\) relative in fourth-root row norm. Since \(.35\delta>\kappa\), the sharp diagonal slack absorbs the changes, including substitution of the new p. This verifies the exact boundary hypotheses with the original powers at the shifted energy. The metric and number of sites have not changed.

At each later stage use the original tile order and an independent permutation of \emph{all physical slots within each tile}. Inactive slots give zero updates. Until the first failure all active variables are coupled and the next bit or final residual obeys precisely the conditional interface in \cite[Section 5]{openai}. The conditional bound for a first trial gives total failure at most \(C N(1+\log N)\exp(-T^{-c})\) for one continuation. No failure is retried. One may supply unused auxiliary inputs for the hypothetical retries of the cited proposition, since the first trial is unchanged. There is no clearing on the event considered. Induct using the same affine comparison, ordinary sweep and reset bounds above, with total extra cost \(O(T^{.10\delta})\) in the low coefficients and signed norm. The final residual step uses its frozen profile and needs no reset. This justifies the entry martingale (S) throughout all these continuations. The operator calculation in Appendix~\ref{sec:twopoint} will be needed only at the central energy.

The initial lift is measurable in the prehistory. For clarity, test only the smallest singular values of the committed terminal column blocks uniformly over the compact energy interval. They use no unexposed active variables. Their possible failure is contained in the unconditional event (R) for some polynomially many locations with \(r\) a small fixed multiple of \(\log N\), using a sufficiently large box exponent and choosing the probability exponent last. The other factors of (M11) are bounded by these costs and the deterministic bounds on local entries. This avoids retaining an event on the whole field as a condition on future inputs.

\subsection{Returning to scalar diagonal entries}

Throughout the continuation the full lifts still have subpolynomial cost because the terminal columns are final. Changes of active potentials after \(T\) are deterministically \(O(\sqrt T)\) in sup norm by the digit tail. For the left inverse the Gram blocks are local and the usual difference identity for \((U^*U)^{-1}U^*\) costs at most \(N^{o(1)}\Delta\). Hence changes of \(J\),\(W\) cost at most \(N^{o(1)}(\sqrt T+\Delta)\) in both absolute sum norms. Multiplying by the initial active maximum entry \(O(T^{(-1+\delta)/4})\) still gives a power gain. Together with (S) and the resets, the full diagonal at completion is within a negative power of \(N\) of the initial full diagonal, uniformly on the shifted energy mesh. It is \(N^{o(1)}\) in imaginary part by (M11) and the active Ward identity: the imaginary part of \(J\) from the active damping is \(O(N^{o(1)}t)\), \(W\) is real and the active imaginary matrix is positive with bounded diagonal.

We give the analytic transfer in detail, following the strategy of YY Section 8.4. Freeze the final damping profile back to the profile at the central start. The reset bounds are summable, including the shifted initial reset. The product of the two full row norms times the change of damping bounds the error in each diagonal by a power. Write
\[
 Z(z)=(H-z-u\operatorname{diag}_A r_*)^{-1}.
\]
Let a real grid of spacing at most \(N^{-10}\) cover \([E-2\Delta,E+2\Delta]\). The same final field is used on every branch, each analyzed in its own filtration. A conditional union from the initial history is valid since no other branch's subsequent observations enter that filtration. At a grid point the frozen inverse has norm at most \(N^{o(1)}/u\), by the endpoint lift and the power-small change of the profile. By the inverse identity at distance at most \(N^{-10}\) these inverses interpolate without poles and at power-small entry cost. This gives the approximation of every diagonal by the same starting value on the segment, without bounding the inverses of the real terminal minors between mesh points.

For \(g_*\) the starting diagonal at one site, apply the Cauchy formula on the upper half-disk of radius \(\Delta\) to
\[
 (1-z^2/\Delta^2)(Z_{ii}(E+z)-g_*)
 \left(\frac1{z-iy'}-\frac1{z+iy'}\right).
\]
Here the contour integral divided by \(2\pi i\) is the residue at \(iy'\). The real-segment kernel divided by \(2\pi i\) is the Poisson kernel. On the arc the prefactor has modulus \(2\Im z/\Delta\), the pole difference is \(O(y'/\Delta^2)\) and \(\|Z(E+z)\|\le1/\Im z\) by dissipativity. Thus the arc contributes \(O(y'/\Delta^2+y'|g_*|/\Delta)\), a negative power of N uniformly for \(y'\le N^{-12\theta}\) since \(|g_*|\le N^{o(1)} T^{-1/4}\). We use this at positive heights only.

The starting imaginary diagonal is subpower. Indeed the active imaginary matrix is positive with bounded diagonal. In (M11) the real part of the lift costs a subpower, while its imaginary part has absolute row and column sums \(O(T N^{o(1)})\) since the terminal columns are real. The term with the latter part against the crude active maximum \(O(T^{-1/4})\) is small. Hence the same imaginary bound holds at the point just obtained by Cauchy. Let \(Q\) be the imaginary diagonal there and \(q\) that for the scalar physical inverse. The two Ward bounds and the inverse identity give
\[
 |Z_{ii}(E+iy')-G_{ii}(E+iy')|\le C(u/y')\sqrt{Qq}.
\]
In particular \(q\le Q+C(u/y')\sqrt{Qq}\), so \(q\le C' Q\) for \(u\le y'\). This removes the damping at power cost for \(y'/u\) greater than a power of N. No prior bound on the real part of the physical diagonal is needed. In this paragraph \(G(E+iy')\) denotes the true scalar inverse.

In particular the physical diagonal at height \(y_0=N^{-13\theta}\) approximates the starting diagonal and the full endpoint diagonal with a power gain.

Choose a fresh larger torus of admissible volume \(N'\asymp N^{25/24}\). With the same \(\theta\), both \(y_0=N^{-13\theta}\) and \(y\asymp N^{-b}\) obey
\[
 (N')^{-b}\ll y,y_0\ll (N')^{-12\theta}
\]
with power gaps. Compare these two \emph{scalar} heights there to its own common starting diagonal. Transfer to the original torus at each root by copying inside a ball of radius \(N^{2b}\) and using scalar exponential decay, with a polynomial union over roots. This couples neither history nor auxiliary profiles across volumes. It gives a uniform power approximation between \(q\) and the initial imaginary diagonal, also between the complex diagonals. The unknown factor at height \(u\) in the direct removal estimate is avoided.

For moments, couple consecutive dyadic scalar heights on the infinite field in this way, with power error on success and deterministic \(O(1/y)\) on failure. Arbitrarily high failure exponents give a summable bound in each fixed \(L^p\), with the same argument for arbitrary ratios in \([1,2]\). This controls local polynomial means. After truncating the \(y_0\) inverse at radius \(N^{15\theta}\), bounded differences cost at most \(O(N^{(26+15d)\theta})\) per input for the degree-two weighted sums. One may decrease \(\theta\) so this is small against the square root of the fixed cell volume. Larger fixed degrees require correspondingly smaller \(\theta\). For example a cell of side \(y^{-a}\) contains \(M\asymp N^{3ab}\) sites. The truncated dependence neighborhoods meet at most \(C M\) independent inputs, provided \(15\theta<ab\). Taking \((26+15d)\theta<3ab/2\) gives an exponential concentration bound at a small power tolerance. The change of means is power-small by the same diagonal comparison and moments. A polynomial union over cells and roots is permissible. This proves the cell estimates of H1. Arbitrary random masks require a separate centering argument.

The lower bounds in Section~\ref{sec:setup} also follow without independence of activity and potential. With overwhelming probability at least half the sites are active and each active \(q\) exceeds a fixed positive constant by the diagonal comparison. The expected fraction with \(|v_i|>3\lambda/4\) is \(1/4\), so the expected fraction of good active sites inside this interval is at least \(1/4-o(1)\). There \(a_i=(\lambda^2-v_i^2)^2\ge(7\lambda^2/16)^2\). Spatial averaging of the physical matrix and scalar exponential transfer give positive lower bounds for the infinite-volume means of \(q\) and \(a q^2\). The moment upper bound on \(q\) then handles their ratio. All constants here may depend on the fixed disorder.

\section{A simultaneous bound for the two-point operators}\label{sec:twopoint}
For the two-point recursion we use Section~\ref{sec:global} and the local rectangular reconstruction. Work at the central \(E\). Retained height \(u\) at completion, starting late scale \(T\asymp N^{-\theta}\) as there. In this section \(F\) and \(K\) refer to \textbf{full} matrices including the terminals:
\[
           F=t|G|^{\circ2},\qquad K=tG^{\circ2},\qquad
           P=\mathrm{diag}_A p .
\]
When acting on active coordinates alone \(P\) means the invertible diagonal there. Let A also denote coordinate restriction where unambiguous. At the start of a sweep \(F_{AA}p=p\) and \(\|F_{AA}\|\le1\). The full operator norms of \(F\),\(K\) are \(N^{o(1)}\) by row Ward and the local lift. We seek a power gain on a special class of full-lattice tests. A rank-one approximation to \(F\) in operator norm on the full lattice is neither needed nor expected on these scales.

\subsection{A discrete full two-point step}

Inside a sweep keep the old \(t\) in the definitions until final rescaling. Write \(\vartheta=t'/t,\ w=1-\vartheta\) and let \(S\) be either \(F\) or \(K\). We claim, in operator norm,
\[
          S_{\rm new}=\vartheta (I-w S_{\rm old}1_A)^{-1}
                              S_{\rm old}+O(N^{-c}).                \tag{T1}
\]
Here \(1_A\) is the diagonal projector. In (T1) the new matrix includes the reset if performed. We give details since entrywise approximation would not suffice.

Use a fresh permutation within each original tile. The error in (T1) is in operator norm and must be small simultaneously over the logarithmic number of sweeps. We use ordinary Euclidean operator norm, also for complex symmetric matrices. Write \(\le_*\) and \(O_*\) for estimates allowing subpower factors. Fix the prestate and write \(U=\sqrt{t}G\), \(S=|U|^{\circ 2}\) or \(S=U^{\circ 2}\), \(D_x=\mathrm{diag}(U_{\cdot x})\), \(a=t^{\delta/4}\). The lift gives \(Gf=J(Gf)_A+Wf\). The active diagonal damping at an intermediate prefix has imaginary part \(t\vartheta_i p_i\), where \(\vartheta_i\) is the fraction of damping remaining there. Ward includes the prefix factor \(\vartheta_i\ge 1/4\), so \(U^*U,UU^*\le_* \Im G+tI\) as positive forms, the second by conjugation. By the lifted row estimates,
\[
 \max_{i,x}\sum_j |G_{ij}|\,|U_{jx}|^2
 \le_* t^{-1/2} t^{(1+\delta)/2}=a^2.
\]
A Schur test with weights \(|U_{ix}|\) after diagonal sandwiching yields \(\|D_xU\|,\|UD_x\|\le_* a\), also with conjugations. Zero weights omit zero rows and columns. For example the absolute kernel dominating the sandwich of \(\Im G\) has entries \(|U_{ix}||G_{ij}||U_{jx}|\). After weighting and dividing by \(|U_{ix}|\), its row sum is the displayed quantity. The extra \(tI\) in the Ward bound contributes at most \(t\max_i|U_{ix}|^2\). The subpower fourth-power and second-power row bounds used here follow by applying (M11) to the surviving reserve-port estimates at the prefix: left and right multiplication costs subpowers in both absolute sum norms, hence in every intermediate sequence norm, and the purely local terms have subpower norms. The subpower losses here are uniform for all prefixes by the fixed lift and the active bounds.

For the physical pivot, \(b_x=\zeta_x+wt r_x\), \(\gamma_x=b_x/(\sqrt t(1+b_xG_{xx}))\). Its expectation is \(w\sqrt{t}(r_x-G_{xx})+O(t)\), and both second moments equal \(w+O(\sqrt t)\). In \(H_x=\Delta S\) the linear term for the unsigned square is
\(-2\Re(\gamma_x D_x\overline U D_x)\). For the signed square use \(-2\gamma_x D_x U D_x\). Quadratic terms have coefficient \(|\gamma_x|^2\) or \(\gamma_x^2\) on \(Se_xe_x^\top S\). Over any subset of possible next sites this gives
\[
 \left\|\sum_x \mathbb E_x H_x-w\sum_x Se_xe_x^\top S\right\|
 \le_* t^{.42\delta},\qquad
 \left\|\sum_x H_xH_x^*\right\|+\left\|\sum_x H_x^*H_x\right\|
 \le_* a^2 .
\]
Here \(\mathbb E_x\) fixes the prestate and candidate site. In the mean use \(\|U\|\le_* t^{-1/2}\) between the two diagonal families with \(\|\sum D_x^*D_x\|\le_*1\). For the square sums replace one diagonal times \(U\) by the small operator estimate. Quadratic terms use \(\|S\|\le_*1\) and \(\|Se_x\|\le_* t^{(1+\delta)/2}\). Both square estimates hold for arbitrary allowed hypothetical outcomes.

Let \(B\) project onto the visited active sites, with no contribution from inactive slots, \(L=(I+wSB)^{-1}\), \(C=LS\). Stop when \(\|C-S_{\rm start}\|>t^{\delta/16}\) or any prestate test breaks. Then \(L=I-wCB\) is bounded up to subpowers. Write \(e=e_x\), \(c_x=Ce\), \(d_x=1+w e^\top c_x\), \(B_x=B+ee^\top\),
\[
 \widehat L_x=L+c_x r_x^\top,\qquad
 r_x^\top=-w e^\top L/d_x .
\]
Here the row \(r_x^\top\) is local notation unrelated to the profile. Since \(\|c_x\|\le_* t^{(1+\delta)/2}\), \(d_x\) stays away from zero. Define \(A_x=\widehat L_x H_x\) and
\[
 M_x=-w(I+wB_x(S+H_x))^{-1} B_x.
\]
This inverse exists even for a possible first violating step by \(\|\widehat L_x\|\|H_x\|\le_* a\). The exact change is
\[
 \Delta C=-w c_xc_x^\top/d_x+
        \widehat L_x H_x\widehat L_x^\top + A_x M_x A_x^\top .
\]
Indeed the visited-projector change alone is the first term. At fixed \(B_x\), the change equals \(\widehat L_x H_x(I+wB_x(S+H_x))^{-1}\). Expand the right inverse once to get the displayed formula. Transposes here are ordinary transposes.

The following bounds address the loss from a pivot-dependent exterior inverse.

1. \(\|\sum c_x c_x^*\|\le\|C\|^2\) and \(\sup_x(\|r_x\|+\|M_x\|)\le_*1\). The family \(A_x\) has both square sums bounded by \(O_*(a^2)\). For the right square use the uniform norm of \(\widehat L_x\). For the left square split \(A_x=LH_x+c_x r_x^\top H_x\), use the common \(L\) on the first part and the column sum with \(\max_x\|H_x\|\le_* a\) on the second.
2. The difference from \(LH_xL^\top\) in the middle term is \(A_x r_x c_x^\top+c_x r_x^\top H_xL^\top\). The norm of its sum is \(O_*(a)\) by row-column Cauchy--Schwarz. This uses the common \(L\) in the second expression. The sum of the last nonlinear term has norm \(O_*(a^2)\) by the two outer families \(A_x,A_x^\top\). The pure-projector denominator correction sums to \(O_*(t^{(1+\delta)/2})\).
3. Each of the three terms in the exact formula has both square sums \(O_*(a^2)\). For the last two, on the left use the square sum for \(A_x\) and bound the remaining factors in norm. For the first use the small column and the column sum. Symmetry gives the other order. These inequalities hold pathwise and survive conditional averaging.

The leading conditional drifts cancel by \(LS=C\). The remaining summed drift is \(O_*(a)\), jump \(O_*(a)\) and bracket before division \(O_*(a^2)\).

\subsection{Accumulation in the original tile order}\label{sec:tile}
It is essential here to avoid paying one variance budget for every tile of the lattice. The factor \(N\) in such an argument would overwhelm all our gains. The following localization of the \emph{compensated increments} lets us retain the precise permutation law of the ordinary sweep in \cite[Section 5]{openai}.

Write \(T\asymp N^{-\eta}\) for the initial late height, with \(\eta>0\) small but fixed, and \(u\asymp N^{-1/(20d)}\) for the terminal height. Thus \(N\) is at most a fixed power of \(1/t\) for \(u\le t\le T\). We use the polylogarithmic metric defect and the subpower absolute row and column sums and ranges of the lift established above. When implementing a stop, we bound these quantities by \(t^{-\iota}\) for an arbitrarily small fixed \(\iota\), decreasing it to absorb any fixed number of products. The bounds hold throughout the continuations because the terminal columns are fixed and the other entries of the physical matrix are bounded. Test them using the committed columns, before exposing the active inputs.

Let \(Q\) be a tile and \(Q^+\) its concentric triple. Its side is \(4^{6n}\asymp t^{-6}\), including the last sweep. Write \(\Pi_Q\) for projection onto \(Q^+\). At a valid prestate on the stopped process,
\[
  |G_{ij}|\le C t^{-C}\exp(-c t\,d(i,j))
           \quad\text{if }d(i,j)>t^{-2}.
\]
Indeed the active inverse has this estimate by the collapsed-distance lemma of \cite{openai}. Use the polylogarithmic defect and the bounded-range lift (M11) for the other entries. The same estimate with a smaller c holds beyond \(t^{-2}/4\). The absolute row and column sums of S cost at most subpowers.

For any real 1-Lipschitz function f let \(D_f=\operatorname{diag}\exp(t^3 f)\). Conjugation in either direction changes S in operator norm by \(O(t^{1-o(1)})\). Use \(e^{t^3d}-1=O(t)\) up to \(t^{-2}\) and sum the exponentially small remainder. Since \(B\) is diagonal this changes \(I+wSB\) by the same amount. At the stop's prestate \(L=I-wCB\) has subpower norm. The inverse identity, or a convergent Neumann series, gives
\[
 \|D_f^{\pm1} L D_f^{\mp1}\|+\|D_f^{\pm1} C D_f^{\mp1}\|
       \le t^{-o(1)}.
\]
The same boundedness holds for \(\widehat L_x\) by the rank-one formula, since conjugation commutes with \(ee^\top\). All transposes permit the reverse tilt.

Take \(x\in Q\) and \(f=d(\,\cdot\,,x)\). Both \(D_f c_x\) and \(D_f D_x\) have polynomial norm by these estimates and the entry bound. The explicit physical increment gives \(\|D_f H_x D_f\|\le C t^{-C}\) by sandwiching its linear and quadratic terms. For the nonlinear remainder it suffices that \(\|D_f A_x\|\) is polynomial and \(M_x\) has subpower norm. The exact compensation formula therefore gives
\[
 \|D_f\Delta C D_f\|\le C t^{-C},\qquad
 \|\Delta C-\Pi_Q\Delta C\Pi_Q\|\le C t^{-C}\exp(-c t^{-3}).
 \tag{T2}
\]
Both estimates include the prospective first violating step. Projection of an arbitrary inverse to the tile before forming the compensation would not give this identity.

Conditional on the history at the start of a tile, consider its stopped increments. Inactive slots and slots following a stop contribute zero. At each valid prestate the conditional permutation law divides the summed mean and the two square stacks by the number of remaining slots in this tile. On summation the cost is at most \(1+\log |Q|\). Put \(a=t^{\delta/4}\). For the centered sequence the norm of a jump is at most \(a t^{-o(1)}\), and both predictable quadratic variations have norm at most \(a^2t^{-o(1)}\). Centering reduces each conditional second moment in positive order. The total predictable drift is bounded by \(a t^{-o(1)}\). With threshold \(a^{1/2}\), the matrix Freedman inequality for the Hermitian dilation \cite{tropp} gives failure at most
\(4N\exp(-c a^{-1/2}t^{o(1)})\)
after a harmless constant change. Equivalently use a slightly weaker exponent absorbing all fixed small losses. A polynomial union covers all tiles, prefixes and sweeps. The only uses of independence are the conditional scalar and permutation laws before a visit.

For any prefix of the sweep, split the sum into completed tiles and one possibly partial tile. By (T2), replacing each tile sum by its double compression costs less than every power even after adding all slots. On the event just proved the sum of these compressed matrices has norm at most \(C_d a^{1/2}\). Indeed on testing with two unit vectors, apply Cauchy--Schwarz to the two lists of projected norms and use bounded overlap of the triple tiles. This is \(o(a^{1/4})\). Therefore the compensation stop cannot be the first failure. The original prefix caps persist on successful first trials, and the probability that any such late trial fails is superpolynomially small. This proves the estimate without ever conditioning on a successful future trial.

At the endpoint solve \(S=(I-wC1_A)^{-1}C\). At \(C=S_{\rm start}\) the active block has inverse norm at most \(1/(1-w)\le4\) and the off-block factors cost subpowers. Perturbation preserves this bound up to subpowers. Rescale by \(\vartheta\), then at a reset apply row and column Cauchy--Schwarz and the inverse identity for a diagonal change \(O(t^{1+.35\delta})\). Each full resolvent row or column changes in Euclidean norm by at most \(t^{-1/2+.35\delta-o(1)}\). This proves (T1) with power error on the original tiles. More explicitly, \(a^{1/2}=t^{\delta/8}\) is smaller than the stopping threshold \(t^{\delta/16}\), including the bounded overlap factor. On \([u,T]\), any fixed loss \(t^{-\iota}\) needed for a finite product of lifted norms can be chosen after fixing \(\eta>0\). The resulting positive power of \(t\) is a positive power of \(N^{-1}\) because \(T\asymp N^{-\eta}\). The terminal step has no reset.

\section{Cancellation for centred voltages}\label{sec:mixing}
Here we derive the centered estimate (B4). The physical \(y\) is comparable to the final retained height \(u\). Use unnormalized norms. Use the simultaneous path of good late resets and full operator recursion (T1) of Section~\ref{sec:twopoint}, the full endpoint inverse and scalar diagonal comparison in Section~\ref{sec:global}, and the rough and relative inverse-form comparisons there. All statements below are deterministic on these hypotheses. They do not require probabilistic control for each member of a net of random inputs.

\subsection{Centering and the slow subspace}

Let \(r\) have exponent \(0<a_0<1/2\), \(r=y^{-a_0}\), and choose \(a_0<a_1<1/2\). Use blocks of side \(s=y^{-a_1}\), with fixed smooth overlapping partition \(\chi_B\) supported in them. Start at \(T\asymp y^\eta\), choosing \(\eta>0\) sufficiently small that \(T^{-3}\ll r\) and the earlier induction is available. Write \(F_T=T|\widetilde G_T|^{\circ 2}\), \(p\) for the active weights at \(T\), and \(q_i=\Im G_{ii}\) at scalar height \(y\). Set \(\mathsf P=\mathrm{diag}_A p\) on the active sites. For an arbitrary unit vector \(v\) with \(\sum_{i\in C}q_i v_i=0\) on every r-cell \(C\), let \(z=(F_T v)_A,\ b=\mathsf P z\). Then
\[
   \sum_B s^{-3}|\langle\chi_B,b\rangle|^2\le C y^\sigma
\]
for some \(\sigma>0\). Indeed move each cutoff to the input of \(F\). The part at distances up to \(T^{-2}\) costs \(C y^{-o(1)}T^{-2}/s\) in local norm by the two absolute row and column sum bounds. Beyond this use collapsed exponential decay. The remaining coefficient is the full initial imaginary diagonal by active Ward, within a power of \(q\) in maximum norm. Replacing the cutoff by a constant per r-cell now costs \(C y^{-o(1)}r/s\). The pairing over a block introduces \(C s^{3/2}\) by Cauchy, and the enlarged supports have bounded overlap. The very distant errors are smaller than every power on the polynomial comparison volume.

Within each block distribute its charge \(\langle\chi_B,b\rangle\) uniformly on its active sites. There are at least \(s^3 y^{o(1)}\) of them. Subtracting these corrections leaves \(b_0=\sum b_B\) of exact neutral pieces with \(\|b_0-b\|\le C y^{\sigma'}\) and \(\sum\|b_B\|^2\le C y^{-o(1)}\). Pair each piece against a full test minus its mean on the block. Poincar\'e and bounded overlap give \(\langle b_0,\Lambda^\dagger b_0\rangle\le C s^2 y^{-o(1)}\), using zero extension of charges. Thus the normalized size of this initial inverse energy, relative to unit input \(v\), is at most \(C(1+T s^2)y^{-o(1)}\).

\subsection{Propagation with a changing density}

For a step from \(t\) to \(\vartheta t\) let \(W=F_{AA}\), \(w=1-\vartheta\). By the block triangular inverse in (T1) the active output evolves by \(R=\vartheta(I-wW)^{-1}\) up to a power error per step. Since \(\|R\|\le1\), the errors accumulate only logarithmically. Track a corrected process with initial charge \(b_0\) and \textbf{charge} update \(b'=\mathsf P R\mathsf P^{-1} b\), using \(p\) before the step on both sides. The charge stays neutral since \(W p=p\). In the next step the vector is \((\mathsf P')^{-1}b'\), differing from the ordinary \(R\) update by a reset error of operator norm \(O(t^\gamma)\) for some \(\gamma>0\). Products of \(1+Ct^\gamma\) cost a bounded factor. This corrects the process without introducing a nonneutral vector into the inverse energy.

In the \(W\) eigenbasis on the complement of \(p\), the reference inverse update on charges multiplies the old energy of that mode by \(\vartheta^2/(1-wx)\le\vartheta\), for eigenvalue \(x\). This follows from \(D_t=\mathsf P(I-W)\mathsf P\) and the affine inverse comparison. Indeed, with \(u=\mathsf P^{-1}b\perp p\), the old inverse energy at eigenvalue \(x\) is \(|u_x|^2/(1-x)\). The updated coordinate before resetting the weights is \(\vartheta u_x/(1-wx)\). Its reference inverse multiplier is \(\vartheta/(1-x)+w=(1-wx)/(1-x)\), giving the asserted factor. This computation uses the charge itself across the reset. Relative losses multiply by at most a constant. At \(t_{\rm late}\asymp y^{(1+2a_1)/2}\) the energy is consequently bounded by
\[
 C y^{-o(1)}\left(y^{(1+2a_1)/2-\eta}+y^{(1-2a_1)/2}\right).
\]
The inverse dominates a fixed multiple of the ordinary squared norm. The remaining rows of \(F\) evolve by \(\vartheta\) times their old value plus a bounded subpower times the active output and a power error. The interval after \(t_{\rm late}\) supplies a power contraction on the remaining rows. For the signed square \(K\) the active update contracts throughout, by \(\vartheta/(1-w\|K_{AA}\|)<1\) uniformly, and its other rows obey the same forced contraction. This signed estimate applies to every input. For clarity, the input column z on active rows and the remaining output v on terminal rows transform according to
\[
 z'=\vartheta(I-w S_{AA})^{-1} z,
 \quad v'=\vartheta v+w S_{BA} z',
\]
up to the power error of (T1), where B now denotes the terminal set. Thus if the active output has norm at most \(y^c\) on the last interval, the forced part of the terminal output is bounded by \(C y^{c-o(1)}\), by a geometric sum. The incoming terminal component contributes at most \(C y^{(1-2a_1)/2-o(1)}\). We obtain small endpoint \(F\) on all centered inputs and small \(K\) on every input, in the indicated operator sense. The signed statement also bounds the entrywise real part of \(K\) by the same norm.

\subsection{Back to the physical matrix}

Let \(Z\) be the full endpoint inverse with active damping, and set \(M=\Im Z\). The lift and Ward give \(ZZ^*,Z^*Z\le y^{-o(1)}(M/u+I)\). For \(V=\mathrm{diag}v\) one has
\[
 u\,{\rm Tr}(V^* M V M)=\tfrac12 v^*(F-\Re K)v .
\]
This uses complex symmetry. Apply positive operator domination separately to the two factors in the squared Hilbert--Schmidt norm of \(Z^\# V Z^\flat\). After multiplication by \(u^3\) the main term is the displayed trace times a subpower and the remaining terms cost \(C u^{1-o(1)}\) by the diagonal bound. Replacing \(Z\) by the scalar inverse costs bounded exterior factors since the change in damping is \(O(y)\) and \(\|G\|\le1/y\). This gives \(y^{3/2}\|G^\# V G^\flat\|_{\rm HS}\le C y^b\) for some \(b>0\).

Finally test the diagonal of \(y G V G^*\) against \(\mathrm{diag}w\) with \(w\) a unit vector. Insert the spectral projection at distance \(y^{1-\xi}\) just before the left \(G\). The projection term costs \(C y^{b-\xi/2-o(1)}\) by the preceding bound and the uniform local spectral mass estimate. On the complement the left weighted resolvent costs \(C y^{(-1+\xi)/2-o(1)}\) in Hilbert--Schmidt norm by dyadic shells. The right weighted one costs \(C y^{-1/2-o(1)}\). This gives \(C y^{\xi/2-o(1)}\) after multiplying by \(y\). For the shell estimate, use \(\mu_i([E-r,E+r])\le2r\,\Im G_{ii}(E+ir)\) for the site spectral measure. Transfer at dyadic radii from \(y^{1-\xi}\) through \(y^{1/4}\) from separately sized comparison tori. Failure \(O_n(r^n)\) permits a union over all roots and radii by choosing \(n\) last. Beyond the final shell the deterministic squared bound \(O(y^{-1/2})\) suffices. Choose \(0<\xi<\min(b,1/2)\). All gains remain positive for the two separate choices of cell exponent in Section~\ref{sec:errors} and Section~\ref{sec:current} by choosing the initial scale sufficiently early. This establishes the required implication conditional on the simultaneous estimates specified above.

\section{Local tail estimates and a lower bound on voltage costs}\label{sec:box}
These estimates are intended for optimizing a voltage in the physical, uniform-site problem. Throughout, write \(y\) for the \textbf{physical} height, \(G=(H-E-iy)^{-1}\), \(q_i=\Im G_{ii}\), and \(P=y|G|^{\circ2}\), so \(P1=q\). Use polynomial tori with \(L\asymp y^{-20}\) from the uniform construction. The notation \(y^{-o(1)}\) on a good event means a loss as small as any specified power with failure smaller than every power, choosing the loss after the positive gains. Work only in the compact band of Section~\ref{sec:survivors}. In estimates on individual spatial boxes use \textbf{unnormalized} sums and Hilbert--Schmidt norms.

\subsection{Localized spatial tail}

For each sufficiently small fixed \(\epsilon>0\), on an overwhelming event for all cubes of side \(H\) with \(y^{-1/2-\epsilon}\le H\le L/20\), we obtain
\[
 \sum_{i\in Q,\ {\rm dist}(i,j)\ge H}|yG_{ij}|^2
                          \le C H^{d-2} y^{c(\epsilon)}.              \tag{B1a}
\]
Take retained \(h\in[y,4y)\) and base energy E. In the active estimates below h and y differ by bounded factors. Use h in the active affine interpolation and the exact coefficient \(h/y\) in the scalar transfer, so \(D=iI-(h/y)R\) there. To distinguish side length from the Hamiltonian, in the inverse identity below write \(H_{\rm op}\) for the Hamiltonian. Use the original uniform schedule of Section~\ref{sec:tail}, separate from any continuation used for mixing. Set \(t\asymp y^{\epsilon/8}\) at a reset. There are no deletions after that reset except on a negligible event by the late-failure bounds. At that reset all the zero-cost components have polylogarithmic diameter with overwhelming probability. Local lifts have subpower row and column absolute sums by Section~\ref{sec:residual} and a union bound.

First prove (B1) for the final active inverse \(g\), multiplied by \(y\). Cover the input cube by a fixed number of smaller cubes. On each use a smooth test \(f\) supported in a slightly larger cube, equal to one on that smaller cube, and a second nonnegative test \(b\) equal to one outside distance \(H\) from the smaller cube and vanishing within distance \(H/2\), arranging a fixed positive fraction of \(H\) between the supports. Both full torus Dirichlet costs are \(O(H^{d-2})\). The active cross pairing is nonpositive and controls the desired sum after multiplication by \(C y\). The difference from its reference pairing is bounded by \(C t^\alpha H^{d-2}/y\) before multiplication, by (M8) of Section~\ref{sec:tail}, polarization of the relative error and the inverse lower estimate. There are no deleted sites in this comparison interval.

For the reference pairing the stationary geometric walk has fourth moment at most \(C y^{-2}t^{-2.4}\) by (M9) of Section~\ref{sec:tail}. A \textbf{localized} version is needed. In the reversible forward/backward martingale proof there, apply it to a cutoff equal to zero on the first support and one on the second, constant outside a cube of side \(O(H)\), with Lipschitz constant \(C/H\). Its one-step fourth increment averaged in stationarity is at most \(C H^d t^{-4.4}/(NH^4)\): at least one endpoint is in that cube and the one-step moment bound is uniform over the starting vertex. Multiplication by \(C N y\) after the geometric walk gives \(C H^{d-2}(y H^2)^{-1}t^{-2.4}\), a power improvement. This proves the active version. For the lifted full active-damped inverse \(\widetilde G\) use (M11) of Section~\ref{sec:lift}, local support and subpower operator norms. A slight change of the cutoff constants and a subpower loss preserve the gain.

Here is a transfer to scalar damping that does not confuse global and local trace estimates. Put \(B=y\widetilde G,\ D=(E+iy-H_{\rm op}+\widetilde G^{-1})/y\), so \(D\) is bounded diagonal and \(yG=(I-BD)^{-1} B\). The norm of \(I-BD\) is \(y^{-o(1)}\) and its inverse \(I+yGD\) is bounded. Smoothly truncate \(B\) to range \(r=Hy^\gamma\) for a sufficiently small fixed \(\gamma>0\). The cutoff is one up to a fixed fraction of \(r\). It acts by a uniformly bounded Schur multiplier by the summable Fourier coefficients of a scaled smooth cutoff. On any box of size \(O(H)\) the difference restricted on \textbf{either side} has squared Hilbert--Schmidt norm at most \(C H^{d}r^{-2} y^{c(\epsilon/2)}\), by covering with r-scale cubes and using the lifted estimate at exponent \(\epsilon/2\). Take \(\gamma<\min(\epsilon/4,c(\epsilon/2)/8)\).

For \(M=I-BD\), approximate \(M^{-1}\) by
\[
    \frac1K\sum_{j<n}(I-M^*M/K)^j M^*,\qquad
      K=y^{-\gamma/8},\quad n=\lceil y^{-\gamma/4}\rceil .
\]
Both \(M\) and its truncated version have squared norm at most \(K\). For the true \(M\) the operator error is smaller than every power by its inverse bound. For the truncated version no inverse bound is needed, and the polynomial times truncated \(B\) has propagation \(O(nr)=o(H)\). In the difference telescope each product with truncated factors on the input side. Each difference is then applied to a vector supported in an \(O(H)\) box. The two power factors are contractions. The sum of polynomial losses outside the localized Hilbert--Schmidt cost is at most \(C n^2 K^2\) in norm, by submultiplicativity and the displayed formula, so after squaring one still gains a power by decreasing \(\gamma\) once more. This proves (B1). Larger distances can instead use scalar exponential decay. The argument uses only a fixed finite list of epsilons at a time.

\subsection{Ellipticity on slow voltages}

Define \(Q(f)=y^2\|[f,G]\|_{\rm HS}^2/2\) and \(A_y(f)\) to be the quadratic form of Fourier multiplier \(\min(y,\ell(k))\) with \(\ell(k)=\sum_j(2-2\cos k_j)\). For Fourier support in \(|k|_\infty\le C y^a\), with fixed \(1/d<a<1/2\),
\[
                  A_y(f)\le y^{-o(1)} Q(f).                        \tag{B2}
\]
We record a localizable version. From the inverse upper comparison on the active set, the active energy times \(y\) dominates, up to fixed constants, the minimum of \(A_y(F)\) over extensions of the active values. This follows by duality since the inverse symbol on neutral charges is comparable to \(1/y+1/\ell\). That minimum in turn controls
\[
             \min_b \sum_i |\nabla b|_i^2+
                            y\sum_{i\ {\rm active}} |f_i-b_i|^2 ,
\]
by minimizing first over full extensions and using the parallel sum of the two Fourier multipliers. For a minimizing \(b\) put \(u=f-b\). Within a polylogarithmic distance each site has an active representative. Paths to them have polylogarithmic multiplicity. Hence
\(\|u\|^2\le y^{-o(1)}(\|u_A\|^2+\|\nabla f\|^2+\|\nabla b\|^2)\).
The active inverse commutator costs at most \(y^{-o(1)}\) times the physical one by the inverse identity and the lifted operator norm. It follows for \textbf{all} tests that
\[
             A_y(f)\le y^{-o(1)}\big(Q(f)+y\|\nabla f\|^2\big).       \tag{B3a}
\]
For band-limited \(f\) the extra term can be absorbed by \(y\ell(k)\le C(y+y^{2a})\min(y,\ell(k))\) on its support.

\section{A spatial estimate just above the diffusion length}\label{sec:walk}
We give a stronger near-scale version of (B1) in Section~\ref{sec:box}. The distinction is important. The gain below stays \textbf{fixed} as the dilation exponent approaches zero. The starting height of the comparison walk will also stay fixed as a power of \(y\). Use unnormalized sums throughout this section, on the same polynomial comparison tori and events as Section~\ref{sec:box}. Constants may depend on the fixed dilation exponent.

For some \(\nu>0\), every fixed sufficiently small \(\epsilon>0\), \(H=y^{-1/2-\epsilon}\) and cubes I of side comparable to \(H\),
\[
    \sum_{i\in I,\,d(i,j)>cH} P_{ij} \le C |I| y^\nu .                 \tag{W1}
\]
Here and below \(c\) in a distance restriction is any fixed positive constant. Polynomially many locations are allowed. It would be insufficient to use an unspecified power depending on \(\epsilon\) in (W1). In dimension three the volume losses for concentrating voltages can then exceed that power.

\subsection{A weighted second moment of one step}

Use a reset \(t\asymp y^{1/32}\) and final retained scale comparable to \(y\). Only the original uniform construction is needed. There are no further deletions with overwhelming probability. Write \(W\) for the symmetric active matrix \(t|g_t|^{\circ 2}\), \(p\) for the active weights, and \(M_{ij}=p_i W_{ij}p_j\) with row sums \(p_i^2\asymp1\). Write \(D_t\) for the graph energy. Use both inverse bounds on neutral charges from the uniform state as in Section~\ref{sec:survivors} and Section~\ref{sec:global}. Their duals give

\par\noindent\(\bullet\) \(D_t(F|_A)\le C t^{-1}\sum|\nabla F|^2\) for any full test,
\par\noindent\(\bullet\) each active \(f\) has an extension \(F\) with \(\sum|\nabla F|^2\le C D_t(f)\).

For the second use \(I+t\Lambda^\dagger\le C\Lambda^\dagger\) on neutral vectors, then duality with full extension by zero of active charges. Take boxes of side \(s\asymp t^{-2}\). Every box has at least a subpower fraction of active sites by the polylogarithmic component estimate. At distances beyond \(s\) use collapsed exponential decay, including after multiplying entries by \(\exp(\delta d)\), \(\delta=y^{1/2+\epsilon/2}\). All such tails cost arbitrary powers of \(y\). For
\[
        m_i=\sum_j M_{ij}d(i,j)^2 e^{\delta d(i,j)}
\]
one has \(\sup m_i\le C s^2\) and \(\sum_{i\in C}m_i\le C s^3/t\) on each s-box \(C\). For the latter, on a fixed enlargement of \(C\) use the three coordinate functions centered at \(C\), cut off to zero just beyond that enlargement with gradients bounded by a constant. Apply the first dual estimate to them. There is no torus seam in these coordinate charts.

Subtract the active mean of \(f\) on each \(C\). Its square is bounded by the local active square sum divided by the active count. The sum of squared deviations on active sites is bounded by \(Cs^2\sum|\nabla F|^2\) by comparison to the full mean and cube Poincar\'e. Consequently
\[
        \sum m_i |f_i|^2
         \le C y^{-o(1)}t^{-1}\|f\|^2+C s^4 D_t(f).                 \tag{W2}
\]
This form estimate avoids requiring a uniform diffusive second moment at each starting vertex.

\subsection{Resolvent of the walk}

Put \(\tau=y_{\rm ret}/t\asymp y/t\) and \(L=I-(1-\tau)W\). Conjugate by \(\exp(\delta\psi)\) for any real 1-Lipschitz function. In the real part of its quadratic form at \(pf\), symmetry leaves only the cosh remainder, of magnitude at most \(C\delta^2\sum m_i |f_i|^2\). Since \(\delta^2 s^4=o(1)\) and \(y^{-o(1)}\delta^2/t=o(\tau)\), (W2) shows the real part is at least \(\tau\|pf\|^2/2\). The conjugated inverse has norm at most \(2/\tau\). Thus the symmetric geometric walk
\[
           W_*=\frac{\tau}{1-\tau}(L^{-1}-I)
\]
has entries bounded by \(C\exp(-\delta d)\), by testing distance functions. On distances \(cH\) the loss from summing over any polynomial torus is harmless.

By (M8) of Section~\ref{sec:tail} and the absence of deletions the final active energy differs from \({\rm diag}(p)(I-W_*){\rm diag}(p)\) in operator norm by \(C y^{\nu_0}\) for some \textbf{fixed} \(\nu_0>0\), since the latter is bounded. Pair with an indicator of a small subcube of I and the indicator of the exterior of a slightly larger cube, with separation comparable to \(H\). Because both forms annihilate constants, replace the exterior indicator by minus its complement when estimating the error. Hence it costs \(C y^{\nu_0} H^3\), with no torus volume. Positivity, the lower bounds for the terminal weights and a finite cover give (W1) for the active kernel. As in Section~\ref{sec:box}, Section~\ref{sec:lift} transfers this to the full inverse with active damping. Only local multiplication and subpower losses occur.

\subsection{Scalar damping}

Apply the polynomial inverse approximation of Section~\ref{sec:box} with the following explicit changes. Write \(B_0=y\widetilde G\) for the full inverse with active damping times \(y\). Take \(r=H y^\gamma\) with \(0<\gamma<\min(\epsilon/2,\nu_0/100)\). The preceding bound on r-cubes gives squared Hilbert--Schmidt error at most \(C y H^3 y^{\nu_0-o(1)}\) on truncating one side of \(B_0\) in an \(O(H)\) box, by covering with r-cubes. The smooth finite range approximation has uniformly bounded Schur multiplier norm. The polynomial of Section~\ref{sec:box} with \(K=y^{-\gamma/8}, n=\lceil y^{-\gamma/4}\rceil\) has range \(O(nr)=o(H)\) on the truncated matrix. The telescoping cost in norm is at most \(C n^2K^2\) times the localized error in norm. The true inverse approximation has superpolynomial accuracy. This proves (W1), for instance with \(\nu=\nu_0/2\) after reducing the loss exponents. The estimate averages over the starting cube. The conclusion (W1) gives (H2a). Together with (B1a), (B3a) and the centered estimate in Appendix~\ref{sec:mixing}, it completes the proposed reduction of the physical hypotheses to the multiscale inputs.

\subsection{Conclusion of the ensemble proof}
For each prescribed small \(y\) take the same torus side \(4^{20m}\) with \(s_m/4<y\le s_m\). The geometric comparison uses constants uniform over this ratio. Appendix~\ref{sec:lift} proves the two bounds on K and Appendix~\ref{sec:global} supplies the scalar diagonal, its positive mean and the cell estimates of H1. The tail (B1a) and the estimate (W1) prove H2. For a fixed change of the distance constant, cover by smaller cubes and use a slightly smaller dilation exponent. The uniform gain in (W1) does not depend on this exponent. The inverse comparison gives H3 by (B3a). Appendices~\ref{sec:twopoint} and \ref{sec:mixing} give H4 with the partitions specified before the construction. The failure probability for each physical violation is at most the corresponding joint failure probability because the physical field always has the original product marginal. Intersect these physical events, without requiring one common exploration on all auxiliary volumes. This proves Proposition~\ref{thm:ensemble} from the cited finite-volume results. The comparison in Section~\ref{sec:match} then gives the resolvent profile. Sections~\ref{sec:packet} and \ref{sec:pulses} yield the two transport theorems. \(\mathrm{QED}\)
\section*{Data and code}
The two figures are theoretical. Their source data and plotting script accompany the preprint.

\paragraph{Use of artificial intelligence.}

A proprietary AI system based on public models from OpenAI, Anthropic, and Google Deepmind assisted extensively with proof development, independent analytic checking and manuscript preparation under the author’s direction.

\raggedright

\end{document}